\documentclass[11pt,reqno]{amsart}

\usepackage[margin=1.1in]{geometry}
\usepackage{lmodern}
\usepackage{microtype}
\usepackage{amsfonts, amssymb}
\usepackage{enumerate}
\usepackage{graphicx}
\usepackage{booktabs}
\usepackage{tabularx}
\usepackage{xcolor}
\usepackage[round]{natbib}
\usepackage{hyperref}
\usepackage{url}

\definecolor{primary}{RGB}{24, 62, 110}
\hypersetup{
  colorlinks=true,
  linkcolor=primary,
  citecolor=primary,
  urlcolor=primary
}

\makeatletter
\@namedef{subjclassname@2020}{\textup{2020} Mathematics Subject Classification}
\makeatother

\numberwithin{equation}{section}

\theoremstyle{plain}
\newtheorem{theorem}{Theorem}[section]
\newtheorem{proposition}[theorem]{Proposition}
\newtheorem{lemma}[theorem]{Lemma}
\newtheorem{corollary}[theorem]{Corollary}
\newtheorem{algorithm}[theorem]{Algorithm}

\theoremstyle{definition}
\newtheorem{definition}[theorem]{Definition}
\newtheorem{assumption}[theorem]{Assumption}
\newtheorem{example}[theorem]{Example}
\newtheorem{remark}[theorem]{Remark}

\DeclareMathOperator{\Ep}{E}
\DeclareMathOperator{\Var}{Var}
\DeclareMathOperator{\Cov}{Cov}

\begin{document}

\title[LACE with Continuous Treatment and Instrument]{Local Average Causal Effects with Continuous Treatment and Instrument}

\author[V. Chernozhukov]{Victor Chernozhukov}
\address{Department of Economics, Massachusetts Institute of Technology, Cambridge, MA 02142, USA}
\email{vchern@mit.edu}

\author[I. Fern\'andez-Val]{Ivan Fern\'andez-Val}
\address{Department of Economics, Boston University, Boston, MA 02215, USA}
\email{ivanf@bu.edu}

\author[W. K. Newey]{Whitney K. Newey}
\address{Department of Economics, Massachusetts Institute of Technology, Cambridge, MA 02142, USA}
\email{wnewey@mit.edu}

\author[V. Quintas-Martinez]{Victor Quintas-Martinez}
\address{Department of Economics, Massachusetts Institute of Technology, Cambridge, MA 02142, USA}
\email{vquintas@mit.edu}

\date{Initial version: April 29, 2021. This version: December 15, 2026}

\thanks{This paper is prepared for \emph{After the Credibility Revolution: Causal Analysis in Contemporary Econometrics} (special issue of \emph{Journal of Econometrics}, in honor of Joshua Angrist).}
\thanks{We thank Joshua Angrist for helpful discussions. We also acknowledge the assistance of AI tools in completing this project, whose core ideas were written up back in 2021, including manuscript preparation, exposition, and computational verification.}

\subjclass[2020]{Primary 62G05, 62D20; Secondary 62G20, 62P20. JEL Classification: C14, C26, C55}
\keywords{Instrumental variables, local average causal effects, continuous treatment, debiased machine learning, reverse Poincar\'e inequality}

\begin{abstract}
In non-additive structural causal models with unobserved confounding, unweighted average causal effects are generally not nonparametrically identified even with valid instruments \citep{pearl-09}. We show that when a continuous instrument $Z$ has a monotonic effect on a continuous treatment $D$, ratios of instrument derivatives of the reduced-form and first-stage regressions identify compliance-weighted average marginal causal effects—Local Average Causal Effects (LACE1 and LACE2)—providing a continuous analogue of \citet{imbens:angrist:94} and \citet{heckman:vytlacil} without additive outcome separability or scalar first-stage unobservables. LACE1 normalizes compliance by the population mean first-stage slope, whereas LACE2 normalizes within each instrument--covariate stratum before averaging across strata. For estimation with high-dimensional covariates, we develop two Debiased Machine Learning (DML) frameworks that avoid ill-posed inversion: a partially linear-in-basis model (Model PLB) delivering $\sqrt{n}$-normal Wald inference and weak-instrument robust Anderson--Rubin confidence regions under standard DML rates, and fully nonparametric Automatic DML (Auto-DML) estimators for LACE1 and LACE2 whose $L^2$ derivative errors we control via a $k$-th order reverse Poincar\'e inequality extending \citet{chernozhukov2021simple}. In a US gasoline application, we estimate price elasticities using Model PLB and an $X$-only ForestRiesz learner; in a UK Engel-curve application, we compare PLB, penalized series, and smooth neural-network estimates across seven budget shares.
\end{abstract}

\maketitle

\section{Introduction} \label{sec:intro}

Empirical work in economics, epidemiology, and policy evaluation routinely confronts unobserved confounding between a continuous treatment $D$ and an outcome $Y$. Instrumental variables (IV) remain the standard tool for addressing such endogeneity, yet nonparametric identification of unweighted average causal effects is generally impossible without strong functional-form or separability assumptions \citep{pearl-09}. Existing nonparametric IV approaches navigate this barrier in one of three ways. Nonparametric IV regression \citep{newey:powell} imposes additive separability of the outcome disturbance and requires solving a statistically ill-posed inverse problem. Control function methods \citep{IN09} allow non-additive outcome equations but restrict the first-stage unobservable to be scalar and strictly monotonic. Instrumental variable quantile regression methods \citep{iqr:ema, iqr:joe, chen2014local} likewise accommodate non-additive outcomes, but impose rank invariance or rank similarity on a scalar outcome disturbance and still require solving an ill-posed nonlinear inverse problem.

This paper develops a well-posed, fully non-additive alternative for settings where both the treatment $D$ and the instrument $Z$ are continuous. Under a nonparametric IV structural equation model (IV-SEM) with arbitrary-dimensional unobserved heterogeneity and a monotonic first-stage effect of $Z$ on $D$, we show that ratios of $z$-derivatives of the reduced-form regression $\gamma_Y(z, x) := \Ep[Y \mid Z = z, X = x]$ and the first-stage regression $\gamma_D(z, x) := \Ep[D \mid Z = z, X = x]$ given observed covariates $X$ identify compliance-weighted averages of the marginal causal effect $\partial Y(d)/\partial d$, where $Y(d)$ denotes the potential outcome at treatment level $d$. We study two complementary unconditional estimands:
\begin{enumerate}[(i)]
    \item \textbf{LACE1}, defined as the ratio of average derivatives
    \begin{equation*}
    \theta_1 := \frac{\Ep[\partial_z \gamma_Y(Z, X)]}{\Ep[\partial_z \gamma_D(Z, X)]},
    \end{equation*}
    which requires a common sign of the first-stage derivative across the entire population to have a causal interpretation.
    \item \textbf{LACE2}, defined as the average ratio of derivatives
    \begin{equation*}
    \theta_2 := \Ep\left[\frac{\partial_z \gamma_Y(Z, X)}{\partial_z \gamma_D(Z, X)}\right],
    \end{equation*}
    which still has a causal interpretation when the sign of the first-stage derivative varies across instrument--covariate strata and, whenever the first stage is additively separable in $Z$ with a nonzero conditional slope, recovers the unweighted average marginal causal effect.
\end{enumerate}
Both estimands directly generalize Philip~G. Wright's ratio formula \citep{wright1928}, namely the ratio of the reduced-form outcome slope to the first-stage slope in linear structural models (see \citealp{abbring2025wright} for a modern exposition of Wright's structural equations, directed acyclic graphs, and IV identification), to fully nonlinear, non-additive structural models with heterogeneous marginal effects. In doing so, we resurrect and fully develop a key insight from another foundational paper, \citet[Section~4, Assumption~4 and Lemma~2]{agi1995}, who derived the unconditional continuous-instrument derivative-ratio identity under a monotone first stage in their NBER working paper (an observation largely set aside in the published \citealp{agi2000} version). Here we extend that insight to general IV-SEMs with high-dimensional covariates $X$, formulate the two direct unconditional targets LACE1 and LACE2 together with best linear predictor (BLP) heterogeneity curves (including a compliance-weighted BLP for LACE1), and develop debiased and automatic debiased machine learning estimation and inference of these targets.

Turning to estimation and inference, controlling for a high-dimensional covariate vector $X$ is often essential for conditional instrument exogeneity. Directly plugging machine learning estimates of $\gamma_D$ and $\gamma_Y$ into the LACE formulas introduces regularization and overfitting bias. We therefore develop Debiased Machine Learning (DML) procedures in two distinct regimes that place very different technical demands on differentiation:
\begin{enumerate}[(i)]
    \item \emph{Partially Linear in Basis Model (Model PLB).} When $\gamma_D(Z, X)$ and $\gamma_Y(Z, X)$ are linear in a low-dimensional differentiable dictionary $B(Z, X)$ plus nonparametric functions of $X$, the $z$-derivatives depend only on the finite-dimensional coefficients of $B(Z, X)$ in the conditional expectations of $D$ and $Y$. Nonparametric nuisance functions are never differentiated, so standard cross-fitted DML for partially linear models \citep{BelloniChernozhukovHansen2011, bch2014jep, bcfh-17, DML, zhang:zhang:14} yields $\sqrt{n}$-normal delta-method inference for both LACE1 and LACE2, together with weak-instrument robust Anderson--Rubin confidence regions for LACE1, under familiar $n^{-1/4}$ nuisance-rate products.
    \item \emph{Fully Nonparametric Auto-DML.} When $\gamma_D(Z, X)$ and $\gamma_Y(Z, X)$ are unrestricted nonparametric functions, we construct Automatic DML (Auto-DML) estimators \citep{chernozhukov2018automatic, chernozhukov2021automatic} for both LACE1 and LACE2 using cross-fitted Riesz regression. Because differentiation is an unbounded operator on $L^2$, standard mean-square continuity fails on general nonparametric spaces. Extending Lemma~B.3 of \citet{chernozhukov2021simple}, we prove in Lemma~\ref{lemma:poincare_k} a $k$-th order reverse Poincar\'e inequality for any integer smoothness order $k \geq 2$ that controls the $L^2$ error of a first derivative in terms of the $L^2$ error of the function itself (raised to the power $(k-1)/k$) and the $L^2$ norm of its $k$-th derivative. Under the smoothness and boundary conditions of this reverse Poincar\'e interpolation inequality (Assumption~\ref{ass:poincare}), any order $k \geq 2$ transfers regression consistency to derivative consistency for LACE1. Inference also requires valid Riesz identities and a nuisance product rate. For LACE2, any $k \geq 3$ drives the quadratic derivative remainder to $o_p(n^{-1/2})$ under nonparametric regression rates faster than $n^{-k/(4(k-1))}$ (for instance, $o_p(n^{-3/8})$ when $k = 3$).
\end{enumerate}

\subsection{Related Literature} \label{sec:lit}

Our identification results provide a continuous-treatment, continuous-instrument counterpart to the binary-treatment Local Average Treatment Effect (LATE) of \citet{imbens:angrist:94} and \citet{abadie:401k} and the Local Instrumental Variable (LIV) framework of \citet{heckman-97} and \citet{heckman:vytlacil}. In classical linear structural equation models, the ratio of reduced-form and first-stage slopes dates back to \citet{wright1928} \citep[see also][]{abbring2025wright}. For general non-additive models, \citet{heckman-03} and \citet{wong-21} characterize conditions under which LIV equals the unweighted conditional average causal effect. In our IV model, local conditional instrument variation identifies the slopes, and first-stage monotonicity gives the derivative ratios their nonnegative weighted-average interpretation.

Our estimands also connect directly to two strands of the econometrics IV literature. First, \citet[Section~4, Lemma~2]{agi1995} derive the unconditional derivative-ratio identification formula for a continuous instrument under first-stage monotonicity and show in Proposition~3 that IV using $\Ep[D \mid Z]$ as an instrument averages this local ratio with weights proportional to the product of the local first-stage slope, the difference $\Ep[D\mid Z\ge z]-\Ep[D\mid Z<z]$, and $\Pr(Z\ge z)\Pr(Z<z)$. Their Section~4.2 also treats discrete covariates. Relatedly, \citet{angrist1999empirical} and \citet[Theorem~4]{agi2000} derive weighted average derivative representations for linear 2SLS with continuous treatments, and \citet{CHS:PnP} study high-dimensional partially linear IV estimation. As we show in Remark~\ref{rem:comparison}, under the stated boundary and integrability conditions, LACE1 corresponds to IV using the conditional score $-\partial_z \log f_{Z\mid X}(Z\mid X)$ as the instrument, which removes the density-tail weighting present in partially linear IV and coincides with it when $Z \mid X$ is homoskedastic Gaussian.

Second, our conditional LACE and LACE2 estimands are covariate-adjusted versions of the Local Indirect Least Squares estimand of \citet{schennach2012local}.

On the statistical side, our PLB estimator builds on Neyman-orthogonal inference for partially linear models \citep{BelloniChernozhukovHansen2011, bch2014jep, bcfh-17, DML, zhang:zhang:14}. Our nonparametric estimators build on Automatic DML and Riesz regression \citep{chernozhukov2018automatic, chernozhukov2021automatic} and on the finite-sample DML framework of \citet{chernozhukov2021simple}, whose second-order weak reverse Poincar\'e inequality we generalize to arbitrary order $k \geq 2$ to accommodate the nonlinear LACE2 functional.

\subsection{Notation} \label{sec:notation}

Throughout the paper, $W := (Y, D, Z, X)$ denotes a single observation and $\{W_i\}_{i=1}^n$ denotes an i.i.d.\ sample from the distribution $P$ of $W$. We reserve $d$ strictly for treatment values $D = d$ and treatment derivatives $\partial_d := \partial / \partial d$, and we write $\partial_z^k := \partial^k / \partial z^k$ for instrument derivatives (with $\partial_z := \partial_z^1$). For any scalar- or vector-valued measurable function $g$ of $(Z, X)$ (including functions of $X$ alone), we use the $L^2(P_{Z,X})$ norm $\|g\| := (\Ep[\|g(Z, X)\|_2^2])^{1/2}$, where $\|\cdot\|_2$ is the Euclidean norm, and we write $\|g\|_\infty$ for the $P$-essential supremum of $\|g(Z, X)\|_2$.

For nonnegative sequences or random quantities $a$ and $b$, we write $a \lesssim b$ if $a \leq C b$ for a universal constant $C > 0$ that does not depend on the sample size $n$, and we use subscripts (such as $C_{c_0, C_s}$) when highlighting dependence on model constants. We denote the standard normal cumulative distribution function by $\Phi(\cdot)$ and write $z_\tau := \Phi^{-1}(\tau)$ for the $\tau$-quantile ($\tau \in (0, 1)$). All vectors are column vectors, and we adopt the standing convention $0/0 := 0$ on probability-zero events. A consolidated table of recurring symbols appears in Appendix~\ref{app:notation}.

\section{Model and Examples} \label{sec:model}

Let $Y$ be a real-valued outcome variable, $D$ a continuous treatment or policy variable, $Z$ a continuous instrumental variable, $X$ a vector of observed covariates, and $A$ a vector of unobserved confounders. We formulate the causal model using \citet{pearl-95}'s structural equations, noting that a potential-outcomes formulation is logically equivalent.

\begin{assumption}[IV-SEM] \label{ass:SEM}
The instrumental variable structural equation model (IV-SEM) is given by
\begin{align}
Y &= f_Y(D, X, A, \epsilon_Y), \label{eq:semY} \\
D &= f_D(Z, X, A, \epsilon_D), \label{eq:semD} \\
Z &= f_Z(X, \epsilon_Z), \notag \\
X &= f_X(A, \epsilon_X), \notag \\
A &= \epsilon_A, \notag
\end{align}
where $f := (f_X, f_Z, f_D, f_Y)$ are nonparametric structural functions, $\epsilon := (\epsilon_A, \epsilon_X, \epsilon_D, \epsilon_Z, \epsilon_Y)$ are mutually independent structural disturbances of arbitrary dimension, and $A$ is a latent confounder that induces non-causal association between $D$ and $Y$. The instrument equation permits $A$ to affect $Z$ through $X$ only.
\end{assumption}

\begin{figure}[!htbp]
\centering
\includegraphics[width=0.60\linewidth]{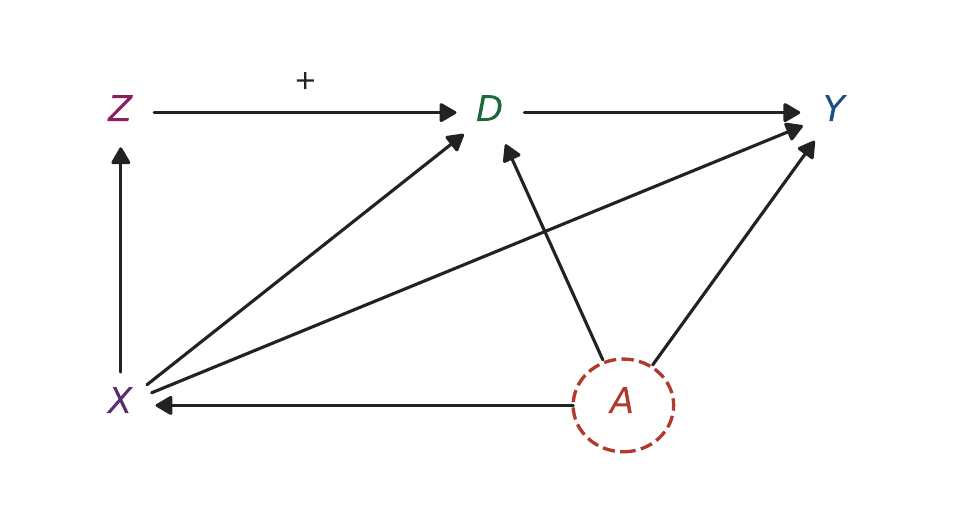}
\caption{Directed acyclic graph (DAG) for Model IV-SEM. Solid nodes denote observed variables and the dashed circle denotes unobserved confounders $A$. The ``$+$'' label on $Z \to D$ indicates a monotonic first-stage effect. All structural equations are otherwise nonparametric and non-additive.}
\label{fig:dag}
\end{figure}

Figure~\ref{fig:dag} displays the directed acyclic graph (DAG) corresponding to Assumption~\ref{ass:SEM}, where the ``$+$'' symbol on the edge $Z \to D$ denotes a monotonic relationship between the instrument $Z$ and the treatment $D$. Because $\epsilon_Z$ is independent of $(A, \epsilon_X, \epsilon_D, \epsilon_Y)$ and $Z = f_Z(X, \epsilon_Z)$, the structural model implies the conditional independence or conditional exogeneity condition:
\begin{equation} \label{eq:cond_indep}
(A, \epsilon_D, \epsilon_Y) \perp Z \mid X.
\end{equation}
Notice two key structural features of Assumption~\ref{ass:SEM}. First, equation~\eqref{eq:semY} imposes the \emph{exclusion restriction} that the instrument $Z$ does not enter the outcome structural function $f_Y$ directly, so $Z$ affects $Y$ only through its impact on the treatment $D$. Second, $A$ is permitted to cause $X$ directly, so $A$ and $X$ need not be independent; conditioning on $X$ blocks every backdoor path between $Z$ and $(D, Y)$ and yields condition~\eqref{eq:cond_indep}. The missing edge $A \to Z$ rules out a direct effect of $A$ on $Z$ after conditioning on $X$.

The structural equations~\eqref{eq:semY} and~\eqref{eq:semD} define the potential outcomes
\begin{equation*}
Y(d) := f_Y(d, X, A, \epsilon_Y), \qquad D(z) := f_D(z, X, A, \epsilon_D),
\end{equation*}
which represent counterfactual values under the interventions $\mathrm{set}(D = d)$ in equation~\eqref{eq:semY} and $\mathrm{set}(Z = z)$ in equation~\eqref{eq:semD}. The causal effect of interest is the structural derivative of $d \mapsto Y(d)$, given by $\partial_d Y(d) := \partial_d f_Y(d, X, A, \epsilon_Y)$.

\begin{example}[Return to Schooling]
Let $Y$ be log wage, $D$ be level of schooling, $A$ be an unobserved ability vector, $Z$ be a continuous schooling-cost shifter (such as distance to college or financial aid amount), and $X$ be individual background covariates. The structural function $f_Y$ is the wage equation, and $\partial_d Y(d)$ is the marginal return to schooling.
\end{example}

\begin{example}[Dose Response]
Consider a trial in which $Z$ is a continuous recommended medication dose, $D$ is the actual dose taken, and $Y$ is a health outcome. Let $A$ be a latent confounder affecting both adherence ($D \neq Z$) and health $Y$, and let $X$ denote baseline patient characteristics. The causal effect of interest is the marginal dose-response derivative $\partial_d Y(d)$.
\end{example}

\begin{example}[Market Demand]
Let $Y$ be equilibrium log-quantity and $D$ be equilibrium log-price determined by the simultaneous system
\begin{align*}
Y &= f^d(D, X, \epsilon^d), & Y &= f^s(D, X, Z, \epsilon^s), \\
Z &= f_Z(X, \epsilon_Z), & X &= f_X(\epsilon^d, \epsilon^s, \epsilon_X),
\end{align*}
where $f^d$ and $f^s$ are demand and supply functions, $Z$ is a monotonic supply shifter, $X$ are observed market covariates, and $(\epsilon^d, \epsilon^s)$ are demand and supply shocks that are independent of $(\epsilon_Z, \epsilon_X)$ but arbitrarily dependent on each other. If the equilibrium system uniquely determines $(Y, D)$, there exists a reduced-form structural price function $D = f_D(Z, X, \epsilon^d, \epsilon^s)$ solving $f^d(d, X, \epsilon^d) = f^s(d, X, Z, \epsilon^s)$. Setting $f_Y := f^d$ and $A := (\epsilon^d, \epsilon^s)$ produces an acyclic IV-SEM satisfying Assumption~\ref{ass:SEM}, where $\partial_d Y(d)$ is the price elasticity of demand and $X$ is allowed to depend on the structural shocks $(\epsilon^d, \epsilon^s)$.
\end{example}

\section{Identification of Weighted Average Causal Effects} \label{sec:id}

Under Assumption~\ref{ass:SEM}, the conditional average causal effects of $Z$ on $D$ and $Z$ on $Y$ are identified by conditioning on $X$. Define the first-stage conditional expectation $\gamma_D$ and the reduced-form conditional expectation $\gamma_Y$ by
\begin{equation} \label{eq:cef_def}
\gamma_D(z, x) := \Ep[D \mid Z = z, X = x], \qquad \gamma_Y(z, x) := \Ep[Y \mid Z = z, X = x].
\end{equation}
The following lemma connects the $z$-derivatives of these observed regression functions to the underlying structural derivatives. All regularity conditions (Assumption~\ref{ass:reg}) and identification proofs appear in Appendix~\ref{app:id}.

\begin{lemma}[Reduced-Form and First-Stage Derivatives] \label{lemma:id}
Under Assumptions~\ref{ass:SEM} and~\ref{ass:reg}, the observed regressions admit versions differentiable in the instrument at almost every observed point. Their slopes satisfy
\begin{equation*}
\partial_z \gamma_D(Z, X) = \Ep[\partial_z D(Z) \mid Z, X], \qquad \partial_z \gamma_Y(Z, X) = \Ep[\partial_d Y(D) \cdot \partial_z D(Z) \mid Z, X]
\end{equation*}
almost surely.
\end{lemma}

Dividing the reduced-form derivative by the first-stage derivative identifies the conditional Local Average Causal Effect (C-LACE).

\begin{theorem}[Conditional LACE] \label{thm:clace}
Under Assumptions~\ref{ass:SEM} and~\ref{ass:reg}, consider a stratum $(z,x)$ where $\partial_z\gamma_D(z,x)\ne0$. For $P_{Z,X}$-almost every such stratum,
\[
\theta(z,x):=\frac{\partial_z\gamma_Y(z,x)}{\partial_z\gamma_D(z,x)}
=\Ep\!\left[\left.
\frac{\partial_z D(Z)}{\partial_z\gamma_D(z,x)}\,\partial_d Y(D)
\,\right|\,Z=z,X=x\right].
\]
Under this conditional law, the random weight $\partial_z D(Z)/\partial_z\gamma_D(z,x)$ has mean $1$, and is nonnegative if individual first-stage slopes have a common sign under the conditional law given $(Z,X)=(z,x)$.
\end{theorem}

Theorem~\ref{thm:clace} extends the unconditional derivative-ratio identity of \citet[Lemma~2]{agi1995} to general IV-SEMs with covariates $X$. The local monotonicity assumption on the individual first-stage slopes imposes the weak inequalities $\Pr(\partial_z D(z) \geq 0 \mid Z = z, X = x) = 1$ or $\Pr(\partial_z D(z) \leq 0 \mid Z = z, X = x) = 1$, which permit non-compliers with $\partial_z D(z) = 0$ (Remark~\ref{rem:compliers}), while $\partial_z \gamma_D(z, x) \neq 0$ ensures a positive conditional probability of compliers ($\partial_z D(z) \neq 0$).

Aggregating across $(Z, X)$ produces two unconditional weighted average causal effects, depending on whether expectations are taken before or after forming the ratio.

\begin{corollary}[LACE1] \label{cor:lace1}
Suppose that the conditions of Lemma~\ref{lemma:id} hold, and further assume the following two conditions:
\begin{enumerate}[(i)]
    \item \emph{(First-Stage I and Integrability)} The first-stage derivative and compliance-weighted causal effect are integrable, and the average first-stage slope is nonzero. Specifically, $\Ep[|\partial_z D(Z)|] < \infty$, $\Ep[|\partial_d Y(D)\,\partial_z D(Z)|] < \infty$, and $\Ep[\partial_z D(Z)] \neq 0$.
    \item \emph{(Monotonicity I)} The first-stage derivative has a common sign across the entire population, in the sense that either $\Pr(\partial_z D(Z) \geq 0) = 1$ or $\Pr(\partial_z D(Z) \leq 0) = 1$.
\end{enumerate}
Then we have that the ratio of average derivatives identifies a compliance-weighted average causal effect. Namely,
\begin{equation*}
\theta_1 := \frac{\Ep[\partial_z \gamma_Y(Z, X)]}{\Ep[\partial_z \gamma_D(Z, X)]} = \Ep[W_1 \cdot \partial_d Y(D)], \qquad W_1 := \frac{\partial_z D(Z)}{\Ep[\partial_z D(Z)]},
\end{equation*}
where the weight $W_1$ is nonnegative and integrates to one, that is, $W_1 \geq 0$ almost surely and $\Ep[W_1] = 1$.
\end{corollary}

\begin{corollary}[LACE2] \label{cor:lace2}
Suppose that the conditions of Lemma~\ref{lemma:id} hold, and further assume the following two conditions:
\begin{enumerate}[(i)]
    \item \emph{(First-Stage II and Integrability)} The conditional average first-stage slope is nonzero almost surely and the compliance-weighted marginal effect is integrable, that is, $\Ep[\partial_z D(Z) \mid Z, X] \neq 0$ almost surely and $\Ep[|W_2 \cdot \partial_d Y(D)|] < \infty$, where
    \begin{equation*}
    W_2 := \frac{\partial_z D(Z)}{\Ep[\partial_z D(Z) \mid Z, X]}.
    \end{equation*}
    \item \emph{(Monotonicity II)} The first-stage derivative has a common sign within each $(Z, X)$ stratum, in the sense that, almost surely in $(Z, X)$,
    \begin{equation*}
    \Pr(\partial_z D(Z) \geq 0 \mid Z, X) = 1 \qquad \text{or} \qquad \Pr(\partial_z D(Z) \leq 0 \mid Z, X) = 1.
    \end{equation*}
\end{enumerate}
Then we have that the average ratio of derivatives identifies a compliance-weighted average causal effect. Namely,
\begin{equation*}
\theta_2 := \Ep\left[\frac{\partial_z \gamma_Y(Z, X)}{\partial_z \gamma_D(Z, X)}\right] = \Ep[W_2 \cdot \partial_d Y(D)],
\end{equation*}
where the weight $W_2$ is nonnegative and integrates to one, that is, $W_2 \geq 0$ almost surely and $\Ep[W_2] = 1$.
\end{corollary}

It is helpful to consider two special cases of these identification formulas:
\begin{enumerate}[1.]
    \item In the classical linear structural model $Y = \beta_D D + \beta_A' A + \epsilon_Y$ and $D = \pi_Z Z + \pi_A' A + \epsilon_D$ with $\pi_Z \neq 0$ \citep{wright1928}, both $\partial_z D(Z) = \pi_Z$ and $\partial_d Y(D) = \beta_D$ are constant, so $W_1 = W_2 = 1$ and $\theta_1 = \theta_2 = \beta_D$.
    \item When the first stage is additively separable in the instrument, $D = f_{D1}(Z, X) + f_{D2}(X, A, \epsilon_D)$, we have $\partial_z D(Z) = \partial_z f_{D1}(Z, X) = \Ep[\partial_z D(Z) \mid Z, X]$, so $W_2 \equiv 1$ and LACE2 recovers the unweighted average marginal effect $\theta_2 = \Ep[\partial_d Y(D)]$. Notice that $\Ep[\partial_d Y(D)]$ differs from the slope of the average dose--response curve $\partial_d \Ep[Y(d)]$ at a fixed level $d$: it corresponds to the policy experiment of marginally increasing treatment $D$ for every unit starting from its observed level (for instance, a uniform marginal price or tax shift).
\end{enumerate}

\begin{remark}[Complier Interpretation] \label{rem:compliers}
A unit with $\partial_z D(Z) = 0$ is locally unresponsive at its observed instrument value and receives zero weight (though a zero local derivative says nothing about how the same unit would respond to a larger change in $Z$). Under Monotonicity~I, assuming without loss of generality that $\Ep[\partial_z D(Z)] > 0$ (otherwise replace $Z$ by $-Z$), all responsive units have positive slopes $\partial_z D(Z) > 0$ almost surely and act as compliers; any stratum with zero mean slope consists entirely of locally unresponsive units and receives zero LACE1 weight. Under Monotonicity~II, the common sign of $\partial_z D(Z)$ may differ across disconnected $(Z, X)$ strata, so the conditional compliance weight equals the individual absolute slope $|\partial_z D(Z)|$ divided by the conditional mean absolute slope $\Ep[|\partial_z D(Z)| \mid Z, X]$, and LACE2 requires a nonzero mean slope almost surely.
\end{remark}

\begin{remark}[Importance Weights] \label{rem:importance_weights}
Any known bounded nonnegative importance weight $\omega(Z, X)$ with $\Ep[\omega(Z, X)] = 1$ can be incorporated directly by forming
\begin{equation*}
\theta_1^{\omega} := \frac{\Ep[\omega(Z, X)\,\partial_z \gamma_Y(Z, X)]}{\Ep[\omega(Z, X)\,\partial_z \gamma_D(Z, X)]}, \qquad
\theta_2^{\omega} := \Ep\left[\omega(Z, X)\,\frac{\partial_z \gamma_Y(Z, X)}{\partial_z \gamma_D(Z, X)}\right],
\end{equation*}
provided the weighted denominator for $\theta_1^\omega$ is nonzero and the local denominator and integrability conditions for $\theta_2^\omega$ hold on $\{\omega>0\}$. We set the weighted integrand equal to zero off that set. These weights can select a covariate subpopulation or downweight regions of weak first-stage variation.
\end{remark}

\begin{remark}[LACE1 versus LACE2] \label{rem:lace1_vs_lace2}
LACE1 and LACE2 present a clear trade-off between identification strength and estimation complexity. LACE1 is a ratio of two linear functionals, which makes it straightforward to estimate and directly amenable to weak-instrument robust inference, while its causal interpretation requires global monotonicity across all $(Z, X)$. Formally, LACE2 requires only local monotonicity within each $(Z, X)$ stratum, allowing the sign to change across covariate groups or across a zero-slope stratum of probability zero (for example, $D(z)=z^2$ has slopes of opposite signs on the two sides of zero for a continuous instrument on $[-1,1]$). LACE2 also recovers the unweighted average marginal effect under an additively separable first stage (see also \citealp{heckman-03, wong-21} and Local Indirect Least Squares in \citealp{schennach2012local}). The inference procedure in Section~\ref{sec:lace2} imposes the stronger lower bound $|\partial_z\gamma_D|\ge c_0>0$ to control estimation error in this ratio.
\end{remark}

\begin{remark}[Connection to Partially Linear IV and Misspecified PLB] \label{rem:comparison}
The partially linear IV estimand \citep{CHS:PnP, angrist1999empirical, agi2000},
\begin{equation*}
\theta_{\mathrm{PLIV}} := \frac{\Ep\big[Y(Z - \Ep[Z \mid X])\big]}{\Ep\big[D(Z - \Ep[Z \mid X])\big]},
\end{equation*}
admits a weighted-derivative representation under additional support and moment conditions. Suppose $Z \mid X = x$ has a positive density $f_x$ on a single interval carrying all its mass, the denominator is nonzero, and define $m_x := \Ep[Z \mid X = x]$ and $K_x(z) := \int_z^\infty (t - m_x) f_x(t)\,dt$. Assume that for each $V \in \{D, Y\}$, the expectations $\Ep[|(Z - m_X)V|] < \infty$ and $\Ep[K_X(Z)\,|\partial_z \gamma_V(Z, X)| / f_{Z\mid X}(Z \mid X)] < \infty$ are finite and the boundary terms $K_x(z)\,\gamma_V(z, x)$ vanish at both endpoints of the conditional support. Then $K_x \geq 0$ because its derivative $-(z - m_x)f_x(z)$ changes sign at $m_x$ and $K_x$ vanishes at both endpoints. Integrating by parts gives, for $V \in \{D, Y\}$,
\[
\Ep[(Z-m_X)V\mid X=x]
   =\int K_x(z)\,\partial_z\gamma_V(z,x)\,dz .
\]
Consequently $\theta_{\mathrm{PLIV}}$ weights the structural marginal effect by $\partial_z D(Z)K_X(Z)/f_{Z\mid X}(Z\mid X)$ divided by its expectation. If the conditional support of $Z \mid X = x$ consists of multiple disconnected intervals separated by gaps, integrating by parts on each interval leaves boundary terms at the gap endpoints, so $\theta_{\mathrm{PLIV}}$ also picks up finite jumps in the regression levels $\gamma_D$ and $\gamma_Y$ across those gaps.

The same integration-by-parts calculation extends to the partially linear-in-basis (PLB) estimand of Section~\ref{sec:plb} under misspecification: for any vector basis $B(Z, X)$ with residual $\tilde B(Z, X) := B(Z, X) - \Ep[B(Z, X) \mid X]$, the implied LACE1 numerator and denominator $\mu_B'\pi_V = \Ep[\alpha_{\mathrm{PLB}}(Z, X) V]$ with $\alpha_{\mathrm{PLB}} := \mu_B'\Ep[\tilde B \tilde B']^{-1}\tilde B$ weight $\partial_z \gamma_V(Z, X)$ by the kernel $K_{B,x}(z) := \int_z^\infty \alpha_{\mathrm{PLB}}(t, x) f_x(t)\,dt$ (which need not stay nonnegative everywhere when $K > 1$).

For comparison, take the conditional score $\alpha(Z,X):=-\partial_z\log f_{Z\mid X}(Z\mid X)$. If the density is differentiable, the requisite expectations are finite, and the density and its products with $\gamma_D$ and $\gamma_Y$ have zero net endpoint terms, integration by parts gives $\Ep[\alpha\mid X]=0$ and $\Ep[\alpha V]=\Ep[\partial_z\gamma_V]$. Thus, when the LACE1 denominator is nonzero,
\begin{equation*}
\theta_1 = \frac{\Ep[\alpha(Z, X)\,Y]}{\Ep[\alpha(Z, X)\,D]} = \frac{\Cov(\alpha(Z, X), Y)}{\Cov(\alpha(Z, X), D)},
\end{equation*}
which is the population linear IV (2SLS) estimand using $\alpha(Z, X)$ as the instrument and removes this density-tail factor. In the special case where $Z \mid X$ is homoskedastic Gaussian, $\alpha(Z, X)$ is proportional to $Z - \Ep[Z\mid X]$, and $\theta_{\mathrm{PLIV}}$ collapses identically to LACE1.
\end{remark}

\section{Estimation and Inference via Debiased Machine Learning} \label{sec:dml}

To make conditional exogeneity~\eqref{eq:cond_indep} plausible and make the specification flexible in practice, the covariate vector $X$ is often high-dimensional (either because many raw covariates are observed or because technical basis functions and interactions are included), calling for machine learning estimators of $\gamma_D$ and $\gamma_Y$. Plugging regularized ML estimates directly into the LACE formulas fails to achieve $\sqrt{n}$-consistency because regularization and overfitting biases enter at first order. Debiased Machine Learning (DML) eliminates this first-order bias by combining two ingredients: Neyman-orthogonal scores, whose Gateaux derivatives with respect to nuisance functions vanish at the truth, and cross-fitting, which removes own-observation overfitting bias by evaluating each score on observations held out from nuisance training.

Throughout this section, the estimation and inference results apply directly to the statistical functionals $\theta_1$ and $\theta_2$ defined in terms of $(\gamma_D, \gamma_Y)$, without re-imposing the structural causal assumptions of Section~\ref{sec:id} (which supply their causal interpretation). In all cross-fitting arguments, the number of folds $L$ is fixed, and fold sizes are proportional to $n$. We organize estimation into two parts. Section~\ref{sec:plb} analyzes a partially linear-in-basis specification (Model PLB) where derivatives with respect to $Z$ depend on a known low-dimensional basis $B(Z, X)$ and standard DML suffices. Sections~\ref{sec:poincare} through~\ref{sec:lace2} treat the fully nonparametric case, introducing the $k$-th order reverse Poincar\'e inequality and Automatic DML estimators for LACE1 and LACE2, and Section~\ref{sec:blp} summarizes Best Linear Predictor (BLP) heterogeneity curves.

\subsection{Semiparametric DML in the Partially Linear in Basis Model} \label{sec:plb}

We begin with a semiparametric model that captures nonlinear instrument effects while remaining fully nonparametric in the high-dimensional controls $X$. This specification is particularly convenient when the instrument exhibits limited discrete variation—as in our US gasoline application in Section~\ref{sec:emp_gas}, where log distance takes only 34 state-level values—because it smoothly interpolates slopes across observed support points.

\begin{definition}[Model PLB] \label{def:plb}
For $V \in \{D, Y\}$, the conditional expectations in~\eqref{eq:cef_def} satisfy
\begin{equation*}
\gamma_V(Z, X) = B(Z, X)'\pi_V + g_V(X),
\end{equation*}
where $B(Z, X) \in \mathbb{R}^K$ ($K \geq 1$) is a fixed, low-dimensional dictionary of known functions differentiable in $z$ (for example, the quadratic basis $B(Z) = (Z, Z^2)'$ or an interacted basis such as $B(Z, X) = (Z, Z^2, Z \cdot X_1)'$), $\pi_0 := (\pi_D', \pi_Y')' \in \mathbb{R}^{2K}$, and $g_D \in \mathcal{G}_D$, $g_Y \in \mathcal{G}_Y$ are nonparametric functions of $X$.
\end{definition}

Beyond the classical linear structural model $Y = bD + m_Y(X) + \epsilon_Y$, Model~PLB arises naturally whenever the first stage is partially linear in $Z$ (say $D = \pi_Z Z + m_D(X) + \epsilon_D$ with $\epsilon_D \perp Z \mid X$) and the structural outcome equation is polynomial or basis-linear in treatment, $Y = \sum_{j=1}^K b_j D^j + m_Y(X) + \epsilon_Y$, in which case both $\gamma_D$ and $\gamma_Y$ are exact polynomials in $Z$ with coefficients that may interact with $X$. More generally, $B(Z, X)$ provides a flexible low-dimensional approximation to smooth instrument responses while remaining fully nonparametric in $X$.

To construct Neyman-orthogonal scores for $\pi_0$, define the auxiliary conditional expectation $m_B(X) := \Ep[B(Z, X) \mid X] \in \mathcal{M}_B$. Notice why Model PLB avoids any derivative-norm machinery: because $\partial_z \gamma_V(Z, X) = \partial_z B(Z, X)'\pi_V$, differentiation acts only on the known basis $B(Z, X)$ and never on the nonparametric learners $(g_D, g_Y, m_B)$. Estimating $\pi_0$ therefore reduces to a pair of standard partially linear models, and setting $\mu_B := \Ep[\partial_z B(Z, X)]$ represents both causal estimands directly in terms of $\pi_0$:
\begin{equation*}
\theta_1 = \frac{\mu_B'\pi_Y}{\mu_B'\pi_D}, \qquad \theta_2 = \Ep\left[\frac{\partial_z B(Z, X)'\pi_Y}{\partial_z B(Z, X)'\pi_D}\right].
\end{equation*}

\begin{algorithm}[DML in Model PLB] \label{alg:plb}
Given i.i.d.\ data $\{W_i\}_{i=1}^n$:
\begin{enumerate}[1.]
    \item Randomly partition $\{1, \ldots, n\}$ into $L$ folds $\{\mathcal{I}_\ell\}_{\ell=1}^L$ of approximately equal size, with training complements $\mathcal{I}_\ell^c := \{1, \ldots, n\} \setminus \mathcal{I}_\ell$.
    \item For each fold $\ell \in \{1, \ldots, L\}$, train the nonparametric nuisance learners $\hat g_D^{[\ell]} \in \mathcal{G}_D$, $\hat g_Y^{[\ell]} \in \mathcal{G}_Y$, and $\hat m_B^{[\ell]} \in \mathcal{M}_B$ using only observations $i \in \mathcal{I}_\ell^c$. For example, one may estimate $\hat \ell_V^{[\ell]}(X) \approx \Ep[V \mid X]$ and $\hat m_B^{[\ell]}(X) \approx \Ep[B(Z, X) \mid X]$ on $\mathcal{I}_\ell^c$, obtain a preliminary training-fold estimate $\tilde\pi_V$ by regressing $V - \hat \ell_V^{[\ell]}(X)$ on $B(Z, X) - \hat m_B^{[\ell]}(X)$ on $\mathcal{I}_\ell^c$, and set $\hat g_V^{[\ell]}(X) := \hat \ell_V^{[\ell]}(X) - \hat m_B^{[\ell]}(X)'\tilde\pi_V$.
    \item Solve for $\hat\pi_D \in \mathbb{R}^K$ and $\hat\pi_Y \in \mathbb{R}^K$ as the roots (in $\varpi \in \mathbb{R}^K$) of the equations:
    \begin{align*}
    \frac{1}{n}\sum_{\ell=1}^L \sum_{i \in \mathcal{I}_\ell} \hat\psi_{D,i}^{[\ell]}(\varpi) &= 0, \qquad
    \hat\psi_{D,i}^{[\ell]}(\varpi) := \big(D_i - B(Z_i, X_i)'\varpi - \hat g_D^{[\ell]}(X_i)\big)\big(B(Z_i, X_i) - \hat m_B^{[\ell]}(X_i)\big), \\
    \frac{1}{n}\sum_{\ell=1}^L \sum_{i \in \mathcal{I}_\ell} \hat\psi_{Y,i}^{[\ell]}(\varpi) &= 0, \qquad
    \hat\psi_{Y,i}^{[\ell]}(\varpi) := \big(Y_i - B(Z_i, X_i)'\varpi - \hat g_Y^{[\ell]}(X_i)\big)\big(B(Z_i, X_i) - \hat m_B^{[\ell]}(X_i)\big).
    \end{align*}
    \item Form $\hat\pi := (\hat\pi_D', \hat\pi_Y')'$, set $\hat\psi_i := (\hat\psi_{D,i}^{[\ell]}(\hat\pi_D)',\, \hat\psi_{Y,i}^{[\ell]}(\hat\pi_Y)')'$ for $i \in \mathcal{I}_\ell$, and compute
    \begin{align*}
    \hat\Omega_\pi &:= \frac{1}{n}\sum_{i=1}^n \hat\psi_i \hat\psi_i', \qquad \hat J := \mathrm{diag}(\hat J_0, \hat J_0), \\
    \hat J_0 &:= \frac{1}{n}\sum_{\ell=1}^L \sum_{i \in \mathcal{I}_\ell} \big(B(Z_i, X_i) - \hat m_B^{[\ell]}(X_i)\big)B(Z_i, X_i)'.
    \end{align*}
    Define the influence function $\hat\varphi_{\pi,i} := \hat J^{-1}\hat\psi_i$, the variance estimator $\hat V_\pi := \hat J^{-1}\hat\Omega_\pi(\hat J^{-1})'$, and the sample average derivative $\hat\mu_B := n^{-1}\sum_{i=1}^n \partial_z B(Z_i, X_i)$.
    \item Compute the plug-in LACE1 and LACE2 point estimators
    \begin{equation*}
    \hat\theta_{1,\mathrm{PLB}} := \frac{\hat\mu_B'\hat\pi_Y}{\hat\mu_B'\hat\pi_D}, \qquad
    \hat\theta_{2,\mathrm{PLB}} := \frac{1}{n}\sum_{i=1}^n \frac{\partial_z B(Z_i, X_i)'\hat\pi_Y}{\partial_z B(Z_i, X_i)'\hat\pi_D}.
    \end{equation*}
\end{enumerate}
\end{algorithm}

Equivalently, \citet{robinson}'s direct partialling-out implementation avoids forming $\hat g_V^{[\ell]}$ explicitly by fitting $\hat\ell_V^{[\ell]}(X) \approx \Ep[V\mid X]$ and $\hat m_B^{[\ell]}(X)$ on $\mathcal{I}_\ell^c$ and residualizing both $V$ and $B(Z, X)$. Its score at coefficient $\varpi$ is
\[
 \big\{V-\hat\ell_V(X)-(B(Z, X)-\hat m_B(X))'\varpi\big\}\,
       (B(Z, X)-\hat m_B(X)).
\]
Each observation uses fitted values from its training fold. For this score use the empirical covariance of the residualized basis as the sample Jacobian. The relation $g_V=\ell_V-m_B'\pi_V$ gives the same oracle score as Algorithm~\ref{alg:plb}. Under the moment and nonsingularity conditions below, the same conclusions hold with uniformly bounded, $L^2$-consistent learners and the foldwise rate
\[
\|\hat m_B-m_B\|\big(\|\hat\ell_V-\ell_V\|+\|\hat m_B-m_B\|\big)
=o_p(n^{-1/2}).
\]
The second term in parentheses accounts for residualizing the basis inside the first factor of the score.

\begin{assumption}[Standard DML Conditions for Model PLB] \label{ass:plb}
Suppose that the following regularity and nuisance-rate conditions hold:
\begin{enumerate}[(i)]
    \item \emph{(Moments and Nonsingularity)} The sample $\{W_i\}_{i=1}^n$ is i.i.d., the random quantities $Y$, $D$, $B(Z, X)$, and $\partial_z B(Z, X)$ have finite fourth moments, and the instrument basis retains nondegenerate variation after conditioning on $X$, in the sense that the matrix $J_0 := \Ep[\Cov(B(Z, X) \mid X)]$ is nonsingular.
    \item \emph{(Boundedness and Nuisance Rates)} The nuisance classes $\mathcal{G}_D$, $\mathcal{G}_Y$, and $\mathcal{M}_B$ are uniformly bounded. Moreover, each cross-fitted nuisance learner is consistent in $L^2$ and the product of outcome and instrument nuisance errors vanishes faster than $n^{-1/2}$. Namely, for each fold $\ell \in \{1, \ldots, L\}$ and each $V \in \{D, Y\}$, we have that
    \begin{align*}
    \|\hat g_V^{[\ell]} - g_V\| &\overset{p}{\to} 0, \qquad \|\hat m_B^{[\ell]} - m_B\| \overset{p}{\to} 0, \\
    \sqrt{n}\,\|\hat g_V^{[\ell]} - g_V\|\|\hat m_B^{[\ell]} - m_B\| &\overset{p}{\to} 0.
    \end{align*}
\end{enumerate}
\end{assumption}

When the first-stage slope $\mu_B'\pi_D$ is close to zero, standard Wald confidence intervals based on the ratio $\hat\mu_B'\hat\pi_Y / \hat\mu_B'\hat\pi_D$ can suffer severe size distortion. Anderson--Rubin (AR) inference avoids dividing by a near-zero denominator by testing the linear hypothesis $\mu_B'\pi_Y - t\,\mu_B'\pi_D = 0$ for each candidate value $t \in \mathbb{R}$ and collecting all values that are not rejected. Part~(b) of Theorem~\ref{thm:plb} establishes the validity of this robust confidence region for LACE1 alongside standard Wald inference for LACE1 and LACE2.

\begin{theorem}[DML Inference in Model PLB] \label{thm:plb}
Suppose Model PLB (Definition~\ref{def:plb}) and Assumption~\ref{ass:plb} hold. Let $\psi(W; \pi_0) := (\psi_D(W; \pi_D)',\, \psi_Y(W; \pi_Y)')'$ with $\psi_V(W; \pi_V) := (V - B(Z, X)'\pi_V - g_V(X))(B(Z, X) - m_B(X))$ ($V \in \{D, Y\}$), and let $\varphi_\pi(W) := \mathrm{diag}(J_0^{-1}, J_0^{-1})\psi(W; \pi_0)$ be the oracle influence function of $\hat\pi = (\hat\pi_D', \hat\pi_Y')'$. Then $\sqrt{n}(\hat\pi - \pi_0) \overset{d}{\to} N(0, V_\pi)$ with $V_\pi := \Var(\varphi_\pi(W))$ and $\hat V_\pi \overset{p}{\to} V_\pi$. Moreover:
\begin{enumerate}[(a)]
    \item \emph{(LACE1 Wald Inference)} If $|\mu_B'\pi_D| \geq c_0 > 0$, then
    \begin{align*}
    \sqrt{n}\big(\hat\theta_{1,\mathrm{PLB}} - \theta_1\big) &\overset{d}{\to} N(0, V_{1,\mathrm{PLB}}), \\
    \hat V_{1,\mathrm{PLB}} := \frac{1}{n}\sum_{i=1}^n \hat\phi_{1,i}^2 &\overset{p}{\to} V_{1,\mathrm{PLB}} := \Var(\phi_1(W)),
    \end{align*}
    where
    \begin{align*}
    \phi_1(W) &:= D_\mu'(\partial_z B(Z, X) - \mu_B) + D_\pi' \varphi_\pi(W), \\
    \hat\phi_{1,i} &:= \hat D_\mu'(\partial_z B(Z_i, X_i) - \hat\mu_B) + \hat D_\pi' \hat\varphi_{\pi,i}, \\
    D_\mu &:= \frac{\pi_Y}{\mu_B'\pi_D} - \frac{(\mu_B'\pi_Y)\,\pi_D}{(\mu_B'\pi_D)^2}, \\
    D_\pi &:= \left(-\frac{\mu_B'\pi_Y}{(\mu_B'\pi_D)^2}\,\mu_B',\; \frac{1}{\mu_B'\pi_D}\,\mu_B'\right)',
    \end{align*}
    and $\hat D_\mu, \hat D_\pi$ are the sample plug-in counterparts. Hence the confidence interval
    \begin{equation*}
    \mathrm{CI}_{1-\tau} := \left[\hat\theta_{1,\mathrm{PLB}} \pm z_{1-\tau/2}\sqrt{\hat V_{1,\mathrm{PLB}}/n}\right]
    \end{equation*}
    covers $\theta_1$ with probability $1-\tau+o(1)$ if $V_{1,\mathrm{PLB}}>0$.
    \item \emph{(Weak-Instrument Robust AR Inference for LACE1)} Without requiring $\mu_B'\pi_D$ to be bounded away from zero, define for each $t \in \mathbb{R}$
    \begin{align*}
    \hat\phi_{\mathrm{AR},i}(t) &:= (\hat\pi_Y - t\hat\pi_D)'(\partial_z B(Z_i, X_i) - \hat\mu_B) + M_\pi(t; \hat\mu_B)' \hat\varphi_{\pi,i}, \\
    M_\pi(t; \mu)' &:= (-t\mu',\, \mu'),
    \end{align*}
    and $\hat V_{\mathrm{AR}}(t) := n^{-1}\sum_{i=1}^n \hat\phi_{\mathrm{AR},i}(t)^2$. Then the Anderson--Rubin robust confidence region
    \begin{equation*}
    \mathrm{RCR}_{1-\tau} := \left\{t \in \mathbb{R} : |\hat\mu_B'\hat\pi_Y-t\hat\mu_B'\hat\pi_D|\le z_{1-\tau/2}\sqrt{\hat V_{\mathrm{AR}}(t)/n}\right\}
    \end{equation*}
    contains each fixed $t$ satisfying $\mu_B'(\pi_Y-t\pi_D)=0$ with probability $1-\tau+o(1)$ if $V_{\mathrm{AR}}(t)>0$. When $\mu_B'\pi_D\ne0$, this gives coverage of the ratio $\theta_1$. Here $V_{\mathrm{AR}}(t) := \Var(\phi_{\mathrm{AR}}(W; t))$ and $\phi_{\mathrm{AR}}(W; t) := (\pi_Y - t\pi_D)'(\partial_z B(Z, X) - \mu_B) + M_\pi(t; \mu_B)'\varphi_\pi(W)$.
    \item \emph{(LACE2 Inference in Model PLB)} Suppose $|\partial_z B(Z, X)'\pi_D| \geq c_0 > 0$ almost surely and $\partial_z B(Z, X)$ is bounded. Then
    \begin{align*}
    \sqrt{n}\big(\hat\theta_{2,\mathrm{PLB}} - \theta_2\big) &\overset{d}{\to} N(0, V_{2,\mathrm{PLB}}), \\
    \hat V_{2,\mathrm{PLB}} := \frac{1}{n}\sum_{i=1}^n \hat\phi_{2,i}^2 &\overset{p}{\to} V_{2,\mathrm{PLB}} := \Var(\phi_2(W)),
    \end{align*}
    where
    \begin{align*}
    \phi_2(W) &:= \frac{\partial_z B(Z, X)'\pi_Y}{\partial_z B(Z, X)'\pi_D} - \theta_2 + G_\pi' \varphi_\pi(W), \\
    G_\pi &:= \Ep\left[\left(-\frac{\partial_z B(Z, X)'\pi_Y}{(\partial_z B(Z, X)'\pi_D)^2}\,\partial_z B(Z, X)',\; \frac{1}{\partial_z B(Z, X)'\pi_D}\,\partial_z B(Z, X)'\right)'\right],
    \end{align*}
    and $\hat\phi_{2,i}$ replaces $(\pi_D, \pi_Y, \theta_2, G_\pi, \varphi_\pi)$ by their sample plug-in estimators. The corresponding Wald interval has limiting coverage $1-\tau$ if $V_{2,\mathrm{PLB}}>0$.
\end{enumerate}
\end{theorem}

Both PLB targets average over the population distribution of $(Z, X)$. For LACE1, estimating this distribution contributes $D_\mu'(\partial_zB(Z, X)-\mu_B)$ to the influence function. For LACE2 it contributes the local ratio minus its expectation. These terms enter the variance jointly with the coefficient estimates.

Part~(b) also extends to weak-instrument sequences of data-generating distributions $P_n$ (with i.i.d.\ observations for each $n$). Specifically, assume bounded coefficient vectors, a common positive lower eigenvalue bound for $J_0$, uniform bounds on the nuisance classes and on the $(4+\eta)$-th moments in Assumption~\ref{ass:plb}(i) for some $\eta>0$, and the stated nuisance rates along $\{P_n\}$. For any null sequence $t_n$ satisfying $\mu_B'(\pi_Y-t_n\pi_D)=0$ under $P_n$ with $V_{\mathrm{AR}}(t_n)/(1+t_n^2)$ bounded away from zero, the probability that $\mathrm{RCR}_{1-\tau}$ contains $t_n$ converges to $1-\tau$, even when $\mu_B'\pi_D \to 0$ at any rate.

In particular, when $\mu_B'\pi_D = \mu_B'\pi_Y = 0$ so that the ratio $\theta_1$ is undefined, every $t \in \mathbb{R}$ satisfies the tested linear null $\mu_B'(\pi_Y - t\pi_D) = 0$ and is included in $\mathrm{RCR}_{1-\tau}$ with limiting probability $1-\tau$.

\subsection{Nonparametric Derivatives via a \texorpdfstring{$k$-th}{k-th} Order Reverse Poincar\'e Inequality} \label{sec:poincare}

We now drop the parametric structure in $Z$ and estimate $\gamma_D(Z, X)$ and $\gamma_Y(Z, X)$ completely nonparametrically. Here we encounter a fundamental obstacle: fitting regression levels accurately does not automatically guarantee accurate slopes, because a small, wiggly perturbation can match $\gamma$ closely in $L^2$ while having large derivatives. Formally, differentiation $g \mapsto \partial_z g$ is an unbounded operator on $L^2(P_{Z,X})$, so a naive mean-square continuity bound $\Ep[(\partial_z g)^2] \leq M\|g\|^2$ fails on general nonparametric function classes: for instance, for large frequency $\omega$, $g(z) = \omega^{-1}\sin(\omega z)$ has tiny $L^2$ norm ($\|g\| \asymp \omega^{-1}$) while its slope remains of order one ($\|\partial_z g\| \asymp 1$).

To translate standard $L^2$ regression convergence rates for $\hat\gamma_V - \gamma_V$ into $L^2$ convergence rates for $\partial_z(\hat\gamma_V - \gamma_V)$, we need smoothness in $z$. A simple scaling heuristic predicts the exact exponent for any integer smoothness order $k \geq 2$. Consider a smooth oscillation $g(z) = a\sin(\omega z)$ with amplitude $a > 0$ and frequency $\omega > 0$. Its $L^2$ norm scales as $\|g\| \asymp a$, its first derivative scales as $\|\partial_z g\| \asymp a\omega$, and its $k$-th derivative scales as $\|\partial_z^k g\| \asymp a\omega^k$. Solving the ratio $\|\partial_z^k g\| / \|g\| \asymp \omega^k$ for $\omega \asymp (\|\partial_z^k g\| / \|g\|)^{1/k}$ and substituting into $\|\partial_z g\|^2 \asymp a^2\omega^2$ yields
\begin{equation*}
\|\partial_z g\|^2 \asymp \|g\|^2 \left(\frac{\|\partial_z^k g\|}{\|g\|}\right)^{2/k} = \|\partial_z^k g\|^{2/k}\|g\|^{2(k-1)/k}.
\end{equation*}
Thus $k$-th order smoothness in $z$ should yield mean-square continuity with exponent $q = (k-1)/k$, generalizing the second-order exponent $q = 1/2$ in Lemma~B.3 of \citet{chernozhukov2021simple} while requiring only first-order differentiability of the conditional density $f_{Z\mid X}$.

\begin{assumption}[Conditional Density and $k$-th Order Smoothness] \label{ass:poincare}
Fix an integer smoothness order $k \geq 2$. We assume that the conditional distribution of $Z$ given $X$ and the difference classes $\Delta\mathcal{G}_V := \{g_1 - g_2 : g_1, g_2 \in \mathcal{G}_V\}$ (for $V \in \{D, Y\}$) satisfy the following three conditions:
\begin{enumerate}[(i)]
    \item \emph{(Bounded Conditional Score)} For almost every $x$ in the support of $X$, the conditional law has a density $f_{Z\mid X}(z\mid x)$ concentrated on a union of disjoint open intervals, positive and continuously differentiable on each interval. Its score is uniformly bounded, that is, $s(z, x) := -\partial_z \log f_{Z\mid X}(z \mid x)$ satisfies $\|s\|_\infty \leq C_s < \infty$.
    \item \emph{($k$-th Order Smoothness in $z$)} Every function $g \in \Delta\mathcal{G}_V$ is $k$ times continuously differentiable in $z$ with square-integrable lower-order derivatives and uniformly bounded $k$-th derivative in $L^2$; that is, $\partial_z^j g \in L^2(P_{Z,X})$ for every $j \in \{0, 1, \ldots, k-1\}$ and $\sup_{g \in \Delta\mathcal{G}_V}\|\partial_z^k g\| \leq M_k < \infty$.
    \item \emph{(Boundary Vanishing)} For almost every $x$ and every order $j \in \{1, \ldots, k-1\}$, the weighted derivative product $(\partial_z^{j-1} g(z, x))(\partial_z^j g(z, x))\,f_{Z\mid X}(z \mid x)$ tends to zero at each finite or infinite endpoint of every such interval.
\end{enumerate}
\end{assumption}

\begin{lemma}[$k$-th Order Reverse Poincar\'e Inequality] \label{lemma:poincare_k}
Suppose that Assumption~\ref{ass:poincare} holds for an integer $k \geq 2$. Then we have that the $L^2$ norm of the first derivative is controlled by the $L^2$ norms of the function itself and its $k$-th derivative. Namely, there exist explicit universal constants $A_k, B_k > 0$ depending only on $k$ (with $A_2^2 = 1$, $B_2^2 = 2$, and $A_3^2 = 10$, $B_3^2 = 6$) such that for every $g \in \Delta\mathcal{G}_V$, we have that
\begin{equation} \label{eq:poincare_k}
\Ep\big[\{\partial_z g(Z, X)\}^2\big] \leq A_k^2 C_s^2 \|g\|^2 + B_k^2 \|\partial_z^k g\|^{2/k} \|g\|^{2(k-1)/k}.
\end{equation}
In particular, if $\|g\| \leq 1$, then we obtain the mean-square continuity bound with exponent $q = (k-1)/k$; that is,
\begin{equation} \label{eq:msc_qk}
\Ep\big[\{\partial_z g(Z, X)\}^2\big] \leq \bar Q_k \, \big(\Ep[g(Z, X)^2]\big)^{(k-1)/k}, \qquad \bar Q_k := A_k^2 C_s^2 + B_k^2 M_k^{2/k}.
\end{equation}
\end{lemma}

Notice that under the orthogonal decomposition $g(Z, X) = h(Z, X) + k(X)$ with $k(X) := \Ep[g(Z, X) \mid X]$, we have $\partial_z g = \partial_z h$, $\partial_z^k g = \partial_z^k h$, and $\|h\| \leq \|g\|$. Applying Lemma~\ref{lemma:poincare_k} directly to $h$ shows that the $L^2$ error of the first derivative is governed solely by the $Z$-varying component $h(Z, X) = g(Z, X) - \Ep[g(Z, X) \mid X]$, not by purely $X$-dependent level differences $k(X)$.

For LACE1, interpolation makes the centered derivative error negligible in a held-out sample mean as soon as $\|\hat\gamma_V-\gamma_V\|=o_p(1)$. The usual regression--Riesz product condition controls its bias.

For LACE2, the first-stage slope also enters the denominator. Its squared estimation error and its product with the reduced-form slope error must have expectations of order $o_p(n^{-1/2})$. A sufficient condition is that both derivative errors are $o_p(n^{-1/4})$ in $L^2$. By~\eqref{eq:msc_qk} applied to the $Z$-varying component $h_V := (\hat\gamma_V - \gamma_V) - \Ep[\hat\gamma_V - \gamma_V \mid X]$, the rate $\|h_V\| = o_p(n^{-k/(4(k-1))})$ (and hence $\|\hat\gamma_V - \gamma_V\| = o_p(n^{-k/(4(k-1))})$) suffices. For $k=2$ this particular argument requires $o_p(n^{-1/2})$, for $k=3$ it requires $o_p(n^{-3/8})$, and for $k=4$ it requires $o_p(n^{-1/3})$. Direct control of the fitted slopes can yield other sufficient conditions.

\subsection{Nonparametric Auto-DML for LACE1} \label{sec:lace1}

Define the vector of average first-stage and reduced-form derivatives $\beta := (\beta_D, \beta_Y)'$ by
\begin{equation*}
\beta_D := \Ep[\partial_z \gamma_D(Z, X)], \qquad \beta_Y := \Ep[\partial_z \gamma_Y(Z, X)], \qquad \theta_1 = \frac{\beta_Y}{\beta_D}.
\end{equation*}
To construct a Neyman-orthogonal score for $\beta_D$ and $\beta_Y$, we next represent the average-derivative functional as an $L^2$ inner product via integration by parts. Whereas the boundary condition in the reverse Poincar\'e interpolation inequality (Assumption~\ref{ass:poincare}(iii)) controls products of consecutive derivatives, representing an average derivative as an inner product requires a separate boundary condition on the levels of the test functions. For a differentiable weight $v(z, x)$, weighted integration by parts (Lemma~\ref{lemma:adjoint}) yields $\Ep[(\partial_z h)\,v] = \Ep[h\,(s v - \partial_z v)]$ whenever the net boundary contribution of $h(z, x)v(z, x)f_{Z\mid X}(z \mid x)$ vanishes conditionally on $X$ and both integrands $(\partial_z h)\,v$ and $h\,(s v - \partial_z v)$ are absolutely integrable.

Call a direction $h$ \emph{admissible for $v$} when these integration-by-parts conditions hold (vanishing at each endpoint suffices). If the regression directions and the test functions used in Riesz regression are admissible for $v=1$, the conditional score
\begin{equation} \label{eq:rr_lace1}
\alpha(Z,X):=-\partial_z\log f_{Z\mid X}(Z\mid X)
\end{equation}
satisfies $\Ep[\partial_z h]=\Ep[\alpha h]$ on these functions. More generally, when the regression spaces $\mathcal{G}_D, \mathcal{G}_Y$ lie in a proper closed linear subspace $\mathcal{H} \subset L^2(P_{Z,X})$ of admissible directions, the minimum-norm Riesz representer is the orthogonal projection $\Pi_{\mathcal{H}}\alpha$ of the conditional score $\alpha$ onto $\mathcal{H}$; if $\mathcal{H}$ is dense in $L^2(P_{Z,X})$, the representer is $\alpha$ itself. The distinction matters both on bounded intervals (for a uniform instrument on $[0,1]$, the score is zero in the interior, whereas $\Ep[h'(Z)]=h(1)-h(0)$ for a general smooth $h$) and for efficiency comparisons across models (for instance, Model~PLB restricts $\mathcal{H}$ to functions of the form $B(Z, X)'\pi + g(X)$, yielding a smaller-norm projected representer than unrestricted Auto-DML; see Remark~\ref{rem:var_comp}(ii)).

For inference it suffices to have a bounded representer $\alpha$ satisfying the moment identity on the regression differences $\Delta\mathcal{G}_V$ and Riesz test functions, including when the explicit density score does not represent them.

In Algorithms~\ref{alg:lace1} and~\ref{alg:lace2}, the Riesz learner class $\mathcal{A}$ (or $\mathcal{A}_Y, \mathcal{A}_D$) should be chosen to approximate this minimal representer (matching the structural subspace $\mathcal{H}$ when $\mathcal{G}_V$ is restricted, or a flexible nonparametric class when $\mathcal{G}_V$ is unrestricted). Auto-DML learns $\alpha$ directly by minimizing the empirical counterpart of the Riesz risk $\Ep[a^2 - 2\partial_z a]$ \citep{chernozhukov2018automatic, chernozhukov2021automatic}, which equals $\Ep[(a-\alpha)^2] - \Ep[\alpha^2]$ on all test functions $a$ satisfying the moment identity $\Ep[\partial_z a] = \Ep[\alpha a]$. Moreover, because the target linear functional $\gamma \mapsto \Ep[\partial_z \gamma(Z, X)]$ is identical for both $D$ and $Y$, a single Riesz representer $\alpha$ debiases both components.

\begin{algorithm}[Auto-DML for LACE1] \label{alg:lace1}
Given i.i.d.\ data $\{W_i\}_{i=1}^n$:
\begin{enumerate}[1.]
    \item Randomly partition $\{1, \ldots, n\}$ into $L$ folds $\{\mathcal{I}_\ell\}_{\ell=1}^L$ of approximately equal size.
    \item For each fold $\ell \in \{1, \ldots, L\}$:
    \begin{enumerate}[(i)]
        \item Using only $i \in \mathcal{I}_\ell^c$, train nonparametric regression learners $\hat\gamma_D^{[\ell]} \in \mathcal{G}_D$, $\hat\gamma_Y^{[\ell]} \in \mathcal{G}_Y$, and the automatic Riesz representer learner
        \begin{equation*}
        \hat\alpha^{[\ell]} := \arg\min_{a \in \mathcal{A}} \left\{\frac{1}{|\mathcal{I}_\ell^c|} \sum_{i \in \mathcal{I}_\ell^c} \big(a(Z_i, X_i)^2 - 2\partial_z a(Z_i, X_i)\big) + \hat R(a)\right\},
        \end{equation*}
        where $\hat R(a)$ is a regularization penalty.
        \item For each $i \in \mathcal{I}_\ell$ and $V \in \{D, Y\}$, evaluate the debiased score
        \begin{equation*}
        \hat\psi_{V,i} := \partial_z \hat\gamma_V^{[\ell]}(Z_i, X_i) + \hat\alpha^{[\ell]}(Z_i, X_i)\big(V_i - \hat\gamma_V^{[\ell]}(Z_i, X_i)\big),
        \end{equation*}
        and collect $\hat\psi_i := (\hat\psi_{D,i}, \hat\psi_{Y,i})'$.
    \end{enumerate}
    \item Compute the average-derivative estimator $\hat\beta = (\hat\beta_D, \hat\beta_Y)'$, its covariance estimator $\hat\Omega$, and the Auto-DML LACE1 point estimator $\hat\theta_1$:
    \begin{equation*}
    \hat\beta := \frac{1}{n}\sum_{i=1}^n \hat\psi_i, \qquad
    \hat\Omega := \frac{1}{n}\sum_{i=1}^n (\hat\psi_i - \hat\beta)(\hat\psi_i - \hat\beta)', \qquad
    \hat\theta_1 := \frac{\hat\beta_Y}{\hat\beta_D}.
    \end{equation*}
\end{enumerate}
\end{algorithm}

\begin{theorem}[Auto-DML for LACE1] \label{thm:lace1}
Suppose a bounded $\alpha$ satisfies $\Ep[\partial_z h]=\Ep[\alpha h]$ for every regression difference and Riesz test function, and Assumption~\ref{ass:poincare} holds for some integer $k\ge2$ with $\gamma_D \in \mathcal{G}_D$ and $\gamma_Y \in \mathcal{G}_Y$, so that the $k$-th order reverse Poincar\'e bound~\eqref{eq:msc_qk} holds with exponent $q = (k-1)/k$. Further assume the following two conditions:
\begin{enumerate}[(i)]
    \item \emph{(Boundedness and Moments)} The Riesz representer class $\mathcal{A}$ is uniformly bounded, that is, $\sup_{a \in \mathcal{A}} \|a\|_\infty \leq \bar\alpha < \infty$, the conditional variances $\Var(D \mid Z, X)$ and $\Var(Y \mid Z, X)$ are bounded almost surely, and for each $V \in \{D, Y\}$ the oracle score
    \begin{equation*}
    \psi_{V,0}(W) := \partial_z \gamma_V(Z, X) + \alpha(Z, X)\big(V - \gamma_V(Z, X)\big) - \beta_V
    \end{equation*}
    has finite fourth moment, and the stacked score vector $\psi_0(W) := (\psi_{D,0}(W), \psi_{Y,0}(W))'$ has nonsingular covariance $\Omega := \Ep[\psi_0(W)\psi_0(W)']$.
    \item \emph{(Nuisance Rates)} Each regression and Riesz learner is consistent in $L^2$, and the product of their estimation errors vanishes faster than $n^{-1/2}$. Namely, for each fold $\ell \in \{1, \ldots, L\}$ and each $V \in \{D, Y\}$, we have that
    \begin{align*}
    \|\hat\gamma_V^{[\ell]} - \gamma_V\| &\overset{p}{\to} 0, \qquad \|\hat\alpha^{[\ell]} - \alpha\| \overset{p}{\to} 0, \\
    \sqrt{n}\,\|\hat\gamma_V^{[\ell]} - \gamma_V\|\,\|\hat\alpha^{[\ell]} - \alpha\| &\overset{p}{\to} 0.
    \end{align*}
\end{enumerate}
Then we have that the cross-fitted Auto-DML vector of average derivatives is asymptotically normal and its covariance estimator is consistent. Namely,
\begin{equation*}
\sqrt{n}(\hat\beta - \beta) \overset{d}{\to} N(0, \Omega) \qquad \text{and} \qquad \hat\Omega \overset{p}{\to} \Omega.
\end{equation*}
\end{theorem}

The product condition concerns the pair of learners actually used. Its verification depends on the complexity of their function classes, the approximation error, and the regularization choice \citep{chernozhukov2021simple,chernozhukov2021automatic}.

\begin{corollary}[Wald and Weak-IV Robust AR Inference for LACE1] \label{cor:lace1_inf}
Suppose that the conditions of Theorem~\ref{thm:lace1} hold.
\begin{enumerate}[(a)]
    \item \emph{(Wald Inference)} If $|\beta_D| \geq c_0 > 0$, define
    \begin{align*}
    D_\beta &:= \left(-\frac{\beta_Y}{\beta_D^2},\; \frac{1}{\beta_D}\right)', \qquad \hat D_\beta := \left(-\frac{\hat\beta_Y}{\hat\beta_D^2},\; \frac{1}{\hat\beta_D}\right)', \\
    V_1 &:= D_\beta'\Omega D_\beta, \qquad \hat V_1 := \hat D_\beta'\hat\Omega \hat D_\beta.
    \end{align*}
    Then $\sqrt{n}(\hat\theta_1 - \theta_1) \overset{d}{\to} N(0, V_1)$, $\hat V_1 \overset{p}{\to} V_1$, and the confidence interval
    \begin{equation*}
    \mathrm{CI}_{1-\tau} := \left[\hat\theta_1 \pm z_{1-\tau/2}\sqrt{\hat V_1 / n}\right]
    \end{equation*}
    covers $\theta_1$ with probability $1 - \tau + o(1)$.
    \item \emph{(Weak-Instrument Robust AR Inference)} Without assuming $\beta_D$ is bounded away from zero, define $H(t) := (-t, 1)'$ and $\hat V_1(t) := H(t)'\hat\Omega H(t)$. Then the Anderson--Rubin robust confidence region
    \begin{equation*}
    \mathrm{RCR}_{1-\tau} := \left\{t \in \mathbb{R} : |\hat\beta_Y-t\hat\beta_D|\le z_{1-\tau/2}\sqrt{\hat V_1(t)/n}\right\}
    \end{equation*}
    contains each fixed $t$ satisfying $H(t)'\beta=0$ with probability $1-\tau+o(1)$ (without requiring $\beta_D \neq 0$, and in particular covering $\theta_1$ whenever $\beta_D\ne0$). The same coverage holds along sequences of data-generating distributions $P_n$ (with i.i.d.\ observations for each $n$) for null values $t_n$ satisfying $H(t_n)'\beta = 0$ if the smoothness, boundedness, and fourth-moment bounds hold with common constants, the nuisance rates hold along $\{P_n\}$, and $H(t_n)'\Omega H(t_n)/(1+t_n^2)$ stays bounded away from zero, allowing $\beta_D \to 0$ at any rate.
\end{enumerate}
\end{corollary}

\subsection{Nonparametric Auto-DML for LACE2} \label{sec:lace2}

Because $\theta_2 = \Ep[\partial_z \gamma_Y(Z, X) / \partial_z \gamma_D(Z, X)]$ is a nonlinear ratio of $(\gamma_D, \gamma_Y)$, constructing its Neyman-orthogonal score requires linearizing the ratio with respect to small perturbations $h_Y$ and $h_D$. Along differentiable paths whose first-stage slopes remain separated from zero and whose difference quotients of the ratio admit an integrable envelope, we may differentiate the expectation. Applying the ordinary quotient rule pointwise (varying $\gamma_Y$ scales $\partial_z h_Y$ by $1/\partial_z \gamma_D$, while varying $\gamma_D$ scales $\partial_z h_D$ by $-\partial_z \gamma_Y / \{\partial_z \gamma_D\}^2$) gives the two directional (Gateaux) derivatives and their Riesz representers:
\begin{align*}
D_{\gamma_Y}\theta_2[h_Y] &= \Ep\left[\frac{\partial_z h_Y(Z, X)}{\partial_z \gamma_D(Z, X)}\right] = \Ep[\alpha_Y(Z, X)\, h_Y(Z, X)], \\
D_{\gamma_D}\theta_2[h_D] &= \Ep\left[-\frac{\partial_z \gamma_Y(Z, X)}{\{\partial_z \gamma_D(Z, X)\}^2}\,\partial_z h_D(Z, X)\right] = \Ep[\alpha_D(Z, X)\, h_D(Z, X)].
\end{align*}
Write $v_Y:=1/\partial_z\gamma_D$ and $v_D:=-\partial_z\gamma_Y/(\partial_z\gamma_D)^2$. If the regressions are twice continuously differentiable in $z$ and the regression directions and Riesz test functions for component $V$ are admissible for $v_V$, Lemma~\ref{lemma:adjoint} gives the representer $\alpha_V=s v_V-\partial_z v_V$. In full,
\begin{align}
\alpha_Y(Z, X) &= \frac{-\partial_z \log f_{Z\mid X}(Z\mid X)}{\partial_z \gamma_D(Z, X)} + \frac{\partial_z^2 \gamma_D(Z, X)}{\{\partial_z \gamma_D(Z, X)\}^2}, \label{eq:alphaY} \\
\alpha_D(Z, X) &= \frac{\partial_z \log f_{Z\mid X}(Z\mid X)\,\partial_z \gamma_Y(Z, X) + \partial_z^2 \gamma_Y(Z, X)}{\{\partial_z \gamma_D(Z, X)\}^2} \notag \\
&\quad - 2\,\frac{\partial_z \gamma_Y(Z, X)\,\partial_z^2 \gamma_D(Z, X)}{\{\partial_z \gamma_D(Z, X)\}^3}. \label{eq:alphaD}
\end{align}

Directly estimating equations~\eqref{eq:alphaY} and~\eqref{eq:alphaD} by plug-in would require estimating conditional scores and second derivatives. Auto-DML avoids this by learning $\alpha_Y$ and $\alpha_D$ via Riesz regression. Notice, however, that the Riesz loss for $\alpha_Y$ and $\alpha_D$ depends on the unknown first-stage and reduced-form derivatives $\partial_z \gamma_D$ and $\partial_z \gamma_Y$. Training $(\hat\gamma_D, \hat\gamma_Y)$ and $(\hat\alpha_Y, \hat\alpha_D)$ on the same observations can introduce own-observation bias in the Riesz risk. Algorithm~\ref{alg:lace2} eliminates this bias through nested cross-fitting, splitting each training complement $\mathcal{I}_\ell^c$ into two disjoint subfolds so that $\hat\gamma^{[\ell]}$ is independent of the sample used to fit $\hat\alpha^{[\ell]}$, and both are independent of the evaluation fold $\mathcal{I}_\ell$.

\begin{algorithm}[Auto-DML for LACE2 with Nested Cross-Fitting] \label{alg:lace2}
Given i.i.d.\ data $\{W_i\}_{i=1}^n$:
\begin{enumerate}[1.]
    \item Randomly partition $\{1, \ldots, n\}$ into $L$ folds $\{\mathcal{I}_\ell\}_{\ell=1}^L$ of approximately equal size. For each $\ell$, further partition the training complement $\mathcal{I}_\ell^c$ into two disjoint subfolds $\mathcal{I}_{\ell,1}^c$ and $\mathcal{I}_{\ell,2}^c$ of approximately equal size.
    \item For each fold $\ell \in \{1, \ldots, L\}$:
    \begin{enumerate}[(i)]
        \item Using only $i \in \mathcal{I}_{\ell,1}^c$, train regression learners $\hat\gamma_D^{[\ell]} \in \mathcal{G}_D$ and $\hat\gamma_Y^{[\ell]} \in \mathcal{G}_Y$ satisfying $|\partial_z \hat\gamma_D^{[\ell]}(Z, X)| \geq c_0/2$ for a fixed threshold $c_0 > 0$ on the target support. This bound applies to the derivative of the fitted regression itself. Appendix~\ref{app:trimming} treats a target that downweights weak-slope regions.
        \item Using only $i \in \mathcal{I}_{\ell,2}^c$, train the automatic Riesz representers
        \begin{align*}
        \hat\alpha_Y^{[\ell]} &:= \arg\min_{a \in \mathcal{A}_Y} \left\{\frac{1}{|\mathcal{I}_{\ell,2}^c|}\sum_{i \in \mathcal{I}_{\ell,2}^c} \left(a(Z_i, X_i)^2 - 2\frac{\partial_z a(Z_i, X_i)}{\partial_z \hat\gamma_D^{[\ell]}(Z_i, X_i)}\right) + \hat R_Y(a)\right\}, \\
        \hat\alpha_D^{[\ell]} &:= \arg\min_{a \in \mathcal{A}_D} \left\{\frac{1}{|\mathcal{I}_{\ell,2}^c|}\sum_{i \in \mathcal{I}_{\ell,2}^c} \left(a(Z_i, X_i)^2 + 2\frac{\partial_z \hat\gamma_Y^{[\ell]}(Z_i, X_i)}{\{\partial_z \hat\gamma_D^{[\ell]}(Z_i, X_i)\}^2}\,\partial_z a(Z_i, X_i)\right) + \hat R_D(a)\right\}.
        \end{align*}
        \item For each $i \in \mathcal{I}_\ell$, construct the debiased moment function
        \begin{align*}
        \hat\psi_{2,i} &:= \frac{\partial_z \hat\gamma_Y^{[\ell]}(Z_i, X_i)}{\partial_z \hat\gamma_D^{[\ell]}(Z_i, X_i)} + \hat\alpha_Y^{[\ell]}(Z_i, X_i)\big(Y_i - \hat\gamma_Y^{[\ell]}(Z_i, X_i)\big) \\
        &\quad + \hat\alpha_D^{[\ell]}(Z_i, X_i)\big(D_i - \hat\gamma_D^{[\ell]}(Z_i, X_i)\big).
        \end{align*}
    \end{enumerate}
    \item Compute the point estimator $\hat\theta_2$ and variance estimator $\hat V_2$:
    \begin{equation*}
    \hat\theta_2 := \frac{1}{n}\sum_{i=1}^n \hat\psi_{2,i}, \qquad \hat V_2 := \frac{1}{n}\sum_{i=1}^n (\hat\psi_{2,i} - \hat\theta_2)^2.
    \end{equation*}
\end{enumerate}
\end{algorithm}

\begin{assumption}[Regularity and Nuisance-Rate Conditions for LACE2] \label{ass:lace2}
Suppose each component $V$ has a representer satisfying $\Ep[v_V\partial_z h]=\Ep[\alpha_V h]$ on its regression differences and Riesz test functions, and Assumption~\ref{ass:poincare} holds for some integer $k\ge3$ with $\gamma_D \in \mathcal{G}_D$ and $\gamma_Y \in \mathcal{G}_Y$ (so that the $k$-th order reverse Poincar\'e bound~\eqref{eq:msc_qk} holds with exponent $q = (k-1)/k \geq 2/3$), and that the following two conditions hold:
\begin{enumerate}[(i)]
    \item \emph{(Positivity and Boundedness)} The true and estimated first-stage slopes are bounded away from zero, while the reduced-form slope, Riesz representers, and conditional variances are uniformly bounded. Namely, there exist constants $c_0 > 0$ and $C_0 < \infty$ such that, almost surely for each $V \in \{D, Y\}$, we have that
    \begin{align*}
    |\partial_z \gamma_D(Z, X)| &\geq c_0, & |\partial_z \hat\gamma_D^{[\ell]}(Z, X)| &\geq c_0 / 2, & |\partial_z \gamma_Y(Z, X)| &\leq C_0, \\
    |\alpha_V(Z, X)| &\leq C_0, & |\hat\alpha_V^{[\ell]}(Z, X)| &\leq C_0, & \Var(V \mid Z, X) &\leq C_0.
    \end{align*}
    In addition, the oracle influence function
    \begin{align*}
    \psi_{2,0}(W) &:= \frac{\partial_z \gamma_Y(Z, X)}{\partial_z \gamma_D(Z, X)} + \alpha_Y(Z, X)\big(Y - \gamma_Y(Z, X)\big) \\
    &\quad + \alpha_D(Z, X)\big(D - \gamma_D(Z, X)\big) - \theta_2
    \end{align*}
    has finite fourth moment and positive variance $V_2 := \Ep[\psi_{2,0}(W)^2] > 0$.
    \item \emph{(Nuisance Rates)} Each regression learner converges faster than $n^{-k/(4(k-1))}$, each Riesz representer learner is consistent in $L^2$, and the product of their errors vanishes faster than $n^{-1/2}$. Namely, for each fold $\ell \in \{1, \ldots, L\}$ and each $V \in \{D, Y\}$, we have that
    \begin{align*}
    n^{k/(4(k-1))}\|\hat\gamma_V^{[\ell]} - \gamma_V\| &\overset{p}{\to} 0, \qquad \|\hat\alpha_V^{[\ell]} - \alpha_V\| \overset{p}{\to} 0, \\
    \sqrt{n}\,\|\hat\gamma_V^{[\ell]} - \gamma_V\|\,\|\hat\alpha_V^{[\ell]} - \alpha_V\| &\overset{p}{\to} 0.
    \end{align*}
\end{enumerate}
\end{assumption}

\begin{theorem}[Auto-DML for LACE2] \label{thm:lace2}
Suppose that Assumption~\ref{ass:lace2} holds. Then we have that the Auto-DML LACE2 estimator is asymptotically normal and its variance estimator is consistent. Namely,
\begin{equation*}
\sqrt{n}(\hat\theta_2 - \theta_2) \overset{d}{\to} N(0, V_2) \qquad \text{and} \qquad \hat V_2 \overset{p}{\to} V_2,
\end{equation*}
so that the Wald confidence interval
\begin{equation*}
\mathrm{CI}_{1-\tau} := \left[\hat\theta_2 \pm z_{1-\tau/2}\sqrt{\hat V_2 / n}\right]
\end{equation*}
covers $\theta_2$ with probability $1 - \tau + o(1)$.
\end{theorem}

\begin{remark}[Asymptotic Variance Comparison: LACE1 vs.\ LACE2 and PLB vs.\ Auto-DML] \label{rem:var_comp}
Comparing the oracle influence functions across Theorems~\ref{thm:plb}, \ref{thm:lace1}, and~\ref{thm:lace2} clarifies both the relationship between $\hat\theta_1$ and $\hat\theta_2$ and the efficiency trade-off between Model~PLB and nonparametric Auto-DML:
\begin{enumerate}[(i)]
    \item \emph{Exact equivalence in the constant-slope (linear) model.} Use a common representer $\alpha$ for the unweighted derivative moments, and choose its corresponding multiples for the two LACE2 corrections. Suppose the first-stage and reduced-form slopes are constant across $(Z,X)$, that is, $\partial_z \gamma_D(Z, X) = \pi_Z \neq 0$ and $\partial_z \gamma_Y(Z, X) = \pi_Y = \theta_*\pi_Z$ almost surely (as in the classical linear structural model). Then $\theta_1 = \theta_2 = \theta_*$, the LACE2 Riesz moment identities hold with $\alpha_Y = \alpha / \pi_Z$ and $\alpha_D = -\theta_*\,\alpha / \pi_Z$, and with these common choices of representers the nonparametric Auto-DML influence functions $\psi_{1,0}(W) := D_\beta'\psi_0(W)$ (for LACE1) and $\psi_{2,0}(W)$ (for LACE2) coincide identically:
    \begin{equation*}
    \psi_{1,0}(W) = \psi_{2,0}(W) = \frac{\alpha(Z, X)}{\pi_Z}\Big\{\big(Y - \gamma_Y(Z, X)\big) - \theta_*\big(D - \gamma_D(Z, X)\big)\Big\}.
    \end{equation*}
    Consequently, $V_1 = V_2$ under constant slopes. The exact same equivalence holds within Model~PLB: when $\gamma_D(Z, X) = \pi_Z Z + g_D(X)$ and $\gamma_Y(Z, X) = \pi_Y Z + g_Y(X)$, the influence functions $\phi_1(W)$ and $\phi_2(W)$ in Theorem~\ref{thm:plb} coincide identically, so $V_{1,\mathrm{PLB}} = V_{2,\mathrm{PLB}}$.
    \item \emph{PLB versus nonparametric Auto-DML in the linear model.} For the density-score representer, take linear PLB ($B(Z)=Z$) and suppose the composite error is homoskedastic. With $\Var(Y-\gamma_Y-\theta_*(D-\gamma_D)\mid Z,X)=\sigma^2$. The asymptotic variances are
    \begin{equation*}
    V_{\mathrm{PLB}} = \frac{\sigma^2}{\pi_Z^2\,\Ep[\Var(Z \mid X)]}, \qquad
    V_{\mathrm{NP}} = \frac{\sigma^2}{\pi_Z^2}\,\Ep[\alpha(Z, X)^2].
    \end{equation*}
    Setting $m_Z(X) := \Ep[Z \mid X]$, the PLB representer $\alpha_{\mathrm{PLB}}(Z, X) = (Z - m_Z(X))/\Ep[\Var(Z \mid X)]$ is precisely the $L^2$ orthogonal projection of the unrestricted density score $\alpha$ onto the partially linear subspace $\mathcal{H}_{\mathrm{PLB}} = \{bZ + g(X)\}$: if $z-m_Z(x)$ is admissible for $v=1$, then $\Ep[\alpha(Z,X)(Z-m_Z(X))]=1$, so Cauchy--Schwarz (equivalently, Pythagoras $\|\alpha_{\mathrm{PLB}}\|^2 \leq \|\alpha\|^2$) yields $\Ep[\alpha(Z, X)^2]\,\Ep[\Var(Z \mid X)] \geq 1$, hence $V_{\mathrm{PLB}} \leq V_{\mathrm{NP}}$, with equality for $\sigma^2>0$ precisely when $\alpha(Z,X)$ is a common multiple of $Z-m_Z(X)$. On conditional support $\mathbb R$ with positive differentiable density, integrating this score gives a Gaussian density with constant conditional variance. The Gaussian case illustrates the score identity under finite score moments and the required tail limits. Its unbounded score is outside Assumption~\ref{ass:poincare}(i).
    \item \emph{Heterogeneous slopes.} When both the first-stage slope $\partial_z \gamma_D(Z, X)$ and the conditional LACE $\theta(Z, X) = \partial_z \gamma_Y(Z, X) / \partial_z \gamma_D(Z, X)$ vary with $(Z, X)$, $\theta_1$ and $\theta_2$ target different weighted averages. Because the LACE2 influence function weights observations by $1 / \partial_z \gamma_D(Z, X)$ and $\partial_z \gamma_Y / (\partial_z \gamma_D)^2$, small conditional slopes can increase its variability. The two variance formulas imply no general ordering.
\end{enumerate}
\end{remark}

\begin{remark}[Smooth Trimming and Auxiliary Sample Splitting for LACE2] \label{rem:smooth_trim}
When first-stage slopes approach zero in the tails, an unnormalized smooth nonnegative taper $\kappa$ (corresponding to the normalized importance weight $\omega := \kappa / \Ep[\kappa]$ in Remark~\ref{rem:importance_weights}) can restrict the target to a region of stronger response. The trimmed LACE2 equals $\Ep[\kappa(Z)\,\partial_z\gamma_Y/\partial_z\gamma_D]/\Ep[\kappa(Z)]$, with a zero integrand off the weight's support. A taper that vanishes at its endpoints removes the boundary terms there. The conditional-support endpoints and the weighted learner rates also enter the validity conditions. Appendix~\ref{app:trimming} distinguishes inference for the random target selected on an independent auxiliary sample from inference when the same observations select the endpoints and estimate the effect.
\end{remark}

\subsection{Heterogeneity Summary via Best Linear Predictor (BLP) Curves} \label{sec:blp}

A reporting variable $V = v(Z, X)$ (such as a covariate or the instrument, for instance household income or presence of children in the applications below) lets us summarize effect heterogeneity in a few dimensions. Let $p = p(V)$ be a fixed-dimensional basis and $\kappa = \kappa(Z, X)$ a bounded nonnegative weight, possibly chosen on an independent pilot sample. Abbreviate the first-stage and reduced-form slopes by $\gamma_{D,z} := \partial_z \gamma_D$ and $\gamma_{Y,z} := \partial_z \gamma_Y$. The LACE2 projection minimizes $\Ep[\kappa(\gamma_{Y,z}/\gamma_{D,z} - p'b)^2]$ over $b$, with the integrand set to zero off the positive-weight region. Its normal equations are
\[
 \Ep[\kappa\, p p']\beta_2 = \Ep[\kappa\, p\,\gamma_{Y,z}/\gamma_{D,z}].
\]
Thus $p(v)'\beta_2$ summarizes the conditional ratio averaged in the population selected by $\kappa$.

For LACE1, define the weighted conditional slopes $\beta_{D,\kappa}(v) := \Ep[\kappa\,\gamma_{D,z} \mid V = v]$ and $\beta_{Y,\kappa}(v) := \Ep[\kappa\,\gamma_{Y,z} \mid V = v]$. Under global monotonicity (assuming without loss of generality that $\partial_z D(Z) \geq 0$ almost surely), $\beta_{D,\kappa}(v)$ is nonnegative, and at any value $v$ where $\beta_{D,\kappa}(v) = 0$ no units respond locally to the instrument, so $\beta_{Y,\kappa}(v) = 0$ as well. Projecting the local LACE1 ratio $\beta_{Y,\kappa}/\beta_{D,\kappa}$ onto $p(V)$ with compliance weight $\beta_{D,\kappa}$ cancels the denominator and yields
\[
 \Ep[\kappa\, p p'\,\gamma_{D,z}]\delta_1 = \Ep[\kappa\, p\,\gamma_{Y,z}].
\]
The resulting curve $p(v)'\delta_1$ can be estimated without dividing by a local first-stage estimate. An intercept alone gives $\Ep[\kappa\,\gamma_{Y,z}] / \Ep[\kappa\,\gamma_{D,z}]$, which equals global LACE1 for $\kappa = 1$.

Appendix~\ref{app:blp} derives the cross-fitted scores for these moments following \citet{semenova2021}. If an existing cross-fitted score already incorporates the chosen taper $\kappa$, multiplying it by a basis function $p(X)$ that depends only on covariates $X$ requires no new Riesz weights. By contrast, whenever a weight or basis factor depends on $Z$ (either because the reporting variable $V$ varies with $Z$ or because a $Z$-dependent taper $\kappa(Z)$ is applied on top of an untrimmed score), differentiating with respect to $Z$ also acts on that factor, so the Riesz weights must account for its $z$-derivative even if the reporting basis $p(V)$ depends only on $X$. Proposition~\ref{prop:blp} gives simultaneous inference for the fixed-dimensional projection curves.

\section{Empirical Applications} \label{sec:empirical}

Before presenting our two empirical illustrations, we summarize a practical four-step workflow for applying LACE1, LACE2, and heterogeneous BLP curves \`a la \citet{semenova2021} to empirical data.

\subsection{Practical Implementation Guide} \label{sec:emp_guide}

\begin{enumerate}[1.]
    \item \emph{Inspect the fitted first-stage slope.} Begin with the transparent Model~PLB baseline (Algorithm~\ref{alg:plb}, e.g., quadratic $B(Z) = (Z, Z^2)'$) to plot the estimated first-stage slope $\partial_z \hat\gamma_D(z)$ with $95\%$ pointwise confidence bands. These diagnostics describe the conditional mean response. Individual monotonicity remains a structural assumption. Report the first-stage $t$-statistic, the fraction of observations with the expected sign of $\partial_z \hat\gamma_D$, and its 5th--95th percentiles. If the first stage is weak, rely on the weak-instrument robust Anderson--Rubin confidence region for LACE1 (Theorem~\ref{thm:plb}(b) and Corollary~\ref{cor:lace1_inf}(b)). If $\partial_z \hat\gamma_D$ approaches zero in the tails of $Z$, apply smooth trimming for LACE2 (Step~3).
    \item \emph{Choose and post-calibrate learners using out-of-fold Riesz loss.} Compare candidate learners by their cross-fitted Riesz (balancing) loss $\widehat{R}(\hat\alpha) = n^{-1}\sum_{i=1}^n \{\hat\alpha_i^2 - 2 q_i \partial_z \hat\alpha_i\}$ alongside the Riesz calibration check $-\widehat{R}(\hat\alpha) \approx \|\hat\alpha\|_2^2$ (since $\Ep[m(W,\alpha_0)] = \Ep[\alpha_0^2]$). For all nonparametric learners we select regularization parameters over a small finite grid by outer-fold out-of-fold loss and post-calibrate the Riesz representer by a scalar constant $\hat c := \widehat{\Ep}_n[q\partial_z\hat\alpha]/\widehat{\Ep}_n[\hat\alpha^2]$ so that $\widehat{\Ep}_n[m(W,\hat c\hat\alpha)] = \widehat{\Ep}_n[(\hat c\hat\alpha)^2]$ holds identically.

In the US gasoline data, where log distance takes only 34 state-level values and $X$ is rich, we pair Model~PLB with an $X$-only \emph{ForestRiesz} learner \citep{chernozhukov2022riesznet} that splits strictly on covariates and keeps a smooth polynomial in $Z$. In the UK application, where log earnings is nearly continuous ($1{,}596$ distinct values), we pair PLB and penalized cubic series with two smooth neural architectures: decoupled \emph{NP-ResNet} and multi-tasking \emph{RieszNet-MT} \citep{chernozhukov2022riesznet}. Appendix~\ref{app:impl} gives the exact tuning grids and maximal-inequality justification.
    \item \emph{Apply smooth trimming with an auxiliary split for LACE2 when needed.} Reserve a random auxiliary fold $\mathcal{I}_0$ containing a small fraction $\pi_0 = 0.10$ of observations to choose trimming endpoints $[\hat a_0, \hat b_0]$ (for instance, the 5th and 95th percentiles of $Z$ on $\mathcal{I}_0$ where $|\partial_z \hat\gamma_D|$ stays bounded away from zero), and evaluate the smooth Tukey taper $\kappa_0(z)$ on the remaining main estimation sample $\mathcal{I}_{\mathrm{main}} := \{1, \ldots, n\} \setminus \mathcal{I}_0$ (Algorithm~\ref{alg:trimming}). Using the same auxiliary split across all LACE2 estimators ensures strictly comparable estimands $\theta_{2,\kappa_0}$.
    \item \emph{Summarize effect heterogeneity via BLP curves.} To examine how causal effects vary with a covariate or instrument $V$, compute the compliance-weighted BLP for LACE1 and the unweighted BLP for LACE2 on a low-degree polynomial or subgroup indicator basis $p(V)$, with $95\%$ uniform multiplier-bootstrap bands (Section~\ref{sec:blp} and Appendix~\ref{app:blp}). When $V$ depends on $Z$, estimate dedicated cross-fitted Riesz representers for the smooth-tapered basis moments.
\end{enumerate}

A taper limits the influence of local ratios where the first-stage slope is small. In PLB the ratios are functions of the fitted quadratic coefficients. In the nonparametric model the taper also enters the derivative functionals used for debiasing, with the boundary conditions in Proposition~\ref{prop:trimming}. Both applications use a pilot sample to choose the taper. Conditional on the pilot, the main-sample intervals cover the effect defined by those weights under the stated inference conditions.

\subsection{US Gasoline Demand} \label{sec:emp_gas}

\subsubsection*{Data, Identification, and First-Stage Diagnostics}
We estimate the price elasticity of US household gasoline demand using the 2001 National Household Travel Survey data of \citet{blundell2012}. The sample contains $4{,}812$ households after excluding $442$ with missing instrument values. The outcome $Y$ is log annual gasoline consumption in gallons, and the treatment $D$ is log local gasoline price in dollars per gallon. The instrument $Z$ is the log distance in kilometers from the Gulf of Mexico supply source to the capital of the household's state. The economic rationale is that the cost of transporting gasoline tends to increase with distance.

The 34 states in the sample supply 34 distinct distances. Households at a given distance help estimate the conditional mean at that distance. To infer its slope between observed distances, we use the quadratic specification of Model~PLB. For $V\in\{D,Y\}$ we assume that, over the interval spanned by the observed log distances, the mean response to setting log distance to $z$ at covariates $x$ has the form
\[
  g_V(x)+b_V z+c_V z^2.
\]
Under conditional instrument exogeneity this response agrees with the observed conditional regression at the recorded distances. The coefficients on $Z$ and $Z^2$ are identified under the rank condition in Assumption~\ref{ass:plb}. The two variables ($Z$ and $Z^2$) retain rank two after adjustment for the household controls in our sample. The restriction over the interval gives the derivative $b_V+2c_Vz$ its interpretation as a slope of the response to the instrument.

Because distance from the Gulf also correlates with regional urbanity, population density, public transit availability, and household demographics that directly affect driving behavior, conditional exogeneity~\eqref{eq:cond_indep} requires rich controls $X$. Following \citet{blundell2012}, we form a high-dimensional control dictionary $\Phi(X)$ consisting of degree-4 orthogonal polynomials in log annual household income (\texttt{log\_y}), log household size, log number of drivers, log age of the household respondent, and the number of workers in the household, together with an indicator for public-transit access, four urbanity indicators, seven population-density indicators, and all non-degenerate two-way interactions ($p = 468$ terms after dropping zero-valued interactions of mutually exclusive indicators). Table~\ref{tab:gas_desc} reports summary statistics.

\begin{table}[t]
\centering
\caption{Descriptive statistics for the 2001 NHTS US gasoline demand sample ($n = 4{,}812$).}
\label{tab:gas_desc}
\begin{tabular}{@{}lccccc@{}}
\toprule
Variable & Mean & SD & 5th pct. & Median & 95th pct. \\
\midrule
Log gasoline consumption ($Y = \log q$) & $7.169$ & $0.666$ & $5.994$ & $7.221$ & $8.125$ \\
Log gasoline price ($D = \log P_{\mathrm{gas}}$) & $0.283$ & $0.057$ & $0.195$ & $0.279$ & $0.362$ \\
Log distance to Gulf ($Z$, km) & $7.368$ & $0.431$ & $6.782$ & $7.483$ & $7.960$ \\
Log annual household income ($I = \log y$) & $10.966$ & $0.615$ & $9.770$ & $11.043$ & $11.695$ \\
\bottomrule
\end{tabular}
\end{table}

\begin{figure}[t]
\centering
\includegraphics[width=\textwidth]{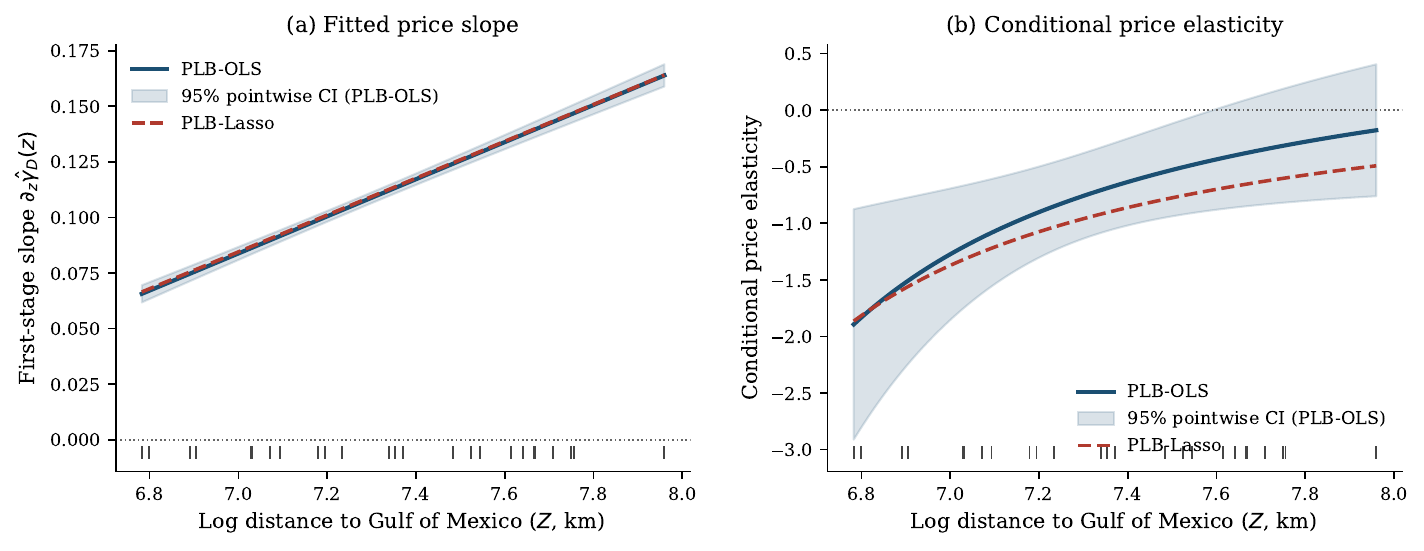}
\caption{US gasoline demand over the 5th--95th percentiles of log distance to the Gulf supply source. Panel~(a) shows the fitted price slope. Panel~(b) shows the conditional price elasticity, the ratio of the fitted log-consumption slope to the fitted log-price slope. The solid and dashed curves use OLS and cross-fitted Lasso adjustments for the same household controls. Shading gives household-level $95\%$ pointwise intervals for PLB-OLS. Short vertical marks indicate the observed state distances within the plotted range.}
\label{fig:gasoline_lace}
\end{figure}

Figure~\ref{fig:gasoline_lace} shows the fitted price slope and the ratio of the fitted consumption and price slopes. Under PLB-OLS the price slope rises from $0.066$ to $0.164$ between the 5th and 95th percentiles of log distance. The two fits give positive price slopes for $98.6\%$ of households, with slightly negative fitted slopes at the shortest distance. The full-sample LACE1 estimate is a ratio of average slopes. Its interpretation as an average with nonnegative compliance weights requires the population monotonicity condition in Corollary~\ref{cor:lace1}.

For LACE2 we give less weight to distances with a weak first stage in the lower tail. A pilot of $481$ households selects the 5th and 95th percentiles $[6.67,7.96]$ for the endpoints of the Tukey taper. Both PLB fits use these weights on the remaining $4{,}331$ households. The smallest fitted price slope receiving positive weight rounds to $0.067$ under each fit. The standard errors treat the household as the sampling unit and allow the conditional shock variance to vary across households. We assume that shocks in the price and consumption equations are independent across households after conditioning on distance and household covariates.

\subsubsection*{Main Elasticity Estimates}
Table~\ref{tab:gas_results} reports the two ways of aggregating the fitted slopes. LACE1 divides the average log-consumption slope by the average log-price slope in the full sample. Tapered LACE2 averages their local ratios in the main sample using the pilot-selected weights. For comparison, we also report the OLS elasticity and linear IV estimates using the same controls.

\begin{table}[t]
\centering
\caption{Estimated price elasticity of US gasoline demand.}
\label{tab:gas_results}
{\small\setlength{\tabcolsep}{5.0pt}
\begin{tabular}{@{}lcccc@{}}
\toprule
Estimator & Est. & SE & 95\% Wald CI & 95\% AR CI \\
\midrule
\multicolumn{5}{@{}l}{\emph{Benchmarks ($n = 4{,}812$)}} \\
\midrule
OLS ($\Phi(X)$) & $-0.484$ & $0.147$ & $[-0.771,\,-0.196]$ & --- \\
Linear 2SLS (OLS-$X$, PLIV) & $-0.857$ & $0.200$ & $[-1.249,\,-0.465]$ & $[-1.249,\,-0.464]$ \\
Linear 2SLS (Lasso-$X$, PLIV) & $-1.041$ & $0.202$ & $[-1.437,\,-0.645]$ & $[-1.437,\,-0.645]$ \\
\midrule
\multicolumn{5}{@{}l}{\emph{Panel A: LACE1 ($n = 4{,}812$)}} \\
\midrule
PLB-OLS, $(Z,Z^2)'$ & $-0.672$ & $0.194$ & $[-1.052,\,-0.292]$ & $[-1.052,\,-0.292]$ \\
PLB-Lasso, $(Z,Z^2)'$ & $-0.891$ & $0.199$ & $[-1.280,\,-0.501]$ & $[-1.280,\,-0.502]$ \\
PLB-OLS, $(Z,Z^2,Z\tilde I)'$ & $-0.692$ & $0.196$ & $[-1.077,\,-0.307]$ & $[-1.077,\,-0.308]$ \\
PLB-Lasso, $(Z,Z^2,Z\tilde I)'$ & $-0.897$ & $0.198$ & $[-1.285,\,-0.509]$ & $[-1.286,\,-0.509]$ \\
ForestRiesz ($X$-only) & $-0.592$ & $0.225$ & $[-1.033,\,-0.150]$ & $[-1.033,\,-0.149]$ \\
\midrule
\multicolumn{5}{@{}l}{\emph{Panel B: LACE2 ($n_{\mathrm{main}} = 4{,}331$)}} \\
\midrule
PLB-OLS, $(Z,Z^2)'$ & $-0.815$ & $0.207$ & $[-1.221,\,-0.409]$ & --- \\
PLB-Lasso, $(Z,Z^2)'$ & $-1.059$ & $0.210$ & $[-1.470,\,-0.647]$ & --- \\
PLB-OLS, $(Z,Z^2,Z\tilde I)'$ & $-0.846$ & $0.211$ & $[-1.259,\,-0.433]$ & --- \\
PLB-Lasso, $(Z,Z^2,Z\tilde I)'$ & $-1.058$ & $0.211$ & $[-1.471,\,-0.644]$ & --- \\
ForestRiesz ($X$-only) & $-1.254$ & $0.258$ & $[-1.759,\,-0.749]$ & --- \\
\bottomrule
\end{tabular}}
\par\medskip
\begin{minipage}{\textwidth}\footnotesize
\emph{Notes:} Benchmarks and Panel~A (LACE1) use all $4{,}812$ households. Panel~B (LACE2) uses the $4{,}331$ main-sample households with the common pilot-selected $C^1$ Tukey taper on $[6.67,7.96]$. Baseline PLB fits use $B(Z)=(Z,Z^2)'$, and interacted PLB fits add $Z\tilde I$ where $\tilde I := \log y - \overline{\log y}$ is centered log household income; both adjust for the 468-term control dictionary (five-fold cross-fitting for Lasso). \emph{ForestRiesz ($X$-only)} is a five-fold cross-fitted honest local-polynomial forest splitting strictly on the 17 base covariates $X$ with a smooth cubic basis in $Z$ for the post-calibrated Riesz representer. Standard errors and confidence intervals use household-level heteroskedasticity-robust influence scores.
\end{minipage}
\end{table}

With OLS adjustment, baseline PLB yields LACE1 of $-0.672$ (SE $0.194$) and LACE2 of $-0.815$ (SE $0.207$). With cross-fitted Lasso adjustment the corresponding estimates are $-0.891$ (SE $0.199$) and $-1.059$ (SE $0.210$). Each fit thus yields a more negative estimate under LACE2 than under LACE1, while the linear IV benchmarks are $-0.857$ and $-1.041$ under the corresponding adjustments.

To separate the effect of the Tukey taper from pure compliance reweighting, we also evaluate the taper-weighted LACE1 estimand $\theta_1^{\kappa_0}$ (Remark~\ref{rem:importance_weights}) on the same $4{,}331$-household main sample and test $H_0:\theta_2^{\kappa_0}=\theta_1^{\kappa_0}$ using the paired difference of influence functions. Under baseline PLB-OLS, main-sample unweighted LACE1 is $-0.649$ (SE $0.204$), tapered LACE1 is $-0.706$ (SE $0.202$), and tapered LACE2 is $-0.815$ (SE $0.207$), yielding a pure compliance-reweighting difference of $-0.109$ (SE $0.045$, $z=-2.44$, $p=0.015$). Under PLB-Lasso, main-sample unweighted LACE1 is $-0.929$ (SE $0.210$), tapered LACE1 is $-0.974$ (SE $0.207$), and tapered LACE2 is $-1.059$ (SE $0.210$), giving a reweighting difference of $-0.084$ (SE $0.044$, $z=-1.93$, $p=0.053$). In both specifications, roughly two-thirds of the LACE1--LACE2 gap reflects compliance reweighting rather than the taper itself.

To check whether the aggregate elasticities are sensitive to covariate--instrument interactions—and to illustrate Model~PLB with a general basis $B(Z, X)$—Table~\ref{tab:gas_results} also adds the interaction $Z\tilde I$ with centered log annual household income $\tilde I := \log y - \overline{\log y}$. Both LACE1 and tapered LACE2 remain virtually unchanged ($-0.692$ and $-0.846$ under OLS; $-0.897$ and $-1.058$ under Lasso), and the minimum fitted price slope on the taper stays comfortably bounded away from zero ($0.061$ under OLS and $0.058$ under Lasso). The interaction coefficients also match economic intuition: the first-stage interaction $\hat\pi_D(Z\tilde I)$ is negligible ($+0.0017$, SE $0.0016$ under Lasso; $+0.0011$, SE $0.0020$ under OLS), indicating that distance-to-Gulf price pass-through does not vary with household income, whereas the reduced-form interaction $\hat\pi_Y(Z\tilde I)$ is positive ($+0.1150$, SE $0.0378$ under Lasso; $+0.0599$, SE $0.0381$ under OLS), consistent with higher-income households having less elastic gasoline demand.

To allow richer nonparametric heterogeneity across the 17 household covariates while respecting the 34-point discrete support of log distance, Table~\ref{tab:gas_results} also reports an $X$-only \emph{ForestRiesz} specification \citep{chernozhukov2022riesznet}, which splits strictly on $X$ and fits a smooth polynomial in $Z$ inside each leaf (cubic for the Riesz representer). We select $X$-only \emph{ForestRiesz} over flexible neural Riesz networks in this application based on out-of-fold Riesz loss and calibration: because $Z$ has only 34 distinct values, lightly regularized neural networks can oscillate across the empty gaps between state distances, driving the out-of-fold LACE1 Riesz loss $\widehat{R}_1$ artificially down to $-22.4$ to $-46.4$ even though $\|\hat\alpha\|_2^2 \approx 6.3$ (a $3.6\times$--$7.3\times$ violation of the exact Riesz identity $\Ep[\partial_z\alpha_0] = \Ep[\alpha_0^2]$).

By restricting $\hat\alpha(\cdot, x)$ to a smooth cubic in $Z$, $X$-only \emph{ForestRiesz} remains tightly calibrated before rescaling ($\hat c = 0.96$ for LACE1; $\hat c_{2Y}=1.00$ and $\hat c_{2D}=0.98$ for LACE2) and achieves a post-calibrated out-of-fold Riesz loss of $\widehat{R}_1 = -9.59$, substantially improving over quadratic PLB ($\widehat{R}_1 = -6.94$). It delivers LACE1 of $-0.592$ (SE $0.225$, 95\% AR CI $[-1.033,\,-0.149]$) and tapered LACE2 of $-1.254$ (SE $0.258$), reinforcing the pattern of more negative elasticities under tapered LACE2.

\subsection{UK Household Engel Curves} \label{sec:emp_engel}

\subsubsection*{Data, Identification, and First-Stage Diagnostics}
We next study how the composition of household expenditure changes as total expenditure rises. The 1995 UK Family Expenditure Survey sample of \citet{blundell2007} contains $1{,}655$ married or cohabiting couples with an employed household head. Log earnings takes $1{,}596$ distinct values in these households, giving us much finer instrument variation for comparing the PLB, series, and neural fits. The outcome $Y=w_j$ is the budget share of expenditure category $j$. We consider food at home, domestic fuel, motoring, alcohol, catering, public transport fares, and leisure. The treatment $D$ is log total nondurable expenditure (mean $5.422$, SD $0.449$), and the instrument $Z$ is the household head's log gross earnings (mean $5.858$, SD $0.538$). The control $X$ indicates the presence of children ($62.1\%$ of households). A causal interpretation requires the restrictions in Section~\ref{sec:id}, including that earnings affect the budget shares only through total expenditure after conditioning on $X$.

The quadratic PLB first stage yields an average expenditure response of $0.448$ (SE $0.021$) per unit of log earnings. Its fitted derivative is positive for $99.8\%$ of households and ranges from $0.318$ to $0.590$ between the 5th and 95th earnings percentiles.

Alongside PLB, we fit three five-fold cross-fitted nonparametric learners: a penalized cubic series in $Z$ interacted with $X$ ($p=8$), a decoupled smooth neural network (\emph{NP-ResNet}) with a linear skip connection and $10$ regularized $\tanh$ hidden units, and a multi-tasking \emph{RieszNet-MT} \citep{chernozhukov2022riesznet} that shares the hidden representation between regression and Riesz estimation with targeted regularization.

Because log earnings is nearly continuous ($1{,}596$ distinct values), all learners remain well-calibrated ($-\widehat{R}_1/\|\hat\alpha\|_2^2 \in [0.93, 1.22]$), and the two neural architectures achieve the lowest post-calibrated out-of-fold Riesz losses for both LACE1 (\emph{RieszNet-MT}: $-4.59$, $\hat c = 1.10$; \emph{NP-ResNet}: $-4.39$, $\hat c = 1.11$, versus $-3.89$ for OOF-tuned series and $-3.52$ for PLB) and tapered LACE2 (for $\alpha_{2Y}$, $-38.11$ for \emph{RieszNet-MT} and $-31.70$ for \emph{NP-ResNet} versus $-13.08$ for series, since global polynomials struggle to approximate a compactly supported tapered representer). With binary $X$, $X$-only \emph{ForestRiesz} splits into at most two leaves and matches the cubic series benchmark, so we report the two neural architectures here.

\emph{NP-ResNet} and \emph{RieszNet-MT} estimate the full-sample average first-stage derivative at $0.461$ and $0.470$, respectively. For LACE2, the 5th and 95th earnings percentiles on a pilot sample of $165$ households fix the endpoints of the Tukey taper at $5.04$ and $6.55$, and all four LACE2 specifications are fit on the remaining $1{,}490$ households.

\subsubsection*{Main Engel-Curve Slope Estimates}
Table~\ref{tab:engel_results} reports how much each budget share changes per unit of log total expenditure. Panel~A compares the compliance-weighted LACE1 slopes with OLS, and panel~B averages the local ratios with the common earnings taper.

\begin{table}[t]
\centering
\caption{Budget-share slopes in the UK Family Expenditure Survey. Panel~A uses all $1{,}655$ households. Panel~B uses the main sample and the Tukey taper selected on the independent pilot. \emph{NP-ResNet} is the decoupled smooth neural network and \emph{RieszNet-MT} is the multi-tasking RieszNet with shared representation and targeted regularization. Parentheses give standard errors. The share in each row label is the unweighted mean in that panel.}
\label{tab:engel_results}
{\scriptsize\setlength{\tabcolsep}{3.0pt}
\begin{tabular}{@{}lcccccc@{}}
\toprule
\multicolumn{7}{@{}l}{\emph{Panel A: LACE1 (with OLS benchmark and PLB 95\% AR CI)}} \\
\midrule
Good ($\bar w_j$) & OLS & PLB & Series & NP-ResNet & RieszNet-MT & PLB 95\% AR CI \\
\midrule
Food ($0.207$) & $-0.109$ ($0.005$) & $-0.080$ ($0.008$) & $-0.077$ ($0.010$) & $-0.075$ ($0.009$) & $-0.075$ ($0.009$) & $[-0.097,\,-0.064]$ \\
Fuel ($0.065$) & $-0.043$ ($0.002$) & $-0.037$ ($0.004$) & $-0.043$ ($0.006$) & $-0.038$ ($0.004$) & $-0.038$ ($0.004$) & $[-0.044,\,-0.031]$ \\
Motor ($0.139$) & $-0.042$ ($0.005$) & $-0.041$ ($0.009$) & $-0.039$ ($0.010$) & $-0.032$ ($0.011$) & $-0.030$ ($0.010$) & $[-0.059,\,-0.023]$ \\
Alcohol ($0.058$) & $+0.000$ ($0.003$) & $-0.014$ ($0.006$) & $-0.013$ ($0.006$) & $-0.012$ ($0.007$) & $-0.013$ ($0.007$) & $[-0.025,\,-0.003]$ \\
Catering ($0.080$) & $+0.004$ ($0.003$) & $+0.004$ ($0.006$) & $+0.005$ ($0.006$) & $+0.007$ ($0.006$) & $+0.005$ ($0.007$) & $[-0.007,\,+0.016]$ \\
Fares ($0.017$) & $+0.004$ ($0.003$) & $+0.012$ ($0.005$) & $+0.015$ ($0.006$) & $+0.011$ ($0.006$) & $+0.012$ ($0.006$) & $[+0.002,\,+0.023]$ \\
Leisure ($0.130$) & $+0.133$ ($0.009$) & $+0.150$ ($0.015$) & $+0.157$ ($0.016$) & $+0.149$ ($0.014$) & $+0.148$ ($0.014$) & $[+0.121,\,+0.181]$ \\
\midrule
\multicolumn{7}{@{}l}{\emph{Panel B: Smooth-Trimmed LACE2 ($n_{\mathrm{main}} = 1{,}490$, $C^1$ Tukey taper on $[5.04, 6.55]$)}} \\
\midrule
Good ($\bar w_j$) & & PLB & Series & NP-ResNet & RieszNet-MT & \\
\midrule
Food ($0.208$) &  & $-0.084$ ($0.009$) & $-0.074$ ($0.011$) & $-0.054$ ($0.017$) & $-0.057$ ($0.019$) &  \\
Fuel ($0.065$) &  & $-0.040$ ($0.004$) & $-0.053$ ($0.013$) & $-0.040$ ($0.007$) & $-0.039$ ($0.008$) &  \\
Motor ($0.138$) &  & $-0.037$ ($0.010$) & $-0.052$ ($0.018$) & $-0.010$ ($0.018$) & $+0.004$ ($0.022$) &  \\
Alcohol ($0.058$) &  & $-0.013$ ($0.006$) & $-0.011$ ($0.008$) & $-0.006$ ($0.012$) & $-0.018$ ($0.013$) &  \\
Catering ($0.081$) &  & $+0.008$ ($0.006$) & $+0.009$ ($0.007$) & $+0.006$ ($0.011$) & $+0.008$ ($0.013$) &  \\
Fares ($0.017$) &  & $+0.011$ ($0.006$) & $+0.023$ ($0.008$) & $+0.003$ ($0.008$) & $+0.017$ ($0.010$) &  \\
Leisure ($0.130$) &  & $+0.148$ ($0.016$) & $+0.171$ ($0.027$) & $+0.135$ ($0.022$) & $+0.127$ ($0.023$) &  \\
\bottomrule
\end{tabular}}
\end{table}

To express a share slope in elasticity units, write $E_j$ for expenditure on good $j$ and $E$ for total expenditure. Where $w_j=E_j/E$ is positive, differentiation gives
\[
  \frac{\partial\log E_j}{\partial\log E}
  = 1 + \frac{1}{w_j}\frac{\partial w_j}{\partial\log E}.
\]
We therefore summarize the average slope $\theta_j$ by $\eta_j:=1+\theta_j/\Ep[w_j]$. This measures the average share response relative to the population mean share. An average of household elasticities would instead divide each household's slope by its own share. Table~\ref{tab:engel_elast} estimates $\eta_j$ using the unweighted mean share $\bar w_j$ from the sample used for the slope. If $\hat\psi_{\theta_j,i}$ is the estimated influence function of the slope, the joint delta method gives the elasticity influence function
\[
  \hat\psi_{\eta_j,i}
    = \frac{\hat\psi_{\theta_j,i}}{\bar w_j}
       -\frac{\hat\theta_j}{\bar w_j^2}(w_{j,i}-\bar w_j).
\]
This calculation includes sampling variation in the mean share and its covariance with the estimated slope.

\begin{table}[t]
\centering
\caption{Summary expenditure elasticities $1+\hat\theta_j/\bar w_j$ for the UK sample, with joint delta-method standard errors in parentheses. Panel~A uses full-sample slopes and mean shares, and panel~B uses the smooth-trimmed LACE2 slopes and unweighted main-sample mean shares.}
\label{tab:engel_elast}
{\small\setlength{\tabcolsep}{4.5pt}
\begin{tabular}{@{}lccccc@{}}
\toprule
\multicolumn{6}{@{}l}{\emph{Panel A: Implied Elasticities from LACE1 (with OLS benchmark)}} \\
\midrule
Good ($\bar w_j$) & OLS & PLB & Series & NP-ResNet & RieszNet-MT \\
\midrule
Food ($0.207$) & $0.48$ ($0.02$) & $0.61$ ($0.04$) & $0.63$ ($0.05$) & $0.64$ ($0.04$) & $0.64$ ($0.04$) \\
Fuel ($0.065$) & $0.34$ ($0.03$) & $0.42$ ($0.05$) & $0.33$ ($0.09$) & $0.41$ ($0.06$) & $0.42$ ($0.06$) \\
Motor ($0.139$) & $0.69$ ($0.04$) & $0.70$ ($0.07$) & $0.72$ ($0.07$) & $0.77$ ($0.08$) & $0.79$ ($0.07$) \\
Alcohol ($0.058$) & $1.00$ ($0.06$) & $0.75$ ($0.10$) & $0.77$ ($0.11$) & $0.80$ ($0.12$) & $0.78$ ($0.12$) \\
Catering ($0.080$) & $1.05$ ($0.04$) & $1.05$ ($0.07$) & $1.07$ ($0.08$) & $1.08$ ($0.08$) & $1.06$ ($0.08$) \\
Fares ($0.017$) & $1.24$ ($0.16$) & $1.73$ ($0.31$) & $1.89$ ($0.31$) & $1.66$ ($0.33$) & $1.72$ ($0.32$) \\
Leisure ($0.130$) & $2.03$ ($0.06$) & $2.16$ ($0.11$) & $2.21$ ($0.12$) & $2.15$ ($0.11$) & $2.14$ ($0.11$) \\
\midrule
\multicolumn{6}{@{}l}{\emph{Panel B: Implied Elasticities from Smooth-Trimmed LACE2 ($n_{\mathrm{main}} = 1{,}490$)}} \\
\midrule
Good ($\bar w_j$) & & PLB & Series & NP-ResNet & RieszNet-MT \\
\midrule
Food ($0.208$) &  & $0.60$ ($0.04$) & $0.64$ ($0.05$) & $0.74$ ($0.08$) & $0.73$ ($0.09$) \\
Fuel ($0.065$) &  & $0.38$ ($0.06$) & $0.18$ ($0.21$) & $0.39$ ($0.11$) & $0.41$ ($0.11$) \\
Motor ($0.138$) &  & $0.73$ ($0.07$) & $0.62$ ($0.13$) & $0.93$ ($0.13$) & $1.03$ ($0.16$) \\
Alcohol ($0.058$) &  & $0.78$ ($0.11$) & $0.81$ ($0.13$) & $0.89$ ($0.22$) & $0.69$ ($0.23$) \\
Catering ($0.081$) &  & $1.09$ ($0.08$) & $1.11$ ($0.09$) & $1.08$ ($0.13$) & $1.10$ ($0.15$) \\
Fares ($0.017$) &  & $1.67$ ($0.34$) & $2.37$ ($0.45$) & $1.15$ ($0.48$) & $2.01$ ($0.59$) \\
Leisure ($0.130$) &  & $2.14$ ($0.12$) & $2.32$ ($0.21$) & $2.04$ ($0.17$) & $1.98$ ($0.17$) \\
\bottomrule
\end{tabular}}
\end{table}

The PLB LACE1 elasticity estimates in Table~\ref{tab:engel_elast} are below $1$ for food ($0.61$), fuel ($0.42$), motoring ($0.70$), and alcohol ($0.75$). For each of these goods the nominal $95\%$ interval excludes $1$. The catering estimate of $1.05$ (SE $0.07$) is consistent with a constant budget share, while estimated expenditure on fares ($1.73$, SE $0.31$) and leisure ($2.16$, SE $0.11$) rises more than proportionately. The seven shares account for $69.6\%$ of expenditure. Their PLB slopes sum to $-0.0063$, implying a summary elasticity of $1.02$ for the residual category.

For leisure, the LACE1 slope estimates range from $0.148$ to $0.157$, compared with $0.133$ for OLS. Under smooth-trimmed LACE2, the leisure slope ranges from $0.127$ for \emph{RieszNet-MT} and $0.135$ for \emph{NP-ResNet} to $0.171$ for OOF-tuned series. Across all seven goods, outer-fold OOF selection and scalar Riesz post-calibration keep the two neural architectures in close agreement and substantially tighten the cubic series standard errors in Panel~B.

\subsubsection*{Heterogeneity by Earnings and Presence of Children}
\begin{figure}[t]
\centering
\includegraphics[width=\textwidth]{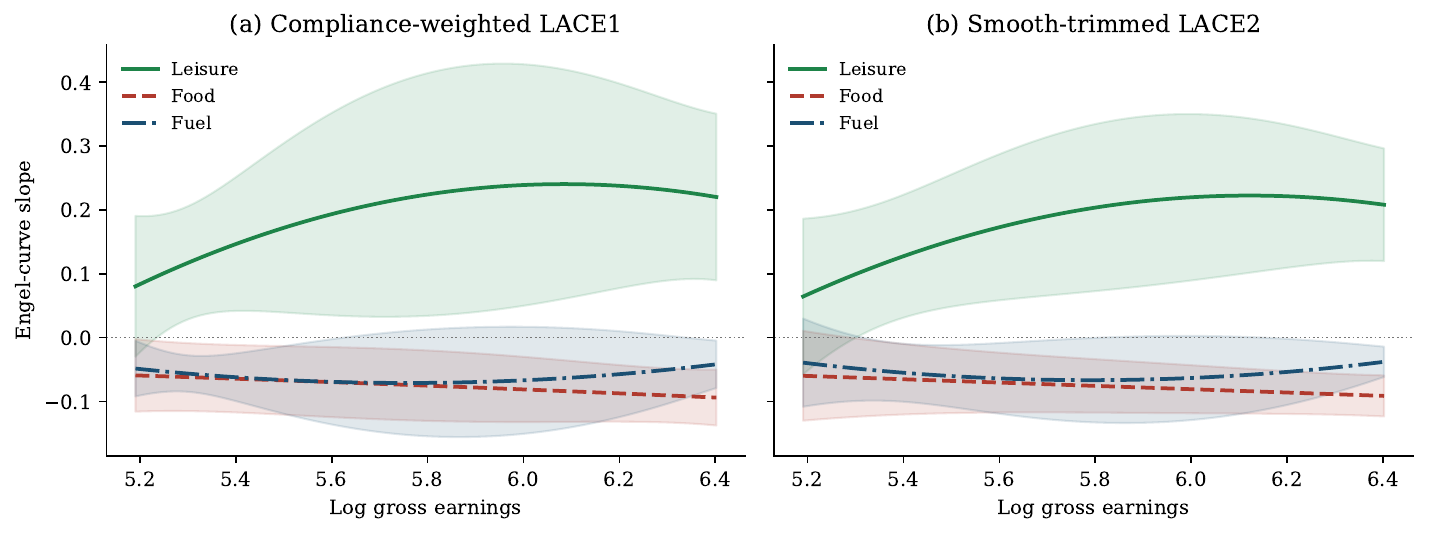}
\caption{Quadratic projections of Engel-curve slopes for leisure, food at home, and domestic fuel. Both panels use the main sample with the pilot-selected earnings taper. The horizontal axis covers its plateau, $Z\in[5.19,6.40]$. Each shaded band is nominally $95\%$ simultaneous over earnings for the indicated good and estimand, based on $2{,}000$ Gaussian multiplier draws.}
\label{fig:engeluk_blp_wages}
\end{figure}

Figure~\ref{fig:engeluk_blp_wages} examines whether these slopes vary with earnings. We fit quadratic projections on the main sample and use the earnings taper for both curves. Because earnings are the instrument, the compliance-weighted LACE1 projection requires Riesz representers for the taper times each monomial through degree four. For LACE2 we fit separate representers for the outcome and treatment corrections for each of the three tapered basis functions. The fitted leisure slopes are positive throughout the displayed interval, while both food and fuel slopes are negative. Sampling uncertainty qualifies this pattern. Of the six curve-specific simultaneous bands, only the food LACE1 band excludes zero throughout the interval.

\begin{figure}[t]
\centering
\includegraphics[width=\textwidth]{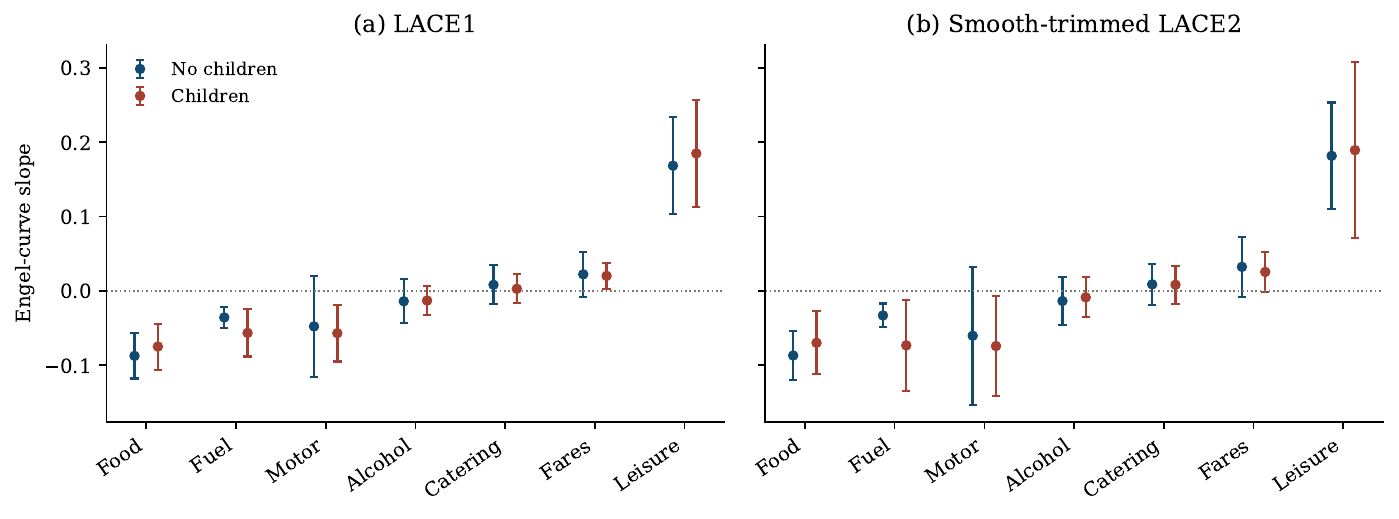}
\caption{Series Auto-DML Engel-curve slopes for the $562$ households without children and the $928$ households with children on the main sample. Panel~(a) reports LACE1, and panel~(b) reports LACE2 with the earnings taper. The vertical bars are nominal $95\%$ pointwise intervals.}
\label{fig:engeluk_het_nkids}
\end{figure}

To compare households with and without children, we use the two group indicators as the projection basis on the main sample. Figure~\ref{fig:engeluk_het_nkids} reports the group estimates. For food, the LACE1 slope is $-0.087$ without children and $-0.075$ with children, a difference of $0.013$ (SE $0.022$). The corresponding differences for fuel and leisure are $-0.021$ (SE $0.018$) and $0.016$ (SE $0.049$). The individual $95\%$ intervals for the between-group differences include zero for all seven goods under both estimands (though some intervals are wide; for example, the smooth-trimmed LACE2 difference for leisure is $0.008$, SE $0.071$). This corroborates the shape-invariance finding of \citet{blundell2007} that demographic differences across UK households primarily shift Engel-curve levels rather than slopes.

\section{Conclusion and Limitations} \label{sec:conclusion}

In a general non-additive IV structural equation model with continuous treatment and instrument, conditional instrument exogeneity, local variation, and the regularity and monotonicity conditions of Section~\ref{sec:id} deliver identification of compliance-weighted average marginal causal effects (LACE1 and LACE2) directly through ratios of reduced-form and first-stage instrument derivatives. Compared with nonparametric IV \citep{newey:powell}, this approach avoids ill-posed inversion and additive outcome separability. Compared with control function methods \citep{IN09} and quantile IV models \citep{iqr:ema, iqr:joe, chen2014local}, it permits arbitrary-dimensional unobservables in both the first stage and the outcome equation. For high-dimensional estimation and inference, Model PLB yields $\sqrt{n}$-normal and weak-instrument robust inference under standard DML conditions, while fully nonparametric Auto-DML uses valid derivative representers, the reverse Poincar\'e interpolation inequality (Lemma~\ref{lemma:poincare_k}), and learner-rate conditions to control the remainder for both targets.

In general the identified parameters average marginal effects with weights that depend on unobserved compliance. An additively separable first stage suffices for LACE2 to recover the unweighted average marginal effect. Developing partial identification bounds for unweighted continuous-treatment effects and finite-sample refinements for denominator trimming in LACE2 are natural directions for future research.

\clearpage
\subsection*{Guide to the Appendices}

\begin{itemize}
    \item \textbf{Appendix~\ref{app:notation}}: Consolidated reference table of recurring notation and definitions.
    \item \textbf{Appendix~\ref{app:id}}: Technical regularity conditions on the IV-SEM and identification proofs (Lemma~\ref{lemma:id}, Theorem~\ref{thm:clace}, and Corollaries~\ref{cor:lace1}--\ref{cor:lace2}).
    \item \textbf{Appendix~\ref{app:poincare}}: Weighted integration-by-parts adjoint identity (Lemma~\ref{lemma:adjoint}) and proof of the $k$-th order reverse Poincar\'e inequality (Lemma~\ref{lemma:poincare_k}).
    \item \textbf{Appendix~\ref{app:plb}}: Proof of Theorem~\ref{thm:plb} for Model~PLB.
    \item \textbf{Appendix~\ref{app:np_dml}}: Proofs for nonparametric Auto-DML for LACE1 (Theorem~\ref{thm:lace1} and Corollary~\ref{cor:lace1_inf}) and LACE2 (Theorem~\ref{thm:lace2}), together with the algebraic ratio expansion (Lemma~\ref{lemma:ratio_exp}).
    \item \textbf{Appendix~\ref{app:blp}}: Best Linear Predictor (BLP) projection curves for heterogeneous LACE1($v$) and LACE2($v$) and uniform validity of Gaussian multiplier-bootstrap bands (Proposition~\ref{prop:blp}).
    \item \textbf{Appendix~\ref{app:trimming}}: Smooth $C^1$ trimming with an auxiliary sample-splitting fold $\mathcal{I}_0$ (Algorithm~\ref{alg:trimming} and Proposition~\ref{prop:trimming}), and full-sample smooth trimming with Silverman rule-of-thumb density variance adjustment (Subsection~\ref{app:trimming_full} and Proposition~\ref{prop:trimming_full}).
    \item \textbf{Appendix~\ref{app:impl}}: Exact tuning protocols, post-calibration formulas, neural-network and forest architectures, and replication details for Section~\ref{sec:empirical}.
\end{itemize}

\clearpage
\appendix

\section{Notation Reference Table} \label{app:notation}

\begin{table}[!htbp]
\centering
\caption{Summary of recurring symbols, definitions, and first appearances.}
\label{tab:notation}
\begin{tabularx}{\linewidth}{lXl}
\toprule
Symbol & Meaning & Section \\
\midrule
$W = (Y, D, Z, X)$ & Observed outcome, treatment, instrument, and covariates & \ref{sec:notation} \\
$A$, $\epsilon$ & Unobserved confounder vector and structural disturbances & \ref{sec:model} \\
$Y(d)$, $D(z)$ & Structural potential outcomes under $\mathrm{set}(D=d)$ and $\mathrm{set}(Z=z)$ & \ref{sec:model} \\
$\gamma_D(z, x)$, $\gamma_Y(z, x)$ & First-stage $\Ep[D \mid Z=z, X=x]$ and reduced-form $\Ep[Y \mid Z=z, X=x]$ & \ref{sec:id} \\
$\theta(z, x)$, $\theta_1$, $\theta_2$ & Conditional LACE, LACE1 (ratio of averages), and LACE2 (average of ratios) & \ref{sec:id} \\
$W_1$, $W_2$ & Nonnegative unit-mean compliance weights for LACE1 and LACE2 & \ref{sec:id} \\
$B(Z, X)$, $\pi_0$, $m_B(X)$ & PLB dictionary, parameter $(\pi_D', \pi_Y')'$, and $\Ep[B(Z, X)\mid X]$ & \ref{sec:plb} \\
$\mu_B$, $J_0$ & Average basis derivative $\Ep[\partial_z B(Z, X)]$ and $\Ep[\Cov(B(Z, X)\mid X)]$ & \ref{sec:plb} \\
$s(z, x)$, $C_s$ & Conditional score $-\partial_z \log f_{Z\mid X}(z\mid x)$ and its $L^\infty$ bound & \ref{sec:poincare} \\
$M_k$, $\bar Q_k$ & Uniform $L^2$ bound on $\partial_z^k g$ and $k$-th order reverse Poincar\'e constant & \ref{sec:poincare} \\
$\beta = (\beta_D, \beta_Y)'$ & Vector of average derivatives $(\Ep[\partial_z \gamma_D], \Ep[\partial_z \gamma_Y])'$ & \ref{sec:lace1} \\
$\alpha$, $(\alpha_Y, \alpha_D)$ & Riesz representers for LACE1 and LACE2 & \ref{sec:lace1}--\ref{sec:lace2} \\
$\mathcal{I}_\ell$, $\mathcal{I}_\ell^c$ & Cross-fitting evaluation fold and its training complement & \ref{sec:plb} \\
$\|g\|$ & $L^2(P_{Z,X})$ norm $(\Ep[\|g(Z, X)\|_2^2])^{1/2}$ & \ref{sec:notation} \\
$\tau$, $z_\tau$ & Significance level in $(0, 1)$ and standard normal quantile $z_\tau := \Phi^{-1}(\tau)$ & \ref{sec:notation} \\
\bottomrule
\end{tabularx}
\end{table}

\section{Regularity Conditions and Identification Proofs} \label{app:id}

\begin{assumption}[Regularity Conditions on the IV-SEM] \label{ass:reg}
Take the covariate and disturbance spaces to be standard Borel and the structural maps to be measurable, with $\Ep[|D|+|Y|]<\infty$. Write $U:=(A,\epsilon_D,\epsilon_Y)$ and let $K_x$ be its conditional law given $X=x$. For almost every $x$, almost every $z$ under the conditional instrument law is an accumulation point of its support. This condition supplies variation in the instrument at fixed covariates. A conditional density positive on an open interval around almost every observed $z$ suffices.

For $P_{Z,X}$-almost every $(z,x)$, assume that on some open interval around $z$ the treatment path $t\mapsto D(t)$ and the outcome path $d\mapsto Y(d)$ on a neighborhood of the attained treatments are continuously differentiable for $K_x$-almost every $U$. Here and below these paths are evaluated at $X=x$. Suppose a measurable envelope $e(z,x,U)$ bounds both $|\partial_t D(t)|$ and $|\partial_d Y(D(t))|$ throughout that interval and that $\Ep[e(Z,X,U)^2]<\infty$.
\end{assumption}

\begin{proof}[Proof of Lemma~\ref{lemma:id}]
Write $K_x$ for the conditional law of $U = (A, \epsilon_D, \epsilon_Y)$ given $X = x$ in Assumption~\ref{ass:reg}. By conditional instrument exogeneity~\eqref{eq:cond_indep}, integrating the structural paths $D(t)$ and $Y(D(t))$ against $K_x$ defines versions of the observed conditional expectations $\gamma_D(t, x)$ and $\gamma_Y(t, x)$.

Fix $(z, x)$ outside the exceptional null set where integrability, conditional independence, or path regularity fails. On the open interval around $z$ supplied by Assumption~\ref{ass:reg}, the mean-value theorem bounds every difference quotient of $t \mapsto D(t)$ by $e(z, x, U)$, and the chain rule together with the mean-value theorem bounds every difference quotient of $t \mapsto Y(D(t))$ by $e(z, x, U)^2$. Because conditional independence and $\Ep[e(Z, X, U)^2] < \infty$ imply $\int e(z, x, u)^2\,dK_x(u) < \infty$ for almost every $(z, x)$, dominated convergence permits differentiating under each integral at $t = z$:
\[
\partial_z\gamma_D(z, x) = \int \partial_z D(z)\,dK_x, \qquad
\partial_z\gamma_Y(z, x) = \int \partial_d Y(D(z))\,\partial_z D(z)\,dK_x.
\]

To see that these derivatives do not depend on the chosen version of $\gamma_D$ or $\gamma_Y$, note that any two differentiable versions agreeing almost surely under $Z \mid X = x$ must coincide along a sequence of distinct support points converging to $z$ (at every accumulation point $z$ of the conditional support). Continuity yields agreement at $z$, and passing to the limit in the difference quotients yields identical derivatives. Finally, under the conditional law given $(Z, X) = (z, x)$, we have $D = D(z)$ and $U \sim K_x$, so the two displayed integrals equal $\Ep[\partial_z D(Z) \mid Z = z, X = x]$ and $\Ep[\partial_d Y(D)\,\partial_z D(Z) \mid Z = z, X = x]$.
\end{proof}

\begin{proof}[Proof of Theorem~\ref{thm:clace} and Corollaries~\ref{cor:lace1}--\ref{cor:lace2}]
\emph{Theorem~\ref{thm:clace}.} Fix a stratum $(z, x)$ outside the null set of Lemma~\ref{lemma:id} such that $\partial_z \gamma_D(z, x) \neq 0$, and define the conditional weight $W_c := \partial_z D(Z) / \partial_z \gamma_D(z, x)$ under the conditional law given $(Z, X) = (z, x)$. Dividing the reduced-form identity by the first-stage identity in Lemma~\ref{lemma:id} gives
\[
  \theta(z, x)
  = \frac{\Ep[\partial_d Y(D)\,\partial_z D(Z) \mid Z = z, X = x]}{\partial_z \gamma_D(z, x)}
  = \Ep\big[W_c\,\partial_d Y(D) \mid Z = z, X = x\big],
\]
where $\partial_z \gamma_D(z, x)$ moves inside the conditional expectation because it is a deterministic function of $(z, x)$. By the first-stage identity $\partial_z \gamma_D(z, x) = \Ep[\partial_z D(Z) \mid Z = z, X = x]$, we immediately have $\Ep[W_c \mid Z = z, X = x] = 1$. If individual first-stage slopes share a common sign under the conditional law given $(Z, X) = (z, x)$, then $\partial_z D(Z)$ and its nonzero conditional mean $\partial_z \gamma_D(z, x)$ have the same sign almost surely (both $\geq 0$ or both $\leq 0$), so their ratio $W_c$ is nonnegative almost surely under that conditional law.

\emph{Corollary~\ref{cor:lace1}.} Under condition~(i), both $\partial_z D(Z)$ and $\partial_d Y(D)\,\partial_z D(Z)$ are integrable. Taking unconditional expectations of the two identities in Lemma~\ref{lemma:id} and applying the Law of Iterated Expectations gives
\[
  \Ep[\partial_z \gamma_D(Z, X)] = \Ep[\partial_z D(Z)], \qquad
  \Ep[\partial_z \gamma_Y(Z, X)] = \Ep[\partial_d Y(D)\,\partial_z D(Z)].
\]
Dividing by the nonzero constant $\Ep[\partial_z D(Z)]$ yields $\theta_1 = \Ep[W_1\,\partial_d Y(D)]$ with $W_1 := \partial_z D(Z) / \Ep[\partial_z D(Z)]$. Clearly $\Ep[W_1] = 1$. Under Monotonicity~I, $\partial_z D(Z)$ and its nonzero expectation $\Ep[\partial_z D(Z)]$ share the same sign almost surely, so $W_1 \geq 0$ almost surely.

\emph{Corollary~\ref{cor:lace2}.} Under condition~(i), $\partial_z \gamma_D(Z, X) = \Ep[\partial_z D(Z) \mid Z, X] \neq 0$ almost surely and $W_2\,\partial_d Y(D)$ is integrable, where $W_2 := \partial_z D(Z)/\partial_z \gamma_D(Z, X)$ coincides with $W_c$ on each stratum. Taking the unconditional expectation of Theorem~\ref{thm:clace} and applying the Law of Iterated Expectations gives
\begin{equation*}
\theta_2 = \Ep\left[\frac{\partial_z \gamma_Y(Z, X)}{\partial_z \gamma_D(Z, X)}\right] = \Ep\Big[\Ep\big[W_2\,\partial_d Y(D) \mid Z, X\big]\Big] = \Ep[W_2\,\partial_d Y(D)].
\end{equation*}
Under Monotonicity~II, $W_2 \geq 0$ almost surely given $(Z, X)$ and hence almost surely unconditionally; moreover, $\Ep[W_2] = \Ep[\Ep[W_2 \mid Z, X]] = \Ep[1] = 1$.
\end{proof}

\section{Adjoint Identity and \texorpdfstring{$k$-th}{k-th} Order Reverse Poincar\'e Proof} \label{app:poincare}

We first isolate the weighted integration-by-parts identity that drives both the $k$-th order reverse Poincar\'e inequality and the Riesz representer formulas~\eqref{eq:rr_lace1}, \eqref{eq:alphaY}, and~\eqref{eq:alphaD}.

\begin{lemma}[Weighted Integration-by-Parts Adjoint] \label{lemma:adjoint}
Suppose that for almost every $x$ the conditional law has positive differentiable density $f_{Z\mid X}(z\mid x)$, continuously differentiable on the open interval components carrying its mass, with conditional score $s(z, x) := -\partial_z \log f_{Z\mid X}(z \mid x)$. Let $u(z,x)$ and $v(z,x)$ be locally absolutely continuous in $z$ on those components, with derivatives defined almost everywhere. Suppose the sum of the endpoint differences of $uv f_{Z\mid X}$ over these components is well defined and zero for almost every $x$ (in particular, each trace may vanish), and $\Ep[|(\partial_z u) v|] < \infty$, $\Ep[|u(s v - \partial_z v)|] < \infty$. Then
\begin{equation} \label{eq:adjoint}
\Ep\big[(\partial_z u(Z, X))\, v(Z, X)\big] = \Ep\big[u(Z, X)\,\big(s(Z, X)\,v(Z, X) - \partial_z v(Z, X)\big)\big].
\end{equation}
\end{lemma}

\begin{proof}
Fix $x$ outside the null set where the conditional density, local absolute continuity, boundary-sum, or integrability hypotheses fail, and write the open support of $Z \mid X = x$ as a countable union of disjoint open intervals $\bigcup_m (a_m, b_m)$. On any compact subinterval $[a_m', b_m'] \subset (a_m, b_m)$, both $u(\cdot, x)$ and $v(\cdot, x) f_{Z\mid X}(\cdot \mid x)$ are absolutely continuous, so classical integration by parts gives
\[
  \int_{a_m'}^{b_m'} (\partial_z u)\,v\,f_{Z\mid X}\,dz
  = \big[u\,v\,f_{Z\mid X}\big]_{a_m'}^{b_m'}
    - \int_{a_m'}^{b_m'} u\,\partial_z(v\,f_{Z\mid X})\,dz.
\]
Since $\partial_z f_{Z\mid X} = -s\,f_{Z\mid X}$ wherever $f_{Z\mid X} > 0$, the product rule gives $\partial_z(v\,f_{Z\mid X}) = (\partial_z v - s\,v) f_{Z\mid X}$, rewriting the right-hand integral as $\int_{a_m'}^{b_m'} u(s v - \partial_z v) f_{Z\mid X}\,dz$.

Because $\Ep[|(\partial_z u)v|] < \infty$ and $\Ep[|u(sv - \partial_z v)|] < \infty$, both integrands are integrable in $z$ against $f_{Z\mid X}(z \mid x)\,dz$ for almost every $x$. Passing to the limits $a_m' \downarrow a_m$ and $b_m' \uparrow b_m$ via dominated convergence and summing over $m$ eliminates the boundary terms (whose sum is zero by hypothesis), yielding
\[
  \int (\partial_z u(z, x))\, v(z, x)\, f_{Z\mid X}(z \mid x)\, dz
  = \int u(z, x)\, \big(s(z, x)\, v(z, x) - \partial_z v(z, x)\big)\, f_{Z\mid X}(z \mid x)\, dz.
\]
Taking expectations with respect to $X$ establishes~\eqref{eq:adjoint}.
\end{proof}

\begin{proof}[Proof of Lemma~\ref{lemma:poincare_k}]
Fix $g \in \Delta\mathcal{G}_V$ and abbreviate $N_j := \|\partial_z^j g\|$ for $j = 0, 1, \ldots, k$. The proof proceeds by establishing a uniform one-step recurrence from Lemma~\ref{lemma:adjoint} and then inducting on the smoothness order $m \geq 2$.

\emph{Step 1 (One-step recurrence).} Fix $j \in \{1, \ldots, k-1\}$ and set $u := \partial_z^{j-1} g$ and $v := \partial_z^j g$. By Assumption~\ref{ass:poincare}(i)--(iii), $u$ and $v$ are continuously differentiable in $z$, their weighted product $u v f_{Z\mid X}$ vanishes at every support endpoint, and both $(\partial_z u)v = (\partial_z^j g)^2$ and $u(s v - \partial_z v) = (\partial_z^{j-1} g)(s\,\partial_z^j g - \partial_z^{j+1} g)$ are integrable (by Cauchy--Schwarz, since $\partial_z^r g \in L^2$ for $r \leq k$ and $\|s\|_\infty \leq C_s$). Lemma~\ref{lemma:adjoint} therefore applies and yields
\begin{align*}
N_j^2 = \Ep\big[(\partial_z u)\,v\big]
&= \Ep\big[(\partial_z^{j-1} g)\,(s\,\partial_z^j g - \partial_z^{j+1} g)\big] \\
&\leq N_{j-1}\,\|s\,\partial_z^j g - \partial_z^{j+1} g\|
\leq C_s N_{j-1} N_j + N_{j-1} N_{j+1},
\end{align*}
where the last step uses the triangle inequality and $\|s\,\partial_z^j g\| \leq \|s\|_\infty N_j \leq C_s N_j$. Applying the AM--GM inequality $C_s N_{j-1} N_j \leq \frac{1}{2}N_j^2 + \frac{1}{2}C_s^2 N_{j-1}^2$, subtracting $\frac{1}{2}N_j^2$, and multiplying by $2$ yields the one-step recurrence
\begin{equation} \label{eq:rp_recur}
N_j^2 \leq C_s^2 N_{j-1}^2 + 2 N_{j-1} N_{j+1}, \qquad j = 1, \ldots, k-1.
\end{equation}

\emph{Step 2 (Induction on the order $m \geq 2$).} We prove by induction on $m \geq 2$ that there exist explicit constants $A_m, B_m > 0$ depending only on $m$ such that any nonnegative sequence $(N_0, N_1, \ldots, N_m)$ satisfying recurrence~\eqref{eq:rp_recur} for $j = 1, \ldots, m-1$ obeys
\begin{equation} \label{eq:rp_ind}
N_1^2 \leq A_m^2 C_s^2 N_0^2 + B_m^2 N_0^{2(m-1)/m} N_m^{2/m}.
\end{equation}

For the base case $m = 2$, recurrence~\eqref{eq:rp_recur} with $j = 1$ directly gives bound~\eqref{eq:rp_ind} with $A_2^2 = 1$ and $B_2^2 = 2$.

Now assume bound~\eqref{eq:rp_ind} holds for some integer $m \geq 2$, and consider a nonnegative sequence $(N_0, N_1, \ldots, N_{m+1})$ satisfying recurrence~\eqref{eq:rp_recur} for $j = 1, \ldots, m$. Applying the inductive hypothesis to the shifted sequence $(N_1, N_2, \ldots, N_{m+1})$ and taking square roots (using $\sqrt{x + y} \leq \sqrt{x} + \sqrt{y}$) yields
\begin{equation*}
N_2 \leq A_m C_s N_1 + B_m N_1^{(m-1)/m} N_{m+1}^{1/m}.
\end{equation*}
Substituting this bound into recurrence~\eqref{eq:rp_recur} for $j = 1$ produces
\begin{equation*}
N_1^2 \leq C_s^2 N_0^2 + 2 A_m C_s N_0 N_1 + 2 B_m N_0 N_{m+1}^{1/m} N_1^{(m-1)/m}.
\end{equation*}
We isolate $N_1^2$ by bounding each of the last two terms with Young's inequality:
\begin{enumerate}[(a)]
    \item For the middle term, $2 A_m C_s N_0 N_1 \leq \frac{1}{4}N_1^2 + 4 A_m^2 C_s^2 N_0^2$.
    \item For the final term, set conjugate exponents $r := 2m/(m-1) > 1$ and $r' := 2m/(m+1)$ (so $1/r + 1/r' = 1$ and $(m-1)r/m = 2$). Applying Young's inequality $x y \leq x^r/r + y^{r'}/r'$ with
    \begin{equation*}
    x := (r/4)^{1/r} N_1^{(m-1)/m}, \qquad y := (r/4)^{-1/r} (2 B_m) N_0 N_{m+1}^{1/m}
    \end{equation*}
    yields (since $N_0^{r'}(N_{m+1}^{1/m})^{r'} = N_0^{2m/(m+1)} N_{m+1}^{2/(m+1)}$)
    \begin{equation*}
    2 B_m N_0 N_{m+1}^{1/m} N_1^{(m-1)/m} \leq \frac{1}{4}N_1^2 + C_m' N_0^{2m/(m+1)} N_{m+1}^{2/(m+1)},
    \end{equation*}
    where $C_m' := (r')^{-1}(r/4)^{-r'/r}(2 B_m)^{r'}$.
\end{enumerate}
Summing these bounds gives
\begin{equation*}
N_1^2 \leq (1 + 4 A_m^2) C_s^2 N_0^2 + \frac{1}{2}N_1^2 + C_m' N_0^{2m/(m+1)} N_{m+1}^{2/(m+1)}.
\end{equation*}
Subtracting $\frac{1}{2}N_1^2$ and multiplying by $2$ establishes bound~\eqref{eq:rp_ind} for $m + 1$ with
\begin{equation*}
A_{m+1}^2 := 2(1 + 4 A_m^2), \qquad B_{m+1}^2 := 2 C_m'.
\end{equation*}
In particular, for $m = 2$ we have $r = 4$, $r' = 4/3$, $A_3^2 = 2(1 + 4) = 10$, and $B_3^2 = 2 \cdot \frac{3}{4}(2\sqrt{2})^{4/3} = 6$.

Setting $m = k$ in bound~\eqref{eq:rp_ind} establishes inequality~\eqref{eq:poincare_k}. Finally, whenever $N_0 = \|g\| \leq 1$, we have $N_0^2 \leq N_0^{2(k-1)/k}$ and $N_k \leq M_k$, which yields bound~\eqref{eq:msc_qk}.
\end{proof}

\section{Proof of DML Inference in Model PLB} \label{app:plb}

\begin{proof}[Proof of Theorem~\ref{thm:plb}]
For each $V \in \{D, Y\}$, define the structural residual $\varepsilon_V := V - B(Z, X)'\pi_V - g_V(X)$ and the centered basis $\tilde B := B(Z, X) - m_B(X)$, which satisfy $\Ep[\varepsilon_V \mid Z, X] = 0$ and $\Ep[\tilde B \mid X] = 0$. Write $\psi_V(W; \pi_V) := \varepsilon_V \tilde B$ for the Neyman-orthogonal score at the true nuisances $(g_V, m_B)$, and write $\hat\psi_{V,i}^{[\ell]}(\pi_V)$ for its cross-fitted counterpart on fold $\ell$ evaluated at $(\hat g_V^{[\ell]}, \hat m_B^{[\ell]})$. Because $\psi_V(W; \pi_V)$ is linear in $\pi_V$, its population Jacobian is $-\Ep[\tilde B B(Z, X)'] = -\Ep[\tilde B \tilde B'] = -J_0$.

\emph{Step 1 (Asymptotic linearity of $\hat\pi$).} Fix a fold $\ell \in \{1, \ldots, L\}$, hold the training complement $\mathcal{I}_\ell^c$ fixed so that $\hat g_V^{[\ell]}$ and $\hat m_B^{[\ell]}$ are nonrandom functions, and average over the independent evaluation fold $\mathcal{I}_\ell$. Expanding the score difference at the true $\pi_V$ gives
\begin{align*}
\hat\psi_{V,i}^{[\ell]}(\pi_V) - \psi_V(W_i; \pi_V)
&= -\varepsilon_{V,i}\big(\hat m_B^{[\ell]}(X_i) - m_B(X_i)\big) - \big(\hat g_V^{[\ell]}(X_i) - g_V(X_i)\big)\tilde B_i \\
&\quad + \big(\hat g_V^{[\ell]}(X_i) - g_V(X_i)\big)\big(\hat m_B^{[\ell]}(X_i) - m_B(X_i)\big).
\end{align*}
We bound the three terms on the right-hand side separately conditional on $\mathcal{I}_\ell^c$, writing $r_m := \hat m_B^{[\ell]} - m_B$ and $r_g := \hat g_V^{[\ell]} - g_V$ (both deterministic functions of $X$ given $\mathcal{I}_\ell^c$). Because $\Ep[\varepsilon_{V,i} \mid Z_i, X_i] = 0$ and $\Ep[\tilde B_i \mid X_i] = 0$, the first two terms have conditional mean zero. To bound their conditional variances, note that for any uniformly bounded error $r$ we have $\Ep[\|r\|_2^4 \mid \mathcal{I}_\ell^c] \leq \|r\|_\infty^2\,\Ep[\|r\|_2^2 \mid \mathcal{I}_\ell^c]$, so $L^2$ consistency and the uniform nuisance bounds in Assumption~\ref{ass:plb}(ii) imply $\|r_m\|_{L^4} + \|r_g\|_{L^4} = o_p(1)$. Applying Cauchy--Schwarz together with the finite fourth moments of $\varepsilon_V$ and $\tilde B$ (Assumption~\ref{ass:plb}(i)) yields
\begin{align*}
  \Ep\big[\|\varepsilon_V r_m\|_2^2 \mid \mathcal{I}_\ell^c\big] &\leq \big(\Ep[\varepsilon_V^4]\big)^{1/2} \|r_m\|_{L^4}^2 = o_p(1), \\
  \Ep\big[\|r_g \tilde B\|_2^2 \mid \mathcal{I}_\ell^c\big] &\leq \|r_g\|_{L^4}^2 \big(\Ep[\|\tilde B\|_2^4]\big)^{1/2} = o_p(1).
\end{align*}
Since observations in $\mathcal{I}_\ell$ are i.i.d.\ conditional on $\mathcal{I}_\ell^c$, conditional Chebyshev's inequality implies that the fold average of each of the first two terms is $o_p(n^{-1/2})$.

For the third (product) term, Cauchy--Schwarz gives $\Ep[\|r_g r_m\|_2 \mid \mathcal{I}_\ell^c] \leq \|r_g\|\,\|r_m\| = o_p(n^{-1/2})$ by Assumption~\ref{ass:plb}(ii), while uniform boundedness of $r_g$ and $r_m$ gives $\Ep[\|r_g r_m\|_2^2 \mid \mathcal{I}_\ell^c] \leq \|r_g\|_\infty^2 \|r_m\|^2 = o_p(1)$. Applying conditional Markov's inequality (using the fact that if $\Ep[|U_n| \mid \mathcal{I}_\ell^c] = o_p(a_n)$ then $U_n = o_p(a_n)$ unconditionally) yields both that the fold average of $r_g r_m$ is $o_p(n^{-1/2})$ and that the fold empirical mean square of $\hat\psi_{V,i}^{[\ell]}(\pi_V) - \psi_V(W_i; \pi_V)$ is $o_p(1)$.

For \citet{robinson}'s direct partialling-out score, write $r_\ell := \hat\ell_V^{[\ell]} - \ell_V$. Because $\ell_V(X) = g_V(X) + m_B(X)'\pi_V$, we have $V - \hat\ell_V^{[\ell]}(X) - (B - \hat m_B^{[\ell]}(X))'\pi_V = \varepsilon_V - (r_\ell - r_m'\pi_V)$, so at the true coefficient $\pi_V$ the score difference has the exact same three-term expansion as above with $r_g$ replaced by $r_\ell - r_m'\pi_V$. By Cauchy--Schwarz, the conditional mean of its product term is bounded in norm by $\|r_m\|(\|r_\ell\| + \|\pi_V\|_2\|r_m\|) = o_p(n^{-1/2})$, while the same $L^4$ argument controls the centered terms. Its sample Jacobian averages $(\tilde B - r_m)(\tilde B - r_m)' = \tilde B\tilde B' - \tilde B r_m' - r_m\tilde B' + r_m r_m'$, which converges in probability to $J_0 = \Ep[\tilde B\tilde B']$ by the Law of Large Numbers, $L^2$ consistency of $r_m$, and Cauchy--Schwarz.

For Algorithm~\ref{alg:plb}'s Jacobian, expanding $\hat J_0$ around the oracle average $n^{-1}\sum_{i=1}^n \tilde B_i B_i'$ gives
\[
  \hat J_0 - \frac{1}{n}\sum_{i=1}^n \tilde B_i B_i'
  = -\frac{1}{n}\sum_{\ell=1}^L \sum_{i \in \mathcal{I}_\ell} r_m(X_i) B(Z_i, X_i)'.
\]
Conditional on $\mathcal{I}_\ell^c$, Cauchy--Schwarz bounds the expected Frobenius norm of each summand by $\|r_m\|(\Ep[\|B\|_2^2])^{1/2} = o_p(1)$, so conditional Markov's inequality and the Law of Large Numbers yield $\hat J_0 \overset{p}{\to} J_0$. Because the sample estimating equation is affine in $\varpi$, solving $\hat J_0(\hat\pi_V - \pi_V) = n^{-1}\sum_{\ell=1}^L \sum_{i \in \mathcal{I}_\ell} \hat\psi_{V,i}^{[\ell]}(\pi_V)$ and inverting $\hat J_0 = J_0 + o_p(1)$ yields
\[
\sqrt{n}(\hat\pi - \pi_0) = \frac{1}{\sqrt{n}}\sum_{i=1}^n \varphi_\pi(W_i) + o_p(1) \overset{d}{\to} N(0, V_\pi).
\]

To prove $\hat V_\pi \overset{p}{\to} V_\pi$, note that evaluating the fitted score at $\hat\pi_V$ rather than $\pi_V$ introduces the perturbation
\[
  \hat\psi_{V,i}^{[\ell]}(\hat\pi_V) - \hat\psi_{V,i}^{[\ell]}(\pi_V)
  = -\big(B(Z_i, X_i)'(\hat\pi_V - \pi_V)\big)\big(B(Z_i, X_i) - \hat m_B^{[\ell]}(X_i)\big).
\]
With a uniform bound $\|\hat m_B^{[\ell]}\|_\infty \leq C$, the squared norm of this perturbation is bounded by $\|\hat\pi_V - \pi_V\|_2^2\,\|B_i\|_2^2(\|B_i\|_2 + C)^2$, whose sample average is $O_p(n^{-1}) \cdot O_p(1) = o_p(1)$ by the fourth-moment condition in Assumption~\ref{ass:plb}(i). Combining this with the foldwise empirical mean-square consistency of $\hat\psi_{V,i}^{[\ell]}(\pi_V)$ for $\psi_V(W_i; \pi_V)$, Cauchy--Schwarz, the Law of Large Numbers for $n^{-1}\sum_{i=1}^n \psi(W_i; \pi_0)\psi(W_i; \pi_0)'$, and $\hat J \overset{p}{\to} J$ establishes $\hat V_\pi \overset{p}{\to} V_\pi$.
In addition, $\sqrt{n}(\hat\mu_B - \mu_B) = n^{-1/2}\sum_{i=1}^n (\partial_z B(Z_i, X_i) - \mu_B)$ is jointly asymptotically linear with $\sqrt{n}(\hat\pi - \pi_0)$.

\emph{Step 2 (Inference for the causal estimands).} The empirical mean of the basis derivative and the coefficient estimates enter the two targets differently.
\begin{itemize}
    \item For part~(a), when $\mu_B'\pi_D \neq 0$, the map $(\mu, \pi_D, \pi_Y) \mapsto (\mu'\pi_Y)/(\mu'\pi_D)$ is continuously differentiable at $(\mu_B, \pi_D, \pi_Y)$ with gradients $D_\mu$ and $D_\pi$. The delta method gives $\sqrt{n}(\hat\theta_{1,\mathrm{PLB}} - \theta_1) = n^{-1/2}\sum_{i=1}^n \phi_1(W_i) + o_p(1) \overset{d}{\to} N(0, V_{1,\mathrm{PLB}})$, and consistency of $(\hat\mu_B, \hat\pi, \hat V_\pi)$ yields $\hat V_{1,\mathrm{PLB}} \overset{p}{\to} V_{1,\mathrm{PLB}}$.
    \item For part~(b), fix a null value $t$ satisfying $\mu_B'(\pi_Y - t\pi_D) = 0$ and define the scale factor $c(t) := (1+t^2)^{1/2}$ so that $|t|/c(t) \leq 1$ and $1/c(t) \leq 1$ uniformly in $t \in \mathbb{R}$. Expanding $S(t) := \hat\mu_B'(\hat\pi_Y - t\hat\pi_D)$ around $(\mu_B, \pi_D, \pi_Y)$ and subtracting $\mu_B'(\pi_Y - t\pi_D) = 0$ gives
    \[
    S(t) = (\pi_Y - t\pi_D)'(\hat\mu_B - \mu_B) + \mu_B'\big((\hat\pi_Y - \pi_Y) - t(\hat\pi_D - \pi_D)\big) + (\hat\mu_B - \mu_B)'\big((\hat\pi_Y - \pi_Y) - t(\hat\pi_D - \pi_D)\big).
    \]
    Dividing by $c(t)$ and multiplying by $\sqrt{n}$, the cross-product remainder is bounded in magnitude by $\sqrt{n}\|\hat\mu_B - \mu_B\|_2(\|\hat\pi_Y - \pi_Y\|_2 + \|\hat\pi_D - \pi_D\|_2) = O_p(n^{-1/2}) = o_p(1)$, while substituting the Step~1 linearization of $(\hat\mu_B, \hat\pi)$ yields
    \[
    \frac{\sqrt n\,S(t)}{c(t)}
    = n^{-1/2}\sum_{i=1}^n\frac{\phi_{\mathrm{AR}}(W_i;t)}{c(t)} + o_p(1).
    \]
    Because $|t|/c(t) \leq 1$, $1/c(t) \leq 1$, and the stacked empirical influence vector $(\partial_z B - \hat\mu_B, \hat\varphi_\pi)$ is mean-square consistent for its oracle counterpart, we obtain $(\hat V_{\mathrm{AR}}(t) - V_{\mathrm{AR}}(t))/c(t)^2 = o_p(1)$. For a fixed law $P$ with $V_{\mathrm{AR}}(t) > 0$, Slutsky's theorem and the central limit theorem give $\sqrt{n} S(t)/\hat V_{\mathrm{AR}}(t)^{1/2} \overset{d}{\to} N(0, 1)$, so $\Pr(t \in \mathrm{RCR}_{1-\tau}) \to 1 - \tau$.

Along a sequence of distributions $P_n$ and null values $t_n$ under the stated uniform bounds, the same remainder and variance-consistency bounds hold uniformly along $\{P_n\}$; moreover, the uniform $(4+\eta)$-th moment bounds on the primitive variables imply a uniform $(2+\eta/2)$-th moment bound on $\phi_{\mathrm{AR}}(W_i; t_n)/c(t_n)$ (since $\phi_{\mathrm{AR}}$ is quadratic in those variables with coefficients bounded in $t_n/c(t_n)$), which together with the uniform lower bound on $V_{\mathrm{AR}}(t_n)/c(t_n)^2$ verifies Lyapunov's condition and yields $\sqrt{n} S(t_n)/\hat V_{\mathrm{AR}}(t_n)^{1/2} \overset{d}{\to} N(0, 1)$.
    \item For part~(c), let $M_B := \|\partial_z B\|_\infty < \infty$. Because $|\partial_z B(Z, X)'\pi_D| \geq c_0 > 0$ almost surely and $\hat\pi_D \overset{p}{\to} \pi_D$, the event $\mathcal{E}_n := \{M_B \|\hat\pi_D - \pi_D\|_2 \leq c_0/2\}$ satisfies $\Pr(\mathcal{E}_n) \to 1$. On $\mathcal{E}_n$, every point $\tilde\pi$ on the line segment between $\pi_0$ and $\hat\pi$ satisfies $|\partial_z B(Z_i, X_i)'\tilde\pi_D| \geq c_0/2$ for all $i$. Consequently, the map $\pi \mapsto (\partial_z B(Z_i, X_i)'\pi_Y)/(\partial_z B(Z_i, X_i)'\pi_D)$ is twice continuously differentiable along this segment with Hessian norm bounded uniformly in $i$ by a constant depending only on $(c_0, M_B, \|\pi_0\|_2)$. Averaging the second-order Taylor expansion around $\pi_0$ across $i = 1, \ldots, n$ yields
    \begin{equation*}
    \hat\theta_{2,\mathrm{PLB}} - \theta_2 = \frac{1}{n}\sum_{i=1}^n \left(\frac{\partial_z B(Z_i, X_i)'\pi_Y}{\partial_z B(Z_i, X_i)'\pi_D} - \theta_2\right) + \hat G_\pi'(\hat\pi - \pi_0) + O_p(\|\hat\pi - \pi_0\|_2^2),
    \end{equation*}
    where $\hat G_\pi := n^{-1}\sum_{i=1}^n \partial_\pi\!\big(\partial_z B(Z_i, X_i)'\pi_Y / \partial_z B(Z_i, X_i)'\pi_D\big) = G_\pi + o_p(1)$ by the Law of Large Numbers and $O_p(\|\hat\pi - \pi_0\|_2^2) = O_p(n^{-1}) = o_p(n^{-1/2})$. Substituting the Step~1 linear expansion of $\hat\pi - \pi_0$ gives $\sqrt{n}(\hat\theta_{2,\mathrm{PLB}} - \theta_2) = n^{-1/2}\sum_{i=1}^n \phi_2(W_i) + o_p(1) \overset{d}{\to} N(0, V_{2,\mathrm{PLB}})$, and consistency of $(\hat\pi, \hat\theta_{2,\mathrm{PLB}}, \hat G_\pi, \hat V_\pi)$ yields $\hat V_{2,\mathrm{PLB}} \overset{p}{\to} V_{2,\mathrm{PLB}}$. \qedhere
\end{itemize}
\end{proof}

\section{Proofs for Nonparametric Auto-DML} \label{app:np_dml}

\begin{proof}[Proof of Theorem~\ref{thm:lace1} and Corollary~\ref{cor:lace1_inf}]
We first establish the asymptotic linear expansion of $\hat\beta = (\hat\beta_D, \hat\beta_Y)'$ fold by fold, next prove consistency of $\hat\Omega$, and finally deduce Corollary~\ref{cor:lace1_inf}.

\emph{Step 1 (Asymptotic linearity of $\hat\beta$).} Fix a component $V \in \{D, Y\}$ and a fold $\ell \in \{1, \ldots, L\}$ of size $n_\ell := |\mathcal{I}_\ell|$. Conditional on the training complement $\mathcal{I}_\ell^c$, the nuisance errors $u_V := \hat\gamma_V^{[\ell]} - \gamma_V \in \Delta\mathcal{G}_V$ and $r_\alpha := \hat\alpha^{[\ell]} - \alpha$ are deterministic functions independent of the i.i.d.\ evaluation observations $\{W_i : i \in \mathcal{I}_\ell\}$. Adding and subtracting $\alpha(Z_i, X_i)(V_i - \gamma_V(Z_i, X_i))$ in $\hat\psi_{V,i} = \partial_z\hat\gamma_V^{[\ell]}(Z_i, X_i) + \hat\alpha^{[\ell]}(Z_i, X_i)(V_i - \hat\gamma_V^{[\ell]}(Z_i, X_i))$ yields the exact three-term score difference
\begin{align*}
\hat\psi_{V,i} - \big(\beta_V + \psi_{V,0}(W_i)\big)
&= \big(\partial_z u_V(Z_i, X_i) - \alpha(Z_i, X_i) u_V(Z_i, X_i)\big) \\
&\quad + r_\alpha(Z_i, X_i)\big(V_i - \gamma_V(Z_i, X_i)\big) - r_\alpha(Z_i, X_i) u_V(Z_i, X_i).
\end{align*}

We control the fold average $n_\ell^{-1}\sum_{i \in \mathcal{I}_\ell}$ of each term conditional on $\mathcal{I}_\ell^c$:
\begin{itemize}
    \item \emph{First term.} Because $u_V \in \Delta\mathcal{G}_V$ is $\mathcal{I}_\ell^c$-measurable, the assumed Riesz identity gives $\Ep[\partial_z u_V - \alpha u_V \mid \mathcal{I}_\ell^c] = 0$. On the high-probability event $\{\|u_V\| \leq 1\}$ (since $\|u_V\| \overset{p}{\to} 0$), applying $(a - b)^2 \leq 2a^2 + 2b^2$ and Lemma~\ref{lemma:poincare_k} bounds the conditional second moment by
    \begin{equation*}
    2\Ep[(\partial_z u_V)^2 \mid \mathcal{I}_\ell^c] + 2 \|\alpha\|_\infty^2 \|u_V\|^2 \leq 2\bar Q_k \|u_V\|^{2(k-1)/k} + 2 \|\alpha\|_\infty^2 \|u_V\|^2 = o_p(1).
    \end{equation*}
    Conditional Chebyshev's inequality therefore gives $n_\ell^{-1}\sum_{i \in \mathcal{I}_\ell} (\partial_z u_V - \alpha u_V) = o_p(n_\ell^{-1/2}) = o_p(n^{-1/2})$.
    \item \emph{Second term.} Since $\Ep[V_i - \gamma_V(Z_i, X_i) \mid Z_i, X_i, \mathcal{I}_\ell^c] = 0$, the Law of Iterated Expectations gives $\Ep[r_\alpha(V - \gamma_V) \mid \mathcal{I}_\ell^c] = 0$, and writing $\bar\sigma_V^2 := \sup_{z,x}\Var(V \mid Z=z, X=x) < \infty$ gives $\Ep[r_\alpha^2(V - \gamma_V)^2 \mid \mathcal{I}_\ell^c] \leq \bar\sigma_V^2 \|r_\alpha\|^2 = o_p(1)$. Conditional Chebyshev's inequality again implies that its fold average is $o_p(n^{-1/2})$.
    \item \emph{Third (product) term.} By Cauchy--Schwarz and condition~(ii), $\Ep[|r_\alpha u_V| \mid \mathcal{I}_\ell^c] \leq \|r_\alpha\|\,\|u_V\| = o_p(n^{-1/2})$, so conditional Markov's inequality implies that its fold average is $o_p(n^{-1/2})$.
\end{itemize}
Summing across the $L$ folds yields
\begin{equation*}
\sqrt{n}(\hat\beta - \beta) = \frac{1}{\sqrt{n}}\sum_{i=1}^n \psi_0(W_i) + o_p(1) \overset{d}{\to} N(0, \Omega).
\end{equation*}

\emph{Step 2 (Variance consistency).} Combining the two terms containing $u_V$ into $-\hat\alpha^{[\ell]} u_V$ rewrites the score difference as $\partial_z u_V - \hat\alpha^{[\ell]} u_V + r_\alpha(V - \gamma_V)$. By the triangle inequality in $L^2(P \mid \mathcal{I}_\ell^c)$, the uniform bound $\|\hat\alpha^{[\ell]}\|_\infty \leq \bar\alpha$, and Lemma~\ref{lemma:poincare_k}, its conditional $L^2$ norm satisfies
\[
  \big\|\hat\psi_{V,i} - (\beta_V + \psi_{V,0}(W_i))\big\|_{L^2 \mid \mathcal{I}_\ell^c}
  \leq \|\partial_z u_V\| + \bar\alpha\|u_V\| + \bar\sigma_V\|r_\alpha\| = o_p(1).
\]
Conditional Markov's inequality therefore gives $n_\ell^{-1}\sum_{i \in \mathcal{I}_\ell} \|\hat\psi_i - (\beta + \psi_0(W_i))\|_2^2 = o_p(1)$ on each fold. Summing over folds and combining with $\hat\beta \overset{p}{\to} \beta$, Cauchy--Schwarz, and the Law of Large Numbers for $n^{-1}\sum_{i=1}^n \psi_0(W_i)\psi_0(W_i)' \overset{p}{\to} \Omega$ yields $\hat\Omega \overset{p}{\to} \Omega$.

\emph{Step 3 (Proof of Corollary~\ref{cor:lace1_inf}).} Part~(a) follows directly from the delta method applied to $(\beta_D, \beta_Y) \mapsto \beta_Y/\beta_D$ under $|\beta_D| \geq c_0 > 0$. For part~(b), define the unit vector $u(t) := H(t)/c(t)$ with $c(t) := (1+t^2)^{1/2}$. At any null value $t$ satisfying $H(t)'\beta = 0$, projecting Step~1 onto $u(t)$ gives
\[
  \frac{\sqrt{n}(\hat\beta_Y - t\hat\beta_D)}{c(t)}
  = \sqrt{n}\,u(t)'(\hat\beta - \beta)
  = \frac{1}{\sqrt{n}}\sum_{i=1}^n u(t)'\psi_0(W_i) + o_p(1),
\]
while Step~2 gives $(\hat V_1(t) - V_1(t))/c(t)^2 = u(t)'(\hat\Omega - \Omega)u(t) = o_p(1)$ because $\|u(t)\|_2 = 1$. For a fixed law $P$, Slutsky's theorem and the central limit theorem yield $\sqrt{n}(\hat\beta_Y - t\hat\beta_D)/\hat V_1(t)^{1/2} \overset{d}{\to} N(0, 1)$, so $\Pr(t \in \mathrm{RCR}_{1-\tau}) \to 1 - \tau$. Along any sequence of distributions $P_n$ and null values $t_n$ under the stated uniform bounds, the same remainder and variance bounds hold along $\{P_n\}$; since $\|u(t_n)\|_2 = 1$, the uniform fourth-moment bound on $\psi_0$ implies a uniform fourth-moment bound on $u(t_n)'\psi_0$, which together with the positive lower bound on $u(t_n)'\Omega u(t_n)$ verifies Lyapunov's condition and yields the studentized $N(0, 1)$ limit.
\end{proof}

Before proving Theorem~\ref{thm:lace2}, we isolate the exact algebraic expansion of the derivative ratio so that the main proof focuses solely on probabilistic bounds.

\begin{lemma}[Exact Ratio Expansion] \label{lemma:ratio_exp}
For any real numbers $a_Y, a_D, \hat a_Y, \hat a_D$ with $a_D \neq 0$ and $\hat a_D \neq 0$, setting $u_Y := \hat a_Y - a_Y$ and $u_D := \hat a_D - a_D$, we have both the first-order identity
\begin{equation} \label{eq:ratio_1st}
\frac{\hat a_Y}{\hat a_D} - \frac{a_Y}{a_D} = \frac{u_Y}{\hat a_D} - \frac{a_Y}{a_D \hat a_D}\, u_D
\end{equation}
and the second-order expansion
\begin{equation} \label{eq:ratio_2nd}
\frac{\hat a_Y}{\hat a_D} - \frac{a_Y}{a_D} = \frac{u_Y}{a_D} - \frac{a_Y}{a_D^2}\, u_D + R_{\mathrm{nl}}, \qquad R_{\mathrm{nl}} := -\frac{u_D u_Y}{a_D \hat a_D} + \frac{a_Y u_D^2}{a_D^2 \hat a_D}.
\end{equation}
\end{lemma}

\begin{proof}
Writing $\hat a_Y = a_Y + u_Y$ and $\hat a_D = a_D + u_D$ over a common denominator gives
\[
  \frac{\hat a_Y}{\hat a_D} - \frac{a_Y}{a_D}
  = \frac{(a_Y + u_Y)a_D - a_Y(a_D + u_D)}{a_D \hat a_D}
  = \frac{u_Y}{\hat a_D} - \frac{a_Y}{a_D \hat a_D}\,u_D,
\]
which is~\eqref{eq:ratio_1st}. Substituting the identity $1/\hat a_D = 1/a_D - u_D/(a_D \hat a_D)$ into both terms on the right-hand side yields
\[
  \frac{\hat a_Y}{\hat a_D} - \frac{a_Y}{a_D}
  = \frac{u_Y}{a_D} - \frac{u_D u_Y}{a_D \hat a_D}
    - \frac{a_Y}{a_D^2}\,u_D + \frac{a_Y u_D^2}{a_D^2 \hat a_D},
\]
establishing~\eqref{eq:ratio_2nd}.
\end{proof}

\begin{proof}[Proof of Theorem~\ref{thm:lace2}]
Fix a fold $\ell \in \{1, \ldots, L\}$ of size $n_\ell := |\mathcal{I}_\ell|$. Under the nested split $\mathcal{I}_\ell^c = \mathcal{I}_{\ell,1}^c \cup \mathcal{I}_{\ell,2}^c$ in Algorithm~\ref{alg:lace2}, both $\hat\gamma_V^{[\ell]}$ (trained on $\mathcal{I}_{\ell,1}^c$) and $\hat\alpha_V^{[\ell]}$ (trained on $\mathcal{I}_{\ell,2}^c$ using $\hat\gamma_V^{[\ell]}$) are $\mathcal{I}_\ell^c$-measurable. Holding $\mathcal{I}_\ell^c$ fixed, the nuisance errors $u_D := \hat\gamma_D^{[\ell]} - \gamma_D$, $u_Y := \hat\gamma_Y^{[\ell]} - \gamma_Y$, $v_D := \hat\alpha_D^{[\ell]} - \alpha_D$, and $v_Y := \hat\alpha_Y^{[\ell]} - \alpha_Y$ are therefore deterministic functions independent of $\{W_i : i \in \mathcal{I}_\ell\}$.

\emph{Step 1 (Score decomposition).} For each $i \in \mathcal{I}_\ell$ and $V \in \{D, Y\}$, expanding the debiasing product via $\hat\alpha_V^{[\ell]} = \alpha_V + v_V$ and $V_i - \hat\gamma_V^{[\ell]} = (V_i - \gamma_V) - u_V$ gives
\[
  \hat\alpha_V^{[\ell]}(V_i - \hat\gamma_V^{[\ell]}) - \alpha_V(V_i - \gamma_V)
  = -\alpha_V u_V + v_V(V_i - \gamma_V) - v_V u_V.
\]
Combining this identity with the exact second-order ratio expansion~\eqref{eq:ratio_2nd} from Lemma~\ref{lemma:ratio_exp} applied pointwise to $a_V = \partial_z \gamma_V(Z_i, X_i)$ and $\hat a_V = \partial_z \hat\gamma_V^{[\ell]}(Z_i, X_i)$ yields, for every $i \in \mathcal{I}_\ell$,
\begin{equation*}
\hat\psi_{2,i} - \big(\theta_2 + \psi_{2,0}(W_i)\big) = \Delta_{1,i}^{[\ell]} + \Delta_{2,i}^{[\ell]} + \Delta_{3,i}^{[\ell]} + R_{\mathrm{nl}}^{[\ell]}(Z_i, X_i),
\end{equation*}
where
\begin{align*}
\Delta_{1,i}^{[\ell]} &:= \left(\frac{\partial_z u_Y(Z_i, X_i)}{\partial_z \gamma_D(Z_i, X_i)} - \alpha_Y(Z_i, X_i) u_Y(Z_i, X_i)\right) \\
&\quad - \left(\frac{\partial_z \gamma_Y(Z_i, X_i)}{\{\partial_z \gamma_D(Z_i, X_i)\}^2}\,\partial_z u_D(Z_i, X_i) + \alpha_D(Z_i, X_i) u_D(Z_i, X_i)\right), \\
\Delta_{2,i}^{[\ell]} &:= v_Y(Z_i, X_i)\big(Y_i - \gamma_Y(Z_i, X_i)\big) + v_D(Z_i, X_i)\big(D_i - \gamma_D(Z_i, X_i)\big), \\
\Delta_{3,i}^{[\ell]} &:= -v_Y(Z_i, X_i) u_Y(Z_i, X_i) - v_D(Z_i, X_i) u_D(Z_i, X_i), \\
R_{\mathrm{nl}}^{[\ell]}(Z_i, X_i) &:= -\frac{\partial_z u_D(Z_i, X_i)\,\partial_z u_Y(Z_i, X_i)}{\partial_z \gamma_D(Z_i, X_i)\,\partial_z \hat\gamma_D^{[\ell]}(Z_i, X_i)} \\
&\quad + \frac{\partial_z \gamma_Y(Z_i, X_i)\,\{\partial_z u_D(Z_i, X_i)\}^2}{\{\partial_z \gamma_D(Z_i, X_i)\}^2\,\partial_z \hat\gamma_D^{[\ell]}(Z_i, X_i)}.
\end{align*}

\emph{Step 2 (Bounding the four fold averages).} On the high-probability event $\{\|u_D\| \leq 1,\, \|u_Y\| \leq 1\}$, we bound the fold average $n_\ell^{-1}\sum_{i \in \mathcal{I}_\ell}$ of each term conditional on $\mathcal{I}_\ell^c$:
\begin{enumerate}[1.]
    \item \emph{Linear Gateaux term $\Delta_{1,i}^{[\ell]}$.} By the Riesz representation definitions of $\alpha_Y$ and $\alpha_D$, $\Ep[\Delta_{1,i}^{[\ell]} \mid \mathcal{I}_\ell^c] = 0$. Using $|\partial_z \gamma_D| \geq c_0$, boundedness of $\partial_z \gamma_Y$ and $\alpha_V$, and Lemma~\ref{lemma:poincare_k},
    \begin{align*}
    \Ep\big[(\Delta_{1,i}^{[\ell]})^2 \mid \mathcal{I}_\ell^c\big] &\lesssim_{c_0, C_0} \|\partial_z u_Y\|^2 + \|\partial_z u_D\|^2 + \|u_Y\|^2 + \|u_D\|^2 \\
    &\lesssim_{\bar Q_k} \|u_Y\|^{2(k-1)/k} + \|u_D\|^{2(k-1)/k} = o_p(1).
    \end{align*}
    Hence $n_\ell^{-1}\sum_{i \in \mathcal{I}_\ell} \Delta_{1,i}^{[\ell]} = o_p(n^{-1/2})$ by Chebyshev's inequality.
    \item \emph{Riesz error term $\Delta_{2,i}^{[\ell]}$.} Because $\Ep[V - \gamma_V(Z, X) \mid Z, X] = 0$ and $\Var(V \mid Z, X) \leq C_0$, we have $\Ep[\Delta_{2,i}^{[\ell]} \mid \mathcal{I}_\ell^c] = 0$ and
    \begin{equation*}
    \Ep\big[(\Delta_{2,i}^{[\ell]})^2 \mid \mathcal{I}_\ell^c\big] \leq 2 C_0\big(\|v_Y\|^2 + \|v_D\|^2\big) = o_p(1),
    \end{equation*}
    so $n_\ell^{-1}\sum_{i \in \mathcal{I}_\ell} \Delta_{2,i}^{[\ell]} = o_p(n^{-1/2})$ by Chebyshev's inequality.
    \item \emph{Bilinear cross-error $\Delta_{3,i}^{[\ell]}$.} By Cauchy--Schwarz and Assumption~\ref{ass:lace2}(ii),
    \begin{equation*}
    \Ep\big[|\Delta_{3,i}^{[\ell]}| \mid \mathcal{I}_\ell^c\big] \leq \|v_Y\|\,\|u_Y\| + \|v_D\|\,\|u_D\| = o_p(n^{-1/2}),
    \end{equation*}
    so $n_\ell^{-1}\sum_{i \in \mathcal{I}_\ell} \Delta_{3,i}^{[\ell]} = o_p(n^{-1/2})$ by Markov's inequality.
    \item \emph{Nonlinear derivative remainder $R_{\mathrm{nl}}^{[\ell]}$ (main step).} Using $|\partial_z \gamma_D| \geq c_0$, $|\partial_z \hat\gamma_D^{[\ell]}| \geq c_0/2$, $|\partial_z \gamma_Y| \leq C_0$, Cauchy--Schwarz, and the $k$-th order reverse Poincar\'e bound~\eqref{eq:msc_qk},
    \begin{align*}
    \Ep\big[|R_{\mathrm{nl}}^{[\ell]}(Z, X)| \mid \mathcal{I}_\ell^c\big]
    &\leq \frac{2}{c_0^2}\,\|\partial_z u_D\|\,\|\partial_z u_Y\| + \frac{2 C_0}{c_0^3}\,\|\partial_z u_D\|^2 \\
    &\leq \frac{2\bar Q_k}{c_0^2}\,\|u_D\|^{(k-1)/k}\|u_Y\|^{(k-1)/k} + \frac{2 C_0 \bar Q_k}{c_0^3}\,\|u_D\|^{2(k-1)/k} = o_p(n^{-1/2}),
    \end{align*}
    where the final rate follows from Assumption~\ref{ass:lace2}(ii) because $\|u_V\| = o_p(n^{-k/(4(k-1))})$ implies $\|u_V\|^{(k-1)/k} = o_p(n^{-1/4})$ and $\|u_V\|^{2(k-1)/k} = o_p(n^{-1/2})$ for $V \in \{D, Y\}$. Markov's inequality yields $n_\ell^{-1}\sum_{i \in \mathcal{I}_\ell} R_{\mathrm{nl}}^{[\ell]}(Z_i, X_i) = o_p(n^{-1/2})$.
\end{enumerate}

Combining the four bounds across all $L$ folds gives the asymptotically linear representation
\begin{equation*}
\sqrt{n}(\hat\theta_2 - \theta_2) = \frac{1}{\sqrt{n}}\sum_{i=1}^n \psi_{2,0}(W_i) + o_p(1) \overset{d}{\to} N(0, V_2).
\end{equation*}

\emph{Step 3 (Variance consistency).} To estimate the variance we need an empirical mean-square bound for the entire fitted score. Applying the first-order identity~\eqref{eq:ratio_1st} from Lemma~\ref{lemma:ratio_exp} together with $|\partial_z \gamma_D| \geq c_0$, $|\partial_z \hat\gamma_D^{[\ell]}| \geq c_0/2$, $|\partial_z \gamma_Y| \leq C_0$, and Lemma~\ref{lemma:poincare_k} avoids fourth moments of $\partial_z u_V$ and directly gives
\begin{align*}
\Ep\left[\left(\frac{\partial_z \hat\gamma_Y^{[\ell]}}{\partial_z \hat\gamma_D^{[\ell]}} - \frac{\partial_z \gamma_Y}{\partial_z \gamma_D}\right)^2 \,\middle|\, \mathcal{I}_\ell^c\right]
&\leq \frac{8}{c_0^2}\,\|\partial_z u_Y\|^2 + \frac{8 C_0^2}{c_0^4}\,\|\partial_z u_D\|^2 \\
&\lesssim_{c_0, C_0, \bar Q_k} \|u_Y\|^{2(k-1)/k} + \|u_D\|^{2(k-1)/k} = o_p(1).
\end{align*}
Likewise, writing $\hat\alpha_V^{[\ell]}(V - \hat\gamma_V^{[\ell]}) - \alpha_V(V - \gamma_V)$ as $v_V(V - \gamma_V) - \hat\alpha_V^{[\ell]} u_V$ and applying $(a - b)^2 \leq 2a^2 + 2b^2$ together with $|\hat\alpha_V^{[\ell]}| \leq C_0$ and $\Var(V \mid Z, X) \leq C_0$, we obtain for each $V \in \{D, Y\}$
\begin{equation*}
\Ep\Big[\big\{\hat\alpha_V^{[\ell]}\big(V - \hat\gamma_V^{[\ell]}\big) - \alpha_V\big(V - \gamma_V\big)\big\}^2 \,\Big|\, \mathcal{I}_\ell^c\Big]
\leq 2 C_0 \|v_V\|^2 + 2 C_0^2 \|u_V\|^2 = o_p(1).
\end{equation*}
By conditional Markov's inequality on each fold, the empirical mean square of $\hat\psi_{2,i} - (\theta_2 + \psi_{2,0}(W_i))$ is $o_p(1)$. Combining this with $\hat\theta_2 \overset{p}{\to} \theta_2$, Cauchy--Schwarz, and the Law of Large Numbers for $n^{-1}\sum_{i=1}^n \psi_{2,0}(W_i)^2 \overset{p}{\to} V_2$ yields $\hat V_2 \overset{p}{\to} V_2$.
\end{proof}

\section{Best Linear Predictor Curves for Heterogeneous LACE} \label{app:blp}

We summarize heterogeneity by projecting each effect onto a fixed set of basis functions, following the orthogonal-signal approach of \citet{semenova2021}. The reporting variable and the trimming variable can differ. For example, we can report a curve in income after downweighting observations in the tails of the instrument.

\subsection{Targets and Orthogonal Moment Construction}

Let $V=v(Z,X)$ be the reporting variable and let $\kappa=\kappa(Z,X)$ be a bounded nonnegative weight with $\Ep[\kappa]>0$. We use $\kappa=1$ for the full population. An independent pilot sample may determine $\kappa$, in which case all expectations in this appendix condition on the pilot. Write $p = p(V) \in \mathbb{R}^K$ for the basis, $\gamma_{D,z} := \partial_z \gamma_D$, and $\gamma_{Y,z} := \partial_z \gamma_Y$. Let $\mathcal T$ be the support of $V$ under the probability measure with density $\kappa/\Ep[\kappa]$ relative to the observation law. The basis is bounded on $\mathcal T$ and on the reporting set $\mathcal V$. Multiplying $\kappa$ by a positive constant scales both sides of each normal equation below by that constant. We can therefore use the unnormalized weight throughout.

For LACE2 define $r := \gamma_{Y,z} / \gamma_{D,z}$ where $\kappa > 0$, assume $\gamma_{D,z} \neq 0$ there, and set products involving $\kappa r$ equal to zero elsewhere. The conditional effect in the weighted population is $\theta_{2,\kappa}(v)=\Ep[\kappa r\mid V=v]/\Ep[\kappa\mid V=v]$ wherever the denominator is positive. Assume $\Ep[\kappa r^2]<\infty$. Its projection $\theta_2^{\mathrm{BLP}}(v)=p(v)'\beta_2$ satisfies
\[
 Q_{\mathcal T}\beta_2=\Ep[\kappa p r],\qquad Q_{\mathcal T}:=\Ep[\kappa pp'].
\]
Indeed, minimizing $\Ep[\kappa\{r-p'b\}^2]$ gives the same normal equations as projecting $\theta_{2,\kappa}(V)$ with weight $\Ep[\kappa\mid V]$. When $\kappa$ is a function of $V$ alone, $\theta_{2,\kappa}(v)=\Ep[r\mid V=v]$ wherever $\kappa(v)>0$.

For LACE1 let $\beta_{D,\kappa}(v) := \Ep[\kappa\,\gamma_{D,z} \mid V = v]$ and $\beta_{Y,\kappa}(v) := \Ep[\kappa\,\gamma_{Y,z} \mid V = v]$. Assume without loss of generality that $\beta_{D,\kappa}(V) \geq 0$ almost surely (otherwise replace $Z$ by $-Z$), and require $\beta_{Y,\kappa} = 0$ wherever $\beta_{D,\kappa} = 0$; both properties follow from a common sign of individual first-stage slopes under the identification assumptions. Define $\theta_{1,\kappa} := \beta_{Y,\kappa} / \beta_{D,\kappa}$ on values with positive compliance; its value where $\beta_{D,\kappa}(v) = 0$ is immaterial because the projection assigns zero weight there. Assuming $\Ep[\beta_{D,\kappa}(V)\,\theta_{1,\kappa}(V)^2] < \infty$, the minimizer of $\Ep[\beta_{D,\kappa}(V)\{\theta_{1,\kappa}(V) - p'b\}^2]$ solves
\[
 H_{\mathcal{T}}\delta_1 = h_Y, \qquad H_{\mathcal{T}} := \Ep[\kappa\, p p'\,\gamma_{D,z}], \qquad h_Y := \Ep[\kappa\, p\,\gamma_{Y,z}].
\]
These equations estimate $\theta_1^{\mathrm{BLP}}(v) = p(v)'\delta_1$ without dividing by a fitted local slope. A constant basis gives the tapered ratio $\Ep[\kappa\,\gamma_{Y,z}] / \Ep[\kappa\,\gamma_{D,z}]$, which equals global LACE1 when $\kappa=1$. More generally the projection recovers the conditional curve on its weighted support whenever the curve lies in the span of $p$. Positive definiteness of the relevant Gram matrix is a separate rank condition in each projection.

For coordinates $j,k\in\{1,\ldots,K\}$, define $m(W,g)=w(Z,X)\partial_z g(Z,X)$. The four weights for $m_{1,Y,j}$, $m_{1,D,jk}$, $m_{2,Y,j}$, and $m_{2,D,j}$ are respectively
\[
 \kappa p_j,\qquad \kappa p_j p_k,\qquad \kappa p_j / \gamma_{D,z},\qquad -\kappa p_j\,\gamma_{Y,z} / \gamma_{D,z}^2 .
\]
Let their representers be $\alpha_{1,j}$, $\alpha_{1,jk}$, $\alpha_{2,Y,j}$, and $\alpha_{2,D,j}$. For each weight assume the trace and integrability conditions of Lemma~\ref{lemma:adjoint} on every component of the conditional support for the allowed regression perturbations. In particular, the weight is absolutely continuous in $z$ there and $sw-\partial_z w$ is square integrable. Thus $\Ep[w\partial_z g]=\Ep[(sw-\partial_z w)g]$. We may use the full adjoint $sw-\partial_z w$ as a representer. Its orthogonal projection onto a restricted closed tangent space gives the minimal representer on that space.

The adjoint product rule determines which scores can be reused: for a base weight $w$ and an additional multiplier $b$, the adjoint is $b(sw-\partial_z w)-w\partial_z b$ under the same trace conditions.

\emph{Case~A ($b$ depends only on $X$).} Since $\partial_z b = 0$, we may directly multiply an existing full-adjoint score by $b(X)$ (for instance, multiplying a score already constructed for an instrument taper by an income basis or a discontinuous subgroup indicator in $X$). For a representer specified only on a restricted tangent space, the same reuse requires that $bg$ remain in that space for every admissible perturbation $g$, or that the representer identity hold conditionally on $X$.

\emph{Case~B ($b$ varies with $z$).} Whenever the new factor varies with $z$ (for example, applying a taper in $Z$ to an untrimmed score), the $-w\partial_z b$ term enters and dedicated Riesz regression for the complete weight is needed. A jump discontinuity in $z$ can also introduce a boundary evaluation. For the polynomial basis $(1, Z, \ldots, Z^{K-1})'$, the linear LACE1 moments involve only $2K-1$ distinct tapered monomials.

\subsection{Estimation Procedure and Uniform Inference}

Write $\kappa_i=\kappa(Z_i,X_i)$. Using an $L$-fold cross-fitting partition $\{\mathcal{I}_\ell\}_{\ell=1}^L$, construct for each observation $i \in \mathcal{I}_\ell$ and each $j, k \in \{1, \ldots, K\}$ the cross-fitted orthogonal scores
\begin{align*}
\hat h_{Y,i}^{(j)} &:= \kappa_i\,p_j(V_i)\,\partial_z \hat\gamma_Y^{[\ell]}(Z_i, X_i)
+ \hat\alpha_{1,j}^{[\ell]}(Z_i, X_i)\big(Y_i - \hat\gamma_Y^{[\ell]}(Z_i, X_i)\big), \\
\hat H_{\mathcal{T},i}^{(j,k)} &:= \kappa_i\,p_j(V_i)\,p_k(V_i)\,\partial_z \hat\gamma_D^{[\ell]}(Z_i, X_i)
+ \hat\alpha_{1,jk}^{[\ell]}(Z_i, X_i)\big(D_i - \hat\gamma_D^{[\ell]}(Z_i, X_i)\big), \\
\hat S_{2,i}^{(j)} &:= \kappa_i\,p_j(V_i)\,\frac{\partial_z \hat\gamma_Y^{[\ell]}(Z_i, X_i)}{\partial_z \hat\gamma_D^{[\ell]}(Z_i, X_i)} \\
&\quad + \sum_{U \in \{D, Y\}} \hat\alpha_{2,U,j}^{[\ell]}(Z_i, X_i)\big(U_i - \hat\gamma_U^{[\ell]}(Z_i, X_i)\big).
\end{align*}
Form the sample averages
\begin{equation*}
\hat H_{\mathcal{T}} := \frac{1}{n}\sum_{i=1}^n \hat H_{\mathcal{T},i}, \qquad
\hat h_Y := \frac{1}{n}\sum_{i=1}^n \hat h_{Y,i}, \qquad
\hat Q_{\mathcal{T}} := \frac{1}{n}\sum_{i=1}^n \kappa_i\,p(V_i)p(V_i)',
\end{equation*}
and estimate the projection coefficients and curves by
\begin{align*}
\hat\delta_1 &:= \hat H_{\mathcal{T}}^{-1}\hat h_Y, \qquad
\hat\beta_2 := \hat Q_{\mathcal{T}}^{-1}\,\frac{1}{n}\sum_{i=1}^n \hat S_{2,i}, \\
\hat\theta_1^{\mathrm{BLP}}(v) &:= p(v)'\hat\delta_1, \qquad
\hat\theta_2^{\mathrm{BLP}}(v) := p(v)'\hat\beta_2.
\end{align*}
When the population compliance matrix is positive definite, a vanishing eigenvalue floor is inactive with probability tending to one. A ridge of order $o(n^{-1/2})$ perturbs the estimator by $o_p(n^{-1/2})$ under the same condition.

Define the estimated influence functions at each $v \in \mathcal{V}$:
\begin{align*}
\hat\varphi_{1,i}(v) &:= p(v)'\hat H_{\mathcal{T}}^{-1}\big(\hat h_{Y,i} - \hat H_{\mathcal{T},i}\,\hat\delta_1\big), \\
\hat\varphi_{2,i}(v) &:= p(v)'\hat Q_{\mathcal{T}}^{-1}\big(\hat S_{2,i} - \kappa_i\,p(V_i)p(V_i)'\hat\beta_2\big),
\end{align*}
and estimated pointwise standard deviations $\hat\sigma_m(v) := (n^{-1}\sum_{i=1}^n \hat\varphi_{m,i}(v)^2)^{1/2}$ for $m \in \{1, 2\}$. For uniform bands over $\mathcal{V}$, draw i.i.d.\ standard normal multipliers $\xi_1, \ldots, \xi_n \sim N(0, 1)$ independent of the data and set $\hat c_{m, 1-\tau}$ to the $(1-\tau)$-quantile of the conditional distribution of $\sup_{v \in \mathcal{V}} |n^{-1/2}\sum_{i=1}^n \xi_i \hat\varphi_{m,i}(v) / \hat\sigma_m(v)|$ given $\{W_i\}_{i=1}^n$. Dividing $\hat\sigma_m(v)$ by $\sqrt n$ gives the standard error.

\begin{proposition}[Asymptotic Normality and Uniform Bands for BLP Curves] \label{prop:blp}
Let $K$ and the number of folds be fixed. Suppose the bounded basis and weighted adjoint conditions above hold. For the LACE1 projection assume $H_{\mathcal T}\succ0$ and the moment and nuisance-rate conditions of Theorem~\ref{thm:lace1} for each entry of $h_Y$ and $H_{\mathcal T}$. For the LACE2 projection assume $Q_{\mathcal T}\succ0$ and the corresponding conditions of Theorem~\ref{thm:lace2} for each numerator coordinate, with the true and fitted denominator bounds on the active region. The regression rates apply to perturbations in the classes of Lemma~\ref{lemma:poincare_k}. For the curve under consideration assume $\inf_{v\in\mathcal V}\sigma_m(v)>0$, where $\sigma_m(v)^2=\Ep[\varphi_{m,0}(W;v)^2]$ and $\varphi_{m,0}$ denotes the oracle counterpart of $\hat\varphi_{m,i}$. The following conclusions hold for that projection.
\begin{enumerate}[(i)]
    \item \emph{(Uniform Asymptotic Linearity and Weak Convergence)} The BLP curve estimator is uniformly asymptotically linear and converges weakly as a process in $\ell^\infty(\mathcal{V})$ to a centered Gaussian process. Namely,
    \begin{align*}
    \sqrt{n}\big(\hat\theta_m^{\mathrm{BLP}}(v) - \theta_m^{\mathrm{BLP}}(v)\big)
    &= \frac{1}{\sqrt{n}}\sum_{i=1}^n \varphi_{m,0}(W_i; v) + o_p(1) \\
    &\rightsquigarrow \mathbb{G}_m(v) \qquad \text{in } \ell^\infty(\mathcal{V}),
    \end{align*}
    where $\mathbb{G}_m$ is a tight centered Gaussian process with covariance kernel
    \begin{equation*}
    \Sigma_m(v, v') := \Ep\big[\varphi_{m,0}(W; v)\,\varphi_{m,0}(W; v')\big].
    \end{equation*}
    \item \emph{(Uniform Multiplier-Bootstrap Validity)} The Gaussian multiplier-bootstrap confidence band
    \begin{equation*}
    \mathrm{CB}_{m, 1-\tau}(v) := \left[\hat\theta_m^{\mathrm{BLP}}(v) \pm \hat c_{m, 1-\tau}\,\frac{\hat\sigma_m(v)}{\sqrt{n}}\right], \qquad v \in \mathcal{V},
    \end{equation*}
    achieves asymptotic uniform coverage $1 - \tau$ over $\mathcal{V}$: $\Pr(\theta_m^{\mathrm{BLP}}(v) \in \mathrm{CB}_{m, 1-\tau}(v)$ for all $v \in \mathcal{V}) \to 1 - \tau$.
\end{enumerate}
\end{proposition}

\begin{proof}
We establish~(i) by deriving the asymptotic linear expansion of the $K$-dimensional projection coefficients and lifting it to $\ell^\infty(\mathcal{V})$, and then establish~(ii) by verifying consistency of the multiplier law and continuity of the limiting supremum distribution.

\emph{Part~(i).} Because the basis dimension $K$ is fixed and the weights $\kappa\,p_j(V)$ and $\kappa\,p_j(V)p_k(V)$ are uniformly bounded, each entry of the cross-fitted vector $\hat h_Y \in \mathbb{R}^K$ and matrix $\hat H_{\mathcal{T}} \in \mathbb{R}^{K\times K}$ satisfies the asymptotic linearity and mean-square score bounds of Theorem~\ref{thm:lace1}. In particular, $\hat H_{\mathcal{T}} = H_{\mathcal{T}} + O_p(n^{-1/2})$, so nonsingularity of $H_{\mathcal{T}}$ implies $\hat H_{\mathcal{T}}^{-1} = H_{\mathcal{T}}^{-1} + O_p(n^{-1/2})$ with probability tending to one. Using the population normal equation $h_Y = H_{\mathcal{T}}\delta_1$, we write
\begin{align*}
\sqrt{n}(\hat\delta_1 - \delta_1)
&= \hat H_{\mathcal{T}}^{-1}\sqrt{n}\big((\hat h_Y - h_Y) - (\hat H_{\mathcal{T}} - H_{\mathcal{T}})\delta_1\big) \\
&= \frac{1}{\sqrt{n}}\sum_{i=1}^n H_{\mathcal{T}}^{-1}\big(h_{Y,0}(W_i) - H_{\mathcal{T},0}(W_i)\,\delta_1\big) + o_p(1),
\end{align*}
where $h_{Y,0}(W)$ and $H_{\mathcal{T},0}(W)$ denote the oracle counterparts of $\hat h_{Y,i}$ and $\hat H_{\mathcal{T},i}$ (which satisfy $\Ep[h_{Y,0}(W) - H_{\mathcal{T},0}(W)\delta_1] = 0$). By the same argument, applying Theorem~\ref{thm:lace2} coordinatewise to $\hat S_2 \in \mathbb{R}^K$ and the Law of Large Numbers to $\hat Q_{\mathcal{T}} := n^{-1}\sum_{i=1}^n \kappa_i p(V_i)p(V_i)' \overset{p}{\to} Q_{\mathcal{T}}$ yields
\begin{equation*}
\sqrt{n}(\hat\beta_2 - \beta_2)
= \frac{1}{\sqrt{n}}\sum_{i=1}^n Q_{\mathcal{T}}^{-1}\big(S_{2,0}(W_i) - \kappa_i\,p(V_i)p(V_i)'\beta_2\big) + o_p(1).
\end{equation*}
For $m \in \{1, 2\}$, let $\eta_m(W_i) \in \mathbb{R}^K$ denote the mean-zero summand in the corresponding expansion above, and let $\Omega_m := \Ep[\eta_m(W)\eta_m(W)']$. By the multivariate central limit theorem, $n^{-1/2}\sum_{i=1}^n \eta_m(W_i) \overset{d}{\to} Z_m \sim N(0, \Omega_m)$. Consider the linear evaluation map $L : \mathbb{R}^K \to \ell^\infty(\mathcal{V})$ defined by $(Lb)(v) := p(v)'b$. Because $\sup_{v\in\mathcal{V}}\|p(v)\|_2 \leq C_p < \infty$, we have $\|Lb\|_{\infty} \leq C_p \|b\|_2$, so $L$ is continuous. Applying $L$ to the coefficient expansion and invoking the continuous mapping theorem establishes both the uniform linear expansion and weak convergence to $G_m(\cdot) = p(\cdot)'Z_m$ in $\ell^\infty(\mathcal{V})$.

\emph{Part~(ii).} We first show consistency of the empirical covariance $\hat\Omega_m$ and pointwise standard errors $\hat\sigma_m(v)$. The foldwise mean-square score bounds in Theorems~\ref{thm:lace1} and~\ref{thm:lace2}, together with $\sqrt{n}$-consistency of the Gram inverses and coefficient estimators, give $n^{-1}\sum_{i=1}^n \|\hat\eta_{m,i} - \eta_m(W_i)\|_2^2 = o_p(1)$. By Cauchy--Schwarz and the Law of Large Numbers for $n^{-1}\sum_{i=1}^n \eta_m(W_i)\eta_m(W_i)'$, it follows that $\hat\Omega_m := n^{-1}\sum_{i=1}^n \hat\eta_{m,i}\hat\eta_{m,i}' \overset{p}{\to} \Omega_m$.

Since $\sup_{v\in\mathcal{V}}\|p(v)\|_2 \leq C_p$, we have $\sup_{v\in\mathcal{V}}|p(v)'(\hat\Omega_m - \Omega_m)p(v)| \leq C_p^2\|\hat\Omega_m - \Omega_m\|_{\mathrm{op}} = o_p(1)$. Combined with the positive lower bound $\inf_{v\in\mathcal{V}}\sigma_m(v) > 0$, this yields $\sup_{v\in\mathcal{V}}|\hat\sigma_m(v) - \sigma_m(v)| = o_p(1)$ and $\sup_{v\in\mathcal{V}}|\hat\sigma_m(v)^{-1} - \sigma_m(v)^{-1}| = o_p(1)$.

Next, consider the multiplier process $\hat G_m^*(v) := p(v)'\hat Z_m^*$, where $\hat Z_m^* := n^{-1/2}\sum_{i=1}^n \xi_i \hat\eta_{m,i}$ with i.i.d.\ $\xi_i \sim N(0,1)$ independent of the data. Conditional on the data $\mathcal{D}_n := \{W_i\}_{i=1}^n$, the vector $\hat Z_m^*$ is exactly $N(0, \hat\Omega_m)$. Since $\hat\Omega_m \overset{p}{\to} \Omega_m$ and $\hat\sigma_m \overset{p}{\to} \sigma_m$ uniformly on $\mathcal{V}$, the conditional distribution of $\sup_{v\in\mathcal{V}}|\hat G_m^*(v)/\hat\sigma_m(v)|$ given $\mathcal{D}_n$ converges weakly in probability to the distribution of
\[
  S := \sup_{v\in\mathcal{V}} \left|\frac{p(v)'Z_m}{\sigma_m(v)}\right| \overset{d}{=} \sup_{v\in\mathcal{V}} |a(v)'N|,
  \qquad a(v) := \frac{\Omega_m^{1/2} p(v)}{\sigma_m(v)},
\]
where $N \sim N(0, I_K)$ is standard Gaussian in $\mathbb{R}^K$ and each $a(v)$ is a unit vector ($\|a(v)\|_2^2 = p(v)'\Omega_m p(v)/\sigma_m(v)^2 = 1$). Likewise, part~(i) and uniform consistency of $\hat\sigma_m$ imply that the studentized estimation error $\sup_{v\in\mathcal{V}}|\sqrt{n}(\hat\theta_m^{\mathrm{BLP}}(v) - \theta_m^{\mathrm{BLP}}(v))/\hat\sigma_m(v)|$ converges in distribution to $S$.

It remains to verify that the cumulative distribution function $F_S$ of $S$ is continuous and strictly increasing on $(0, \infty)$, so that convergence in distribution implies convergence of the $(1-\tau)$-quantile $\hat c_{m,1-\tau} \overset{p}{\to} F_S^{-1}(1-\tau)$ and coverage $\Pr(S_n \leq \hat c_{m,1-\tau}) \to 1-\tau$.

To prove this, let $E := \mathrm{span}\{a(v) : v \in \mathcal{V}\} \subseteq \mathbb{R}^K$, which has dimension $r := \dim(E) \geq 1$ because $\|a(v)\|_2 = 1$. Let $N_E$ be the orthogonal projection of $N$ onto $E$; since $N$ is isotropic Gaussian, $N_E$ is standard Gaussian in $E$, and we may write its polar decomposition $N_E = R\,\Theta$, where $R := \|N_E\|_2$ follows a $\chi_r$ distribution and is independent of the unit direction $\Theta := N_E / R \in E \cap \mathbb{S}^{K-1}$. Because every $a(v) \in E$, we have $a(v)'N = a(v)'N_E = R\,a(v)'\Theta$, and hence
\[
  S = R \cdot h(\Theta), \qquad h(\Theta) := \sup_{v\in\mathcal{V}} |a(v)'\Theta|.
\]
For every unit vector $u \in E$, we have $h(u) > 0$ (otherwise $u$ would be orthogonal to all $a(v)$ and hence to $E = \mathrm{span}\{a(v)\}$, contradicting $u \in E$ and $\|u\|_2 = 1$). Conditional on $\Theta$, the random variable $S = h(\Theta) R$ is a strictly positive multiple of a $\chi_r$ variable and therefore admits a strictly positive Lebesgue density on $(0, \infty)$. Integrating over $\Theta$ shows that $S$ itself has a strictly positive Lebesgue density on $(0, \infty)$, so $F_S$ is continuous and strictly increasing on $(0, \infty)$. Consequently $\hat c_{m,1-\tau} \overset{p}{\to} F_S^{-1}(1-\tau)$, and Slutsky's theorem yields the asserted asymptotic uniform coverage $1-\tau$.
\end{proof}

\begin{remark}[Growing series and kernel localization]
The bands cover the fixed-basis projections. Coverage for the underlying conditional effects requires a bound on the projection error. A growing basis or a shrinking kernel also changes the nuisance rates and the distributional approximation. The series framework of \citet{semenova2021} gives conditions to check when developing such an extension.
\end{remark}

\section{Smooth Trimming and Auxiliary Sample Splitting} \label{app:trimming}

When the first-stage slope approaches zero in the instrument tails, we can restrict the target to a region with adequate first-stage variation. A hard cutoff contributes boundary evaluations in the adjoint of an average derivative. For example, integration by parts on an interior interval $[a,b]$ gives the term $[g(z,x)f_{Z\mid X}(z\mid x)]_a^b$. If the density is positive there and the tangent class contains unrestricted boundary perturbations, point evaluation has no bounded extension to $L^2(P_{Z,X})$. A smooth taper removes these terms at $a$ and $b$. How we select the interval determines which population parameter we can cover and whether endpoint uncertainty enters its influence function.

\subsection{Smooth \texorpdfstring{$C^1$}{C1} Tukey Taper and Auxiliary Sample Splitting}

Given endpoints $a < b$ and a taper width $\delta \in (0, (b - a)/2)$ (e.g., $\delta = 0.1(b - a)$), define the raised-cosine (Tukey) taper $\kappa_{[a,b],\delta} : \mathbb{R} \to [0, 1]$ by
\begin{equation} \label{eq:tukey_taper}
\kappa_{[a,b],\delta}(z) :=
\begin{cases}
\tfrac{1}{2}\big(1 - \cos(\pi (z - a)/\delta)\big), & z \in (a, a + \delta), \\
1, & z \in [a + \delta, b - \delta], \\
\tfrac{1}{2}\big(1 - \cos(\pi (b - z)/\delta)\big), & z \in (b - \delta, b), \\
0, & z \notin (a, b).
\end{cases}
\end{equation}
By construction, $\kappa_{[a,b],\delta} \in C^1(\mathbb{R})$ with bounded derivative $|\kappa_{[a,b],\delta}'(z)| \leq \pi / (2\delta)$ and vanishes smoothly with zero derivative at both endpoints, so that $\kappa_{[a,b],\delta}(a) = \kappa_{[a,b],\delta}(b) = \kappa_{[a,b],\delta}'(a) = \kappa_{[a,b],\delta}'(b) = 0$.

\begin{algorithm}[Auxiliary-Split Smooth Trimming for LACE2 and BLP Curves] \label{alg:trimming}
\leavevmode
\begin{enumerate}[1.]
    \item \emph{Auxiliary split.} Randomly partition $\{1, \ldots, n\}$ into an auxiliary fold $\mathcal{I}_0$ of size $n_0 := \lfloor \pi_0 n \rfloor$ (for a fixed fraction $\pi_0 \in (0, 1)$, e.g., $\pi_0 = 0.10$) and a main estimation sample $\mathcal{I}_{\mathrm{main}} := \{1, \ldots, n\} \setminus \mathcal{I}_0$ of size $n_{\mathrm{main}} := n - n_0$.
    \item \emph{Region selection on $\mathcal{I}_0$.} Using only observations in $\mathcal{I}_0$, choose trimming endpoints $[\hat a_0, \hat b_0]$ (e.g., the empirical quantiles $[\hat q_{0.05}^{(0)}, \hat q_{0.95}^{(0)}]$ of $Z$ on $\mathcal{I}_0$ on which a preliminary first-stage derivative estimate is bounded away from zero) and define the $\mathcal{I}_0$-measurable taper $\kappa_0(z) := \kappa_{[\hat a_0, \hat b_0], \delta_0}(z)$ with $\delta_0 := 0.1(\hat b_0 - \hat a_0)$.
    \item \emph{Main-sample estimation.} Conditional on $\mathcal{I}_0$, set $\hat\mu_{\kappa_0} := n_{\mathrm{main}}^{-1}\sum_{i \in \mathcal{I}_{\mathrm{main}}} \kappa_0(Z_i)$ and $\hat w_0(Z_i) := \kappa_0(Z_i) / \hat\mu_{\kappa_0}$. Partition $\mathcal{I}_{\mathrm{main}}$ into $L$ folds $\{\mathcal{I}_\ell\}_{\ell=1}^L$. For each fold $\ell$, use the nested training split of Algorithm~\ref{alg:lace2} within $\mathcal{I}_{\mathrm{main}}\setminus\mathcal{I}_\ell$ to fit the regression learners $(\hat\gamma_D^{[\ell]}, \hat\gamma_Y^{[\ell]})$ and the unnormalized Riesz representers $(\tilde\alpha_{2,Y,\kappa_0}^{[\ell]}, \tilde\alpha_{2,D,\kappa_0}^{[\ell]})$ for the $\kappa_0$-weighted derivative functionals. Define weighted ratio terms as zero off the active interval, and set $\hat\alpha_{2,V,\kappa_0}^{[\ell]} := \tilde\alpha_{2,V,\kappa_0}^{[\ell]} / \hat\mu_{\kappa_0}$ for $V \in \{D, Y\}$. Evaluate the normalized score
    \begin{align*}
    \hat\psi_{2,\kappa_0, i} &:= \hat w_0(Z_i)\,\frac{\partial_z \hat\gamma_Y^{[\ell]}(Z_i, X_i)}{\partial_z \hat\gamma_D^{[\ell]}(Z_i, X_i)} \\
    &\quad + \hat\alpha_{2,Y,\kappa_0}^{[\ell]}(Z_i, X_i)\big(Y_i - \hat\gamma_Y^{[\ell]}(Z_i, X_i)\big)
    + \hat\alpha_{2,D,\kappa_0}^{[\ell]}(Z_i, X_i)\big(D_i - \hat\gamma_D^{[\ell]}(Z_i, X_i)\big),
    \end{align*}
    yielding $\hat\theta_{2,\kappa_0} := n_{\mathrm{main}}^{-1}\sum_{i \in \mathcal{I}_{\mathrm{main}}} \hat\psi_{2,\kappa_0, i}$ and centered variance estimator
    \begin{equation*}
    \hat V_{2,\kappa_0} := \frac{1}{n_{\mathrm{main}}}\sum_{i \in \mathcal{I}_{\mathrm{main}}} \big(\hat\psi_{2,\kappa_0, i} - \hat\theta_{2,\kappa_0}\,\hat w_0(Z_i)\big)^2.
    \end{equation*}
    For smooth-trimmed BLP curves over $V=v(Z,X)$, apply Appendix~\ref{app:blp} on $\mathcal{I}_{\mathrm{main}}$ with unnormalized weight $\kappa_0(Z_i)$.
\end{enumerate}
\end{algorithm}

\subsection{Formal Justification}

Let $P$ denote expectation over a new observation, independent of the data used to choose $\kappa_0$. With $r=y/d$ on the active interval, the conditional target is $\theta_{2,\kappa_0}=P(\kappa_0r)/\mu_{\kappa_0}$, where $\mu_{\kappa_0}=P\kappa_0$. In weighted products we set the term to zero off the active interval before evaluating a ratio. This convention allows the untrimmed first-stage slope to vanish in the tails.

\begin{proposition}[Inference with an independently selected taper] \label{prop:trimming}
Suppose that on an $\mathcal{I}_0$-measurable event with probability tending to one, the pilot-selected taper $\kappa_0$ satisfies:
\begin{enumerate}[(a)]
    \item \emph{(Pilot regularity)} $\mu_{\kappa_0} \ge c_\kappa > 0$, $\delta_0 \ge c_\delta > 0$, and $|d| \ge c_0 > 0$ on the active interval of $\kappa_0$.
    \item \emph{(Weighted adjoints)} For $c \in \{1/d, -y/d^2\}$, $c$ is locally absolutely continuous in $z$ on the active interval, the weighted adjoints $s\kappa_0 c - \partial_z(\kappa_0 c)$ are uniformly bounded, and the integrability and zero-trace conditions of Lemma~\ref{lemma:adjoint} hold for all admissible perturbations at every endpoint of every conditional support component (and likewise for the relevant basis weights of Appendix~\ref{app:blp} when forming BLP bands).
    \item \emph{(Conditional LACE2 rates and moments)} Conditional on the pilot, the smoothness, boundedness, and nuisance-rate conditions of Theorem~\ref{thm:lace2} hold for the weighted scores (in probability over pilots) with $k \ge 3$, a fitted denominator bound on the active interval, and regression error rates in the norms of Lemma~\ref{lemma:poincare_k}; moreover, the conditional oracle fourth moments are uniformly bounded and the conditional influence variance stays bounded below by a positive constant.
    \item \emph{(BLP regularity)} For BLP bands, the conditions of Proposition~\ref{prop:blp} hold conditionally on the pilot with uniform bounds on the basis and required moments and positive lower bounds on the Gram eigenvalues and pointwise standard deviations.
\end{enumerate}
Then the following assertions hold.
\begin{enumerate}[(i)]
\item For $c_Y=1/d$ and $c_D=-y/d^2$, the normalized weighted derivative moments $g\mapsto P[\kappa_0 c_U\partial_z g]/\mu_{\kappa_0}$ admit bounded representers
\[
 \alpha_{2,U,\kappa_0}=\frac{s\kappa_0 c_U-\partial_z(\kappa_0c_U)}{\mu_{\kappa_0}},\qquad U\in\{Y,D\}.
\]
Taking the adjoints of the respective basis weights gives the unnormalized BLP representers.
\item Let $\varepsilon_U=U-\gamma_U(Z,X)$ and define
\[
 \psi_{2,\kappa_0,0}=\frac{\kappa_0}{\mu_{\kappa_0}}(r-\theta_{2,\kappa_0})+\sum_{U\in\{Y,D\}}\alpha_{2,U,\kappa_0}\varepsilon_U,
 \qquad V_{2,\kappa_0}=P\psi_{2,\kappa_0,0}^2.
\]
Conditional on the pilot, the estimator has the expansion
\[
 \sqrt{n_{\mathrm{main}}}(\hat\theta_{2,\kappa_0}-\theta_{2,\kappa_0})
 =\frac{1}{\sqrt{n_{\mathrm{main}}}}\sum_{i\in\mathcal I_{\mathrm{main}}}\psi_{2,\kappa_0,0}(W_i)+o_p(1).
\]
Moreover, $\hat V_{2,\kappa_0}-V_{2,\kappa_0}=o_p(1)$, and the conditional law of the studentized statistic tends to $N(0,1)$ in probability over pilots.
\item The Wald interval $\hat\theta_{2,\kappa_0}\pm z_{1-\tau/2}\sqrt{\hat V_{2,\kappa_0}/n_{\mathrm{main}}}$ covers the pilot-defined parameter with unconditional probability tending to $1-\tau$. Each BLP band covers its corresponding pilot-defined projection simultaneously over its reporting set with the same limiting probability.
\end{enumerate}
\end{proposition}

\begin{proof}
Throughout the proof, let $\mathcal{E}_n$ denote the $\mathcal{I}_0$-measurable event on which the pilot-selected taper satisfies $\mu_{\kappa_0} \geq c_\kappa > 0$, $\delta_0 \geq c_\delta > 0$, $|d| \geq c_0 > 0$ on the active interval, and the stated uniform adjoint and moment bounds; by hypothesis, $\Pr(\mathcal{E}_n) \to 1$.

\emph{Part~(i).} Fix a realization of the pilot $\mathcal{I}_0$ in $\mathcal{E}_n$, so that $\kappa_0$ is deterministic. For $U \in \{Y, D\}$, we apply Lemma~\ref{lemma:adjoint} with weight $v := \kappa_0 c_U / \mu_{\kappa_0}$. At the two taper endpoints $\hat a_0$ and $\hat b_0$, the raised-cosine construction~\eqref{eq:tukey_taper} enforces $\kappa_0(\hat a_0) = \kappa_0(\hat b_0) = 0$, which eliminates boundary evaluations there. If a connected component of the conditional support of $Z \mid X = x$ terminates inside $(\hat a_0, \hat b_0)$, the assumed zero-trace condition eliminates $g(z,x)\kappa_0(z)c_U(z,x)f_{Z\mid X}(z\mid x)$ at that endpoint as well. Lemma~\ref{lemma:adjoint} therefore yields the representer $\alpha_{2,U,\kappa_0} = (s\kappa_0 c_U - \partial_z(\kappa_0 c_U))/\mu_{\kappa_0}$. Expanding the derivative via the product rule,
\[
  s\kappa_0 c_U - \partial_z(\kappa_0 c_U) = \kappa_0(s c_U - \partial_z c_U) - \kappa_0' c_U,
\]
and noting that $|\kappa_0'| \leq \pi/(2\delta_0) \leq \pi/(2c_\delta)$ and $\mu_{\kappa_0} \geq c_\kappa$, the assumed uniform bounds on $s, c_U, \partial_z c_U$ over the active interval ensure that $\alpha_{2,U,\kappa_0}$ is uniformly bounded. The identical calculation with $\kappa_0$ multiplied by each basis entry $p_j(V)$ gives the unnormalized BLP representers.

\emph{Part~(ii).} Conditional on $\mathcal{I}_0$, the main-sample observations $\{W_i : i \in \mathcal{I}_{\mathrm{main}}\}$ are i.i.d.\ with distribution $P$ and $\kappa := \kappa_0$ is deterministic. Abbreviate $\mu := P\kappa$, $\theta := \theta_{2,\kappa_0} = P(\kappa r)/\mu$, and $\psi := \psi_{2,\kappa_0,0}$. Define the unnormalized oracle numerator score $T := \kappa r + \mu \sum_{U \in \{Y,D\}} \alpha_{2,U,\kappa_0}\varepsilon_U$, whose expectation is $PT = P(\kappa r) = \mu\theta$. Rearranging $T - PT$ gives the algebraic identity
\begin{align*}
  T - PT &= \kappa r - \mu\theta + \mu\sum_{U\in\{Y,D\}} \alpha_{2,U,\kappa_0}\varepsilon_U \\
  &= \mu\left(\frac{\kappa}{\mu}(r - \theta) + \sum_{U\in\{Y,D\}} \alpha_{2,U,\kappa_0}\varepsilon_U\right) + \theta(\kappa - \mu)
  = \mu\psi + \theta(\kappa - \mu).
\end{align*}
Let $\hat T := n_{\mathrm{main}}^{-1}\sum_{i \in \mathcal{I}_{\mathrm{main}}} \hat T_i$ be the cross-fitted unnormalized numerator average and $\hat\mu := n_{\mathrm{main}}^{-1}\sum_{i \in \mathcal{I}_{\mathrm{main}}} \kappa(Z_i)$, so that $\hat\theta_{2,\kappa_0} = \hat T / \hat\mu$. Applying the foldwise decomposition and remainder bounds of Theorem~\ref{thm:lace2} conditional on $\mathcal{I}_0$ yields $\sqrt{n_{\mathrm{main}}}(\hat T - PT) = n_{\mathrm{main}}^{-1/2}\sum_{i \in \mathcal{I}_{\mathrm{main}}} (T_i - PT) + o_p(1)$, while $\hat\mu - \mu = n_{\mathrm{main}}^{-1}\sum_{i \in \mathcal{I}_{\mathrm{main}}}(\kappa(Z_i) - \mu) = O_p(n_{\mathrm{main}}^{-1/2})$. Expanding the ratio around $(PT, \mu)$ and substituting $T_i - PT = \mu\psi_i + \theta(\kappa(Z_i) - \mu)$ cancels the $\theta(\kappa - \mu)$ term:
\[
  \sqrt{n_{\mathrm{main}}}(\hat\theta_{2,\kappa_0} - \theta)
  = \frac{\sqrt{n_{\mathrm{main}}}\big((\hat T - PT) - \theta(\hat\mu - \mu)\big)}{\hat\mu}
  = \frac{1}{\sqrt{n_{\mathrm{main}}}}\sum_{i \in \mathcal{I}_{\mathrm{main}}} \psi(W_i) + o_p(1),
\]
using $\hat\mu = \mu + o_p(1)$ and $\mu \geq c_\kappa > 0$.

For variance consistency and asymptotic normality, observe that the empirical score $\hat\psi_{2,\kappa_0, i} - \hat\theta_{2,\kappa_0}\hat w_0(Z_i)$ equals $(\hat T_i - \hat\theta_{2,\kappa_0}\kappa(Z_i))/\hat\mu$. The foldwise mean-square consistency of $\hat T_i$ for $T_i$ together with $\hat\theta_{2,\kappa_0} - \theta = o_p(1)$ and $\hat\mu - \mu = o_p(1)$ gives $\hat V_{2,\kappa_0} - V_{2,\kappa_0} = o_p(1)$. On $\mathcal{E}_n$, the uniform fourth-moment bound on $\psi$ and positive lower bound on $V_{2,\kappa_0}$ verify Lyapunov's condition conditional on $\mathcal{I}_0$, so the conditional law of $\sqrt{n_{\mathrm{main}}}(\hat\theta_{2,\kappa_0} - \theta)/\hat V_{2,\kappa_0}^{1/2}$ converges in distribution to $N(0, 1)$ in probability over pilots.

\emph{Part~(iii).} Let $C_n(\mathcal{I}_0) := \Pr\big(\theta_{2,\kappa_0} \in \mathrm{CI}_{1-\tau} \mid \mathcal{I}_0\big)$ denote the conditional coverage probability of the Wald interval. Part~(ii) implies $C_n(\mathcal{I}_0) \overset{p}{\to} 1 - \tau$. Because $0 \leq C_n(\mathcal{I}_0) \leq 1$, the bounded convergence theorem yields $\Pr(\theta_{2,\kappa_0} \in \mathrm{CI}_{1-\tau}) = \Ep[C_n(\mathcal{I}_0)] \to 1 - \tau$.

For the BLP bands, work conditional on $\mathcal{I}_0 \in \mathcal{E}_n$ and fix $m \in \{1, 2\}$. To show that the conditional coverage probability $C_{m,n}^{\mathrm{BLP}}(\mathcal{I}_0)$ converges in probability to $1 - \tau$, it suffices to show that every subsequence has a further subsequence along which $C_{m,n}^{\mathrm{BLP}}(\mathcal{I}_0) \to 1 - \tau$ almost surely (or along any deterministic sequence of admissible pilots in $\mathcal{E}_n$).

Along any sequence of admissible pilots, the conditional coefficient covariance matrices $\Omega_{m,\kappa_0}$ have uniformly bounded entries, and the closed sets of unit reporting directions $A_n := \{a_n(v) := \Omega_{m,\kappa_0}^{1/2} p(v)/\sigma_{m,\kappa_0}(v) : v \in \mathcal{V}\}$ are nonempty closed subsets of the compact unit sphere $\mathbb{S}^{K-1}$. Because the space of nonempty closed subsets of $\mathbb{S}^{K-1}$ equipped with the Hausdorff metric is compact (Blaschke's selection theorem), any subsequence admits a further subsequence along which $\Omega_{m,\kappa_0} \to \Omega_*$ and $A_n \to A_*$ in Hausdorff distance for some nonempty closed $A_* \subseteq \mathbb{S}^{K-1}$.

Along this subsequence, the conditional studentized estimation error and conditional multiplier supremum both converge in distribution to $S_* := \sup_{u \in A_*} |u'N|$ ($N \sim N(0, I_K)$). By the polar-decomposition argument in the proof of Proposition~\ref{prop:blp} applied to $E_* := \mathrm{span}(A_*)$ ($\dim(E_*) \geq 1$ since $A_* \subseteq \mathbb{S}^{K-1}$ is nonempty), the distribution of $S_*$ is continuous and strictly increasing on $(0, \infty)$. Hence the conditional multiplier quantile converges to $F_{S_*}^{-1}(1-\tau)$ and $C_{m,n}^{\mathrm{BLP}}(\mathcal{I}_0) \to 1 - \tau$ along the subsequence. Because this holds for every subsequence, $C_{m,n}^{\mathrm{BLP}}(\mathcal{I}_0) \overset{p}{\to} 1 - \tau$, and taking expectations via bounded convergence yields the unconditional uniform coverage $1 - \tau$.
\end{proof}

The lower bound on the taper width has statistical content. On each shoulder $|\kappa'|$ can reach $\pi/(2\delta)$. With a density bounded above and below near the endpoints, $P[(\kappa')^2]$ is of order $1/\delta$ as $\delta\downarrow0$ for a fixed interval. If the associated residual contribution has nonvanishing conditional variance there, the variance of the score can grow at that rate. The propositions use a fixed positive width, including a fixed fraction of an interval whose length stays bounded away from zero. A shrinking width requires new variance and remainder bounds before the corresponding intervals can be used.

\subsection{Full-Sample Smooth Trimming Without Auxiliary Splitting} \label{app:trimming_full}

We now target fixed population quantiles $t_0=(a_0,b_0)=(q_{\tau_L},q_{\tau_U})$, where $0<\tau_L<\tau_U<1$, and estimate them by the two empirical quantiles $\hat t=(\hat a,\hat b)$ of the full sample. Fix a relative taper width $0<\rho<1/2$. For $t=(a,b)$ write $h=b-a$, $u=(z-a)/h$, and $\kappa_t(z)=T_\rho(u)$, where $T_\rho=\kappa_{[0,1],\rho}$ from~\eqref{eq:tukey_taper}. The derivatives of the cosine shoulders match the zero derivatives of the adjoining constant pieces. Thus $T_\rho$ has a Lipschitz first derivative, including at all four joins. In particular,
\[
 \partial_a\kappa_t=T_\rho'(u)(u-1)/h,\qquad
 \partial_b\kappa_t=-T_\rho'(u)u/h,\qquad
 \partial_z\kappa_t=T_\rho'(u)/h.
\]
On a compact neighborhood $U_0$ of $t_0$ with $h$ bounded away from zero, these functions are bounded and Lipschitz in $t$, uniformly in $z$. For $\mu(t)=P\kappa_t$ and $\theta_2(t)=P(\kappa_t r)/\mu(t)$, differentiation of the numerator and denominator therefore gives
\begin{equation}\label{eq:trim_grad}
 G_e:=\partial_e\theta_2(t_0)=\frac{P[\partial_e\kappa_{t_0}\{r-\theta_2(t_0)\}]}{\mu(t_0)},\qquad e\in\{a,b\}.
\end{equation}
We also write $\kappa(z;a,b)=\kappa_t(z)$. All products involving ratios are evaluated only on the union of active intervals under consideration.

For each deterministic $t\in U_0$, train the unnormalized Riesz learners for $\kappa_t$ on each training complement, holding the regression fit fixed across $t$. Write $\hat T_{\ell,t}$ for the resulting unnormalized numerator score in fold $\ell$, $T_t=\kappa_t r+\sum_U\{s\kappa_t c_U-\partial_z(\kappa_t c_U)\}\varepsilon_U$ for its oracle value, and $D_{\ell,t}=\hat T_{\ell,t}-T_t$. The estimator evaluates every fold at the \emph{same} full-sample endpoint $\hat t$ and divides the pooled numerator by $n^{-1}\sum_i\kappa_{\hat t}(Z_i)$. At fixed $t$ the fit is independent of its evaluation fold. Substitution of $\hat t$ requires control of how the fitted score varies with $t$.

To state that control, let $P_\ell$ be the empirical average in the evaluation fold and $\mathbb G_\ell=\sqrt{|\mathcal I_\ell|}(P_\ell-P)$. For every fixed $M<\infty$, with $B_n(M)=\{t:\|t-t_0\|\le M/\sqrt n\}$, require
\begin{equation*}
 \sup_{t\in B_n(M)}|\mathbb G_\ell D_{\ell,t}|=o_p(1),\qquad
 \sup_{t\in B_n(M)}P_\ell D_{\ell,t}^{\,2}=o_p(1).
\end{equation*}
These two requirements concern the fitted scores. One sufficient condition is that $D_{\ell,t}$ be Lipschitz in $t$ on $U_0$, meaning $|D_{\ell,t}(W) - D_{\ell,t'}(W)| \leq L_\ell(W)\|t - t'\|_2$ for an $\mathcal{I}_\ell^c$-measurable envelope $L_\ell$ with $\|L_\ell\|_{L^2(P)} = O_p(1)$, together with $\|D_{\ell,t_0}\|_{L^2(P)} = o_p(1)$. To verify both bounds, fix any $\epsilon > 0$ and cover $B_n(M)$ by a finite grid $\{t_1, \ldots, t_{N(\epsilon)}\}$ of mesh $\epsilon/\sqrt{n}$ (where $N(\epsilon)$ depends only on $M$ and $\epsilon$). For any $t \in B_n(M)$, choose the nearest grid point $t_j$ with $\|t - t_j\|_2 \leq \epsilon/\sqrt{n}$; the triangle inequality and Lipschitz bound give
\[
  |\mathbb{G}_\ell D_{\ell,t}|
  \leq \max_{1 \leq j \leq N(\epsilon)} |\mathbb{G}_\ell D_{\ell,t_j}|
  + \epsilon\,\sqrt{\frac{|\mathcal{I}_\ell|}{n}}\,\big(P_\ell L_\ell + P L_\ell\big).
\]
At each fixed grid point $t_j$, $\|D_{\ell,t_j}\|_{L^2(P)} \leq \|D_{\ell,t_0}\|_{L^2(P)} + (M/\sqrt{n})\|L_\ell\|_{L^2(P)} = o_p(1)$, so conditional Chebyshev's inequality implies that the finite maximum over $j \leq N(\epsilon)$ is $o_p(1)$, while $P_\ell L_\ell + P L_\ell = O_p(1)$. Letting $\epsilon \downarrow 0$ establishes $\sup_{t \in B_n(M)} |\mathbb{G}_\ell D_{\ell,t}| = o_p(1)$. Similarly, $P_\ell D_{\ell,t}^2 \leq 2 P_\ell D_{\ell,t_0}^2 + 2(M^2/n) P_\ell L_\ell^2 = o_p(1)$ uniformly on $B_n(M)$.

For the oracle score, assume $|T_t-T_{t'}|\le B(W)\|t-t'\|$ with $PB^2<\infty$ on $U_0$. For example, the adjoint product rule gives this envelope when $c_U,sc_U-\partial_zc_U$ and $r$ are bounded on the union of active intervals and $P\varepsilon_U^2<\infty$.

\begin{proposition}[Full-Sample Influence Function and Rule-of-Thumb Density Variance] \label{prop:trimming_full}
Suppose $Z$ has a density $f_Z$ that is continuous and positive near both endpoint quantiles. Assume the oracle and fitted-score conditions just given and the fixed-taper conditions of Proposition~\ref{prop:trimming} uniformly on $U_0$, with the suprema of the nuisance errors and their products satisfying the specified rates. In particular the true and fitted slopes are bounded away from zero throughout the union of active intervals. Suppose $V_{2,\mathrm{full}}>0$ for the variance defined below. Write $\theta_{2,0}=\theta_2(t_0)$ and $\hat\theta_{2,\hat\kappa}$ for the full-sample estimator. Then the following assertions hold.
\begin{enumerate}[(i)]
    \item \emph{(Adjusted Influence Function)} The full-sample estimator $\hat\theta_{2,\hat\kappa}$ satisfies
    \begin{equation*}
    \sqrt{n}\big(\hat\theta_{2,\hat\kappa} - \theta_{2,0}\big)
    = \frac{1}{\sqrt{n}}\sum_{i=1}^n \psi_{2,\mathrm{full}}(W_i) + o_p(1)
    \overset{d}{\to} N(0, V_{2,\mathrm{full}}),
    \end{equation*}
    where $V_{2,\mathrm{full}} := \Ep[\psi_{2,\mathrm{full}}(W)^2]$ and
    \begin{equation} \label{eq:if_full_trim}
    \psi_{2,\mathrm{full}}(W) := \psi_{t_0}(W)
    + G_a\,\frac{\tau_L - \mathbf{1}\{Z \leq a_0\}}{f_Z(a_0)}
    + G_b\,\frac{\tau_U - \mathbf{1}\{Z \leq b_0\}}{f_Z(b_0)},
    \end{equation}
    where $\psi_{t_0}(W)$ is the fixed-endpoint influence function from Proposition~\ref{prop:trimming}(ii) evaluated at the deterministic taper $\kappa(\cdot; a_0, b_0)$.
    \item \emph{(Consistent Variance via Silverman's Rule-of-Thumb Density Estimator)} Estimate the marginal density $f_Z$ at $z \in \{\hat a, \hat b\}$ by the Gaussian kernel density estimator
    \begin{equation} \label{eq:kde_rot}
    \hat f_Z(z) := \frac{1}{n h_n}\sum_{i=1}^n \phi\!\left(\frac{z - Z_i}{h_n}\right),
    \qquad h_n := 0.9\,\min\!\big(\hat s_Z,\; \widehat{\mathrm{IQR}}_Z / 1.34\big)\,n^{-1/5},
    \end{equation}
    where $\phi(u) := (2\pi)^{-1/2}e^{-u^2/2}$, $\hat s_Z$ is the sample standard deviation of $Z$, and $\widehat{\mathrm{IQR}}_Z := \hat q_{0.75} - \hat q_{0.25}$ is its interquartile range \citep{silverman1986}. Let $\hat\mu := n^{-1}\sum_{i=1}^n \kappa(Z_i; \hat a, \hat b)$, $\hat w(Z_i) := \kappa(Z_i; \hat a, \hat b) / \hat\mu$, and let $\ell = \ell(i)$ denote the cross-fitting fold containing observation $i$. Estimate the sensitivity gradients~\eqref{eq:trim_grad} by
    \begin{equation*}
    \hat G_e := \frac{1}{n\hat\mu}\sum_{i=1}^n \partial_e \kappa(Z_i; \hat a, \hat b)\!\left(\frac{\partial_z \hat\gamma_Y^{[\ell]}(Z_i, X_i)}{\partial_z \hat\gamma_D^{[\ell]}(Z_i, X_i)} - \hat\theta_{2,\hat\kappa}\right),
    \qquad e \in \{a, b\},
    \end{equation*}
    and form the adjusted score
    \begin{equation*}
    \hat\psi_{2,\mathrm{full}, i} := \hat\psi_{2,\hat\kappa, i} - \hat\theta_{2,\hat\kappa}\,\hat w(Z_i)
    + \hat G_a\,\frac{\tau_L - \mathbf{1}\{Z_i \leq \hat a\}}{\hat f_Z(\hat a)}
    + \hat G_b\,\frac{\tau_U - \mathbf{1}\{Z_i \leq \hat b\}}{\hat f_Z(\hat b)}.
    \end{equation*}
    Then $\hat V_{2,\mathrm{full}} := n^{-1}\sum_{i=1}^n \hat\psi_{2,\mathrm{full}, i}^2 \overset{p}{\to} V_{2,\mathrm{full}}$, and the resulting Wald confidence interval $[\hat\theta_{2,\hat\kappa} \pm z_{1-\tau/2}\sqrt{\hat V_{2,\mathrm{full}} / n}]$ has asymptotic coverage $1 - \tau$.
\end{enumerate}
\end{proposition}

\begin{proof}
We establish the adjusted influence function~\eqref{eq:if_full_trim} in part~(i) by combining the Bahadur quantile expansion for $\hat t = (\hat a, \hat b)$ with a two-step decomposition of $\hat\theta_{2,\hat\kappa} - \theta_2(t_0) = \{\hat\theta_{2,\hat\kappa} - \theta_2(\hat t)\} + \{\theta_2(\hat t) - \theta_2(t_0)\}$, and then prove variance consistency in part~(ii).

\emph{Part~(i).} First, we verify the Bahadur expansion for the empirical quantiles $\hat t = (\hat a, \hat b)$. Let $F_n$ and $F$ denote the empirical and population distribution functions of $Z$, and write $(e_0, \tau_e)$ for $(a_0, \tau_L)$ or $(b_0, \tau_U)$ with sample counterpart $\hat e$. Under the generalized-inverse definition $\hat e := \inf\{z : F_n(z) \geq \tau_e\}$, continuity of $F$ gives $|F_n(\hat e) - \tau_e| \leq 1/n$ almost surely, so
\[
  F(\hat e) - F(e_0) = \big(F(\hat e) - F_n(\hat e)\big) + \big(F_n(\hat e) - \tau_e\big) = -\big(F_n(\hat e) - F(\hat e)\big) + O(n^{-1}).
\]
By Donsker's theorem, $\|F_n - F\|_\infty = O_p(n^{-1/2})$, so $F(\hat e) - F(e_0) = O_p(n^{-1/2})$. Because $f_Z = F'$ is continuous and strictly positive in a neighborhood of $e_0$, inverting this bound gives $\hat e - e_0 = O_p(n^{-1/2})$. Stochastic equicontinuity of $\sqrt{n}(F_n - F)$ over the shrinking neighborhood around $e_0$ then implies $\sqrt{n}\{F_n(\hat e) - F(\hat e)\} = \sqrt{n}\{F_n(e_0) - F(e_0)\} + o_p(1)$, while a first-order Taylor expansion gives $F(\hat e) - F(e_0) = f_Z(e_0)(\hat e - e_0) + o_p(|\hat e - e_0|)$. Combining these relations yields the joint expansion
\[
  \sqrt{n}(\hat t - t_0) = \frac{1}{\sqrt{n}}\sum_{i=1}^n \big(q_a(Z_i),\, q_b(Z_i)\big)' + o_p(1),
  \qquad q_e(z) := \frac{\tau_e - \mathbf{1}\{z \leq e_0\}}{f_Z(e_0)}.
\]
In particular, for any $\epsilon > 0$ there exists a finite $M > 0$ such that $\Pr(\hat t \in B_n(M)) \geq 1 - \epsilon$ for all large $n$.

Next, we linearize the estimation error $\hat\theta_{2,\hat\kappa} - \theta_2(\hat t)$ at the random endpoint $\hat t$. Fix any deterministic $t \in U_0$ and fold $\ell$. Conditional on the training complement $\mathcal{I}_\ell^c$, taking expectation $P$ over a new observation removes the centered Gateaux and residual terms in $D_{\ell,t} = \hat T_{\ell,t} - T_t$, leaving only the Riesz--regression product error and the quadratic ratio remainder from Lemma~\ref{lemma:ratio_exp}. Under the uniform nuisance-rate assumptions over $U_0$, this gives $\sup_{t \in U_0}\sqrt{n}|P D_{\ell,t}| = o_p(1)$. Now decompose the pooled fold discrepancy at $\hat t$ into its centered empirical process and its population bias:
\[
  \sqrt{n}\sum_{\ell=1}^L \frac{|\mathcal{I}_\ell|}{n} P_\ell D_{\ell,\hat t}
  = \sum_{\ell=1}^L \sqrt{\frac{|\mathcal{I}_\ell|}{n}}\,\mathbb{G}_\ell D_{\ell,\hat t}
  + \sum_{\ell=1}^L \frac{|\mathcal{I}_\ell|}{n}\,\sqrt{n} P D_{\ell,\hat t}.
\]
On the high-probability event $\{\hat t \in B_n(M)\}$, the first sum is $o_p(1)$ by the local equicontinuity condition $\sup_{t \in B_n(M)} |\mathbb{G}_\ell D_{\ell,t}| = o_p(1)$, and the second sum is $o_p(1)$ by $\sup_{t \in U_0}\sqrt{n}|P D_{\ell,t}| = o_p(1)$. Hence the pooled fitted numerator average $\hat T_{\hat t} := \sum_\ell (|\mathcal{I}_\ell|/n) P_\ell \hat T_{\ell,\hat t}$ matches the oracle average $P_n T_{\hat t}$ up to $o_p(n^{-1/2})$.

Moreover, under the oracle Lipschitz envelope $|T_t - T_{t'}| \leq B(W)\|t - t'\|$ with $PB^2 < \infty$, the finite-grid argument preceding the proposition shows that $\sup_{t \in B_n(M)} |\sqrt{n}(P_n - P)(T_t - T_{t_0})| = o_p(1)$, so $\sqrt{n}(P_n - P)T_{\hat t} = \sqrt{n}(P_n - P)T_{t_0} + o_p(1)$. The same Lipschitz argument applies to the denominator $\kappa_t$, giving $\sqrt{n}(P_n - P)\kappa_{\hat t} = \sqrt{n}(P_n - P)\kappa_{t_0} + o_p(1)$ and $P_n\kappa_{\hat t} = \mu(t_0) + o_p(1)$. Expanding the ratio $\hat\theta_{2,\hat\kappa} - \theta_2(\hat t) = \hat T_{\hat t}/P_n\kappa_{\hat t} - P T_{\hat t}/\mu(\hat t)$ just as in Proposition~\ref{prop:trimming}(ii) therefore yields
\[
  \sqrt{n}\big(\hat\theta_{2,\hat\kappa} - \theta_2(\hat t)\big) = \frac{1}{\sqrt{n}}\sum_{i=1}^n \psi_{t_0}(W_i) + o_p(1).
\]

Finally, because $\theta_2(t)$ has Lipschitz partial derivatives~\eqref{eq:trim_grad} on $U_0$, a first-order Taylor expansion gives $\theta_2(\hat t) - \theta_2(t_0) = G_a(\hat a - a_0) + G_b(\hat b - b_0) + O_p(\|\hat t - t_0\|_2^2) = G_a(\hat a - a_0) + G_b(\hat b - b_0) + O_p(n^{-1})$. Adding $\sqrt{n}(\hat\theta_{2,\hat\kappa} - \theta_2(\hat t))$ and $\sqrt{n}(\theta_2(\hat t) - \theta_2(t_0))$ and substituting the Bahadur expansion of $\hat t - t_0$ establishes~\eqref{eq:if_full_trim}. Its summands are i.i.d.\ with mean zero and finite variance $V_{2,\mathrm{full}} > 0$, so the central limit theorem gives the Gaussian limit.

\emph{Part~(ii).} We first show that Silverman's rule-of-thumb kernel density estimator satisfies $\hat f_Z(\hat e) \overset{p}{\to} f_Z(e_0)$ for $e \in \{a, b\}$, accounting explicitly for the randomness of both the evaluation point $\hat e$ and the bandwidth $h_n$. Because $Z$ has a nondegenerate continuous distribution, its population quartiles satisfy $q_{0.25} < q_{0.75}$, so $\widehat{\mathrm{IQR}}_Z \overset{p}{\to} q_{0.75} - q_{0.25} \in (0, \infty)$ by consistency of sample quantiles; likewise, picking two separated intervals carrying positive mass bounds the sample standard deviation $\hat s_Z$ away from zero (and finite variance bounds it above in probability). Hence there exist deterministic constants $0 < c_1 < c_2 < \infty$ such that the random bandwidth lies in $H_n := [c_1 n^{-1/5}, c_2 n^{-1/5}]$ with probability tending to one.

For any deterministic $z \in \mathbb{R}$ and $h > 0$, write the centered kernel average as a Stieltjes integral against $F_n - F$ and integrate by parts (the boundary terms vanish because $(F_n - F)(u) \to 0$ and $\phi((z-u)/h) \to 0$ as $|u| \to \infty$):
\[
  \hat f_{Z,h}(z) - \bar f_{Z,h}(z)
  = \frac{1}{h}\int_{-\infty}^\infty \phi\!\left(\frac{z - u}{h}\right) d(F_n - F)(u)
  = \frac{1}{h^2}\int_{-\infty}^\infty \big(F_n(u) - F(u)\big)\,\phi'\!\left(\frac{z - u}{h}\right) du,
\]
where $\bar f_{Z,h}(z) := \int h^{-1}\phi((z-u)/h)\,f_Z(u)\,du$. Changing variables to $v = (z - u)/h$ yields the uniform bound
\begin{align*}
  \sup_{z \in \mathbb{R},\; h \in H_n} \big|\hat f_{Z,h}(z) - \bar f_{Z,h}(z)\big|
  &\leq \frac{\|F_n - F\|_\infty}{c_1 n^{-1/5}} \int_{-\infty}^\infty |\phi'(v)|\,dv \\
  &= O_p(n^{-1/2} n^{1/5}) = O_p(n^{-3/10}) = o_p(1).
\end{align*}
For the deterministic convolution bias, local continuity of $f_Z$ near $e_0$ implies that, for any sequence $\epsilon_n \to 0$,
\[
  \sup_{|z - e_0| \leq \epsilon_n} \sup_{h \in H_n} \big|\bar f_{Z,h}(z) - f_Z(e_0)\big| \to 0.
\] Combining the two bounds at $z = \hat e$ and $h = h_n \in H_n$ yields $\hat f_Z(\hat e) \overset{p}{\to} f_Z(e_0)$.

It remains to verify empirical mean-square consistency of $\hat\psi_{2,\mathrm{full}, i}$ for $\psi_{2,\mathrm{full}}(W_i)$. On the active union, the foldwise mean-square consistency of the fitted slope ratio $\partial_z\hat\gamma_Y^{[\ell]}/\partial_z\hat\gamma_D^{[\ell]}$ (from Step~3 of Theorem~\ref{thm:lace2}), the bounded Lipschitz derivatives $\partial_e\kappa_t$, and consistency of $(\hat t, \hat\mu, \hat\theta_{2,\hat\kappa})$ give $\hat G_e \overset{p}{\to} G_e$ for $e \in \{a, b\}$. For the indicator terms in the quantile influence function, note that $(\mathbf{1}\{Z_i \leq \hat e\} - \mathbf{1}\{Z_i \leq e_0\})^2 = |\mathbf{1}\{Z_i \leq \hat e\} - \mathbf{1}\{Z_i \leq e_0\}|$, so
\[
  \frac{1}{n}\sum_{i=1}^n \big(\mathbf{1}\{Z_i \leq \hat e\} - \mathbf{1}\{Z_i \leq e_0\}\big)^2
  = |F_n(\hat e) - F_n(e_0)|
  \leq 2\|F_n - F\|_\infty + |F(\hat e) - F(e_0)| = o_p(1).
\]
Together with the local empirical mean-square bound $\sup_{t \in B_n(M)} P_\ell D_{\ell,t}^2 = o_p(1)$, the oracle $L^2$ continuity of $T_t$ and $\kappa_t$ at $t_0$, and consistency of $(\hat G_e, \hat f_Z(\hat e), \hat\mu, \hat\theta_{2,\hat\kappa})$, we obtain
\[
  \frac{1}{n}\sum_{i=1}^n \big(\hat\psi_{2,\mathrm{full}, i} - \psi_{2,\mathrm{full}}(W_i)\big)^2 = o_p(1).
\]
Applying Cauchy--Schwarz and the Law of Large Numbers to $n^{-1}\sum_{i=1}^n \psi_{2,\mathrm{full}}(W_i)^2 \overset{p}{\to} V_{2,\mathrm{full}}$ yields $\hat V_{2,\mathrm{full}} \overset{p}{\to} V_{2,\mathrm{full}}$, and Slutsky's theorem establishes asymptotic coverage $1 - \tau$ of the Wald interval.
\end{proof}

\begin{remark}[Auxiliary and full-sample targets]
The auxiliary procedure conditions on a selected interval and targets its population parameter. The full-sample procedure targets the parameter at two prespecified population quantiles. Its variance includes covariances between the endpoint terms and the fixed-endpoint influence score. The same derivation applies to the projections of Appendix~\ref{app:blp} when the local fitted-score requirements hold for every numerator and Gram entry. For $p=p(V)$ the coefficient derivatives at $t_0$ are
\[
 \partial_e\beta_2=Q_{\mathcal T}^{-1}P[\partial_e\kappa_{t_0}p(r-p'\beta_2)],\qquad
 \partial_e\delta_1=H_{\mathcal T}^{-1}P[\partial_e\kappa_{t_0}p(y-dp'\delta_1)].
\]
Add $\sum_{e\in\{a,b\}}(\partial_e\beta_2)q_e$ or $\sum_e(\partial_e\delta_1)q_e$ to each fixed-endpoint coefficient influence vector before computing the Gaussian multiplier band. Sample analogues of the derivatives use the corresponding cross-fitted slopes and fitted coefficients. Under the pointwise variance lower bound for the adjusted scores, the finite-dimensional argument of Proposition~\ref{prop:blp} gives coverage of each fixed population-quantile projection.
\end{remark}

\section{Implementation Details and Tuning Protocols} \label{app:impl}

This appendix describes the estimators used in Section~\ref{sec:empirical}. The reported intervals use the stated score formulas. Their coverage relies on the population regularity and nuisance-rate conditions, which neither a fixed dictionary nor a finite-sample sign check can establish. Throughout, $L = 5$ denotes the number of cross-fitting folds and $n_{\mathrm{tr}} := |\mathcal{I}_\ell^c|$ denotes the training-fold size.

\subsection{Lasso adjustment and penalized series}

For the household control regressions in PLB-Lasso (Section~\ref{sec:emp_gas}), we use the BCCH plug-in Lasso \citep{BellChenChernHans:nonGauss, BelloniChernozhukovHansen2011} with penalty level
\begin{equation*}
\lambda_{\mathrm{reg}} := \frac{c\,\Phi^{-1}\!\big(1 - \tau_{\mathrm{pen}} / (2(p - 1))\big)}{\sqrt{n_{\mathrm{tr}}}},
\qquad c = 1.1,\quad \tau_{\mathrm{pen}} = 0.05,
\end{equation*}
and $5$ iterations of coordinatewise heteroskedastic penalty loadings (leaving the intercept unpenalized).

For the low-dimensional cubic polynomial series in Section~\ref{sec:emp_engel} ($p = 8$), we use ridge conditioning $\lambda_{\mathrm{reg}} = 10^{-3}$ for regressions and select $\lambda_{\mathrm{riesz}} \in \{10^{-3}, 10^{-2}, 5\times 10^{-2}, 10^{-1}\}$ by outer-fold out-of-fold Riesz loss (with scalar post-calibration below).

\subsection{Residual Smooth Neural Network (NP-ResNet)}

We use a linear term to capture a constant instrument slope and a hidden layer to allow the slope to vary with the instrument and covariates. Let $\tilde u$ denote $(z,x)$ centered and scaled using the training observations, with $z$ as its first coordinate and training standard deviation $s_Z$. The fitted function and its derivative in the original instrument units are
\begin{align*}
f(z,x) &= \beta_0 + \beta'\tilde u + \sum_{h=1}^{H} v_h \tanh(w_h'\tilde u+b_h), \\
\partial_z f(z,x) &= \frac{1}{s_Z}\left[\beta_1+
   \sum_{h=1}^{H} v_h w_{h1}\{1-\tanh^2(w_h'\tilde u+b_h)\}\right].
\end{align*}
For the UK Engel curves we use $H=10$ hidden units with log earnings and the indicator for children as inputs. Each fitted network is smooth in $z$. Applying Assumption~\ref{ass:poincare} to a class of such functions additionally requires a uniform bound on the relevant derivative norms and the stated conditions on the instrument density and boundary products.

For all nonparametric learners (series, \emph{NP-ResNet}, \emph{RieszNet-MT}, and $X$-only \emph{ForestRiesz}), we use five-fold cross-fitting and select tuning parameters over a small finite grid $\Lambda$ ($|\Lambda| = M \le 9$) by minimizing the outer-fold out-of-fold (OOF) MSE for regressions and OOF Riesz loss for Riesz representers.

Although outer-fold OOF selection (``dirty cross-fitting) shares the evaluation folds across the $M$ candidate tuning values, conditional on each training fold $\mathcal{I}_\ell^c$ the $M$ candidate nuisance fits are deterministic; bounding the fold-$\ell$ empirical-process remainder by $\max_{\lambda\in\Lambda_n}|G_\ell(\lambda)|$ over the high-probability oracle-selected set $\Lambda_n$ incurs only a $\sqrt{\log M}$ maximal-inequality factor (under sub-Gaussian score increments, or $M^{1/q}n^{1/q-1/2} + \sqrt{\log M}\,\bar r_n$ under $q>2$ moments), preserving asymptotic equivalence to nested cross-fitting whenever $\log M$ is small.

In addition, following standard DoubleML practice, we post-calibrate every cross-fitted Riesz representer $\hat\alpha$ by the scalar constant
\[
  \hat c := \frac{\widehat{\mathbb{E}}_n\big[q\,\partial_z\hat\alpha\big]}{\widehat{\mathbb{E}}_n\big[\hat\alpha^2\big]},
  \qquad \tilde\alpha := \hat c\,\hat\alpha,
\]
so that the empirical Riesz identity $\widehat{\mathbb{E}}_n[m(W,\tilde\alpha)] = \widehat{\mathbb{E}}_n[\tilde\alpha^2]$ holds identically, removing amplitude shrinkage induced by ridge or Sobolev penalties while adding only a single scalar degree of freedom.

For \emph{NP-ResNet}, we standardize inputs within each training fold. For each regression, we minimize MSE with penalties $10^{-3}\|\beta\|^2$ and $\lambda_{\rm nl}\sum_h(v_h^2+\|w_h\|^2)$, selecting $\lambda_{\rm nl} \in \{0.0005,0.002,0.005\}$ by outer-fold OOF MSE.

For the Riesz fit, let $q_i$ multiply the instrument derivative ($q_i=1$ for LACE1; $q_{2Y,i}=\kappa_i/d_i$ and $q_{2D,i}=-\kappa_i y_i/d_i^2$ for tapered LACE2). Within each training fold we scale $q_i$ by its root mean square, add penalties $0.005\|\beta\|^2$, $\lambda_{\rm nl}\sum_h(v_h^2+\|w_h\|^2)$, and $\lambda_{\rm der}\widehat{\mathbb{E}}_{\mathrm{tr}}[(\partial_z f)^2]$, restore the original scale, and select $(\lambda_{\rm nl},\lambda_{\rm der}) \in \{0.02,0.05,0.15\}^2$ by post-calibrated outer-fold OOF Riesz loss (L-BFGS-B with exact gradients, up to $250$ iterations).

The five outer folds cover the full sample for LACE1 and the main sample for LACE2. For the latter, let $S_i$ denote the held-out estimate of the unnormalized numerator signal, including both Riesz corrections. We divide its main-sample mean by the main-sample mean taper $\bar\kappa$, and use $(S_i-\hat\theta_{2,\kappa_0}\kappa_i)/\bar\kappa$ as the estimated influence function. For UK expenditure elasticities, the mean share and its contribution to the influence function are computed on the same households as the corresponding slope.

\subsection{Multi-Tasking RieszNet (RieszNet-MT) and \texorpdfstring{$X$}{X}-Only ForestRiesz}

For \emph{RieszNet-MT} in Section~\ref{sec:emp_engel} \citep{chernozhukov2022riesznet}, the regression head $g(z,x)$ and Riesz head $a(z,x)$ share the $H=10$ smooth $\tanh$ hidden representation $h(\tilde u)=\tanh(W'\tilde u+b)$ with separate linear skip connections, minimizing the multi-task objective
\[
  \widehat{\mathbb{E}}_n\big[(V - g)^2\big]
  + w_{\mathrm{riesz}}\Big\{\widehat{\mathbb{E}}_n\big[a^2 - 2\tilde q\,\partial_z a\big] + \lambda_{\mathrm{der}}\widehat{\mathbb{E}}_n\big[(\partial_z a)^2\big]\Big\}
  + w_{\mathrm{tr}}\,\widehat{\mathbb{E}}_n\big[(V - g - \varepsilon a)^2\big]
  + \mathrm{pen},
\]
where $V$ is standardized on the training fold, $\tilde q$ is root-mean-square normalized, $w_{\mathrm{tr}}=0.5$ governs the targeted-regularization parameter $\varepsilon$, and $(w_{\mathrm{riesz}},\lambda_{\mathrm{der}}) = (1.0, 0.02)$ is selected by minimizing out-of-fold Riesz loss over $\{0.2, 1.0\}\times\{0.02, 0.05, 0.15\}$ (optimized via exact gradients in L-BFGS-B for up to $300$ iterations).

For $X$-only \emph{ForestRiesz} in Section~\ref{sec:emp_gas} \citep{chernozhukov2022riesznet}, we grow an honest ensemble of $80$ trees (subsample fraction $0.65$, half split / half estimation, maximum depth $4$, minimum leaf size $80$) that split strictly on the 17 standardized base covariates $X$—never on $Z$—minimizing local-polynomial residual sum of squares in standardized $Z$. Within each honest leaf, we fit ridge-regularized local polynomials in $Z$: linear for LACE1 regressions ($\lambda_{\mathrm{reg}}=10^{-2}$), quadratic for LACE2 regressions ($\lambda_{\mathrm{reg}}=2\times 10^{-2}$), and cubic for all Riesz representers, selecting $\lambda_{\mathrm{rr}} \in \{10^{-2}, 5\times 10^{-2}, 1.5\times 10^{-1}\}$ by post-calibrated outer-fold OOF Riesz loss ($\lambda_{\mathrm{rr}} = 10^{-2}$ selected). Because no tree splits on $Z$, the ensemble predictions and derivatives remain $C^\infty$ in $Z$ with exact analytic derivatives.

\clearpage
\bibliographystyle{plainnat}
\bibliography{mybibVOLUME}

\end{document}